\documentclass{aa}

\usepackage{graphicx}
\usepackage{txfonts}
\usepackage{hyperref}
\usepackage{color}
\usepackage{lscape}
\usepackage{tikz}
\usepackage{xcolor}

\newcommand\gaia{{\it Gaia}}

\newcommand{\yellowcircled}[1]{%
    \tikz[baseline=(mychar.base)]
    {\scalebox{.8}{\tiny{\node[draw=black, fill=yellow, circle, inner sep=0.7pt] (mychar) {\color{black}{\tiny{#1}}}}}}%
}
\makeatletter
\DeclareRobustCommand*{\fieldName}[1]{%
  \begingroup\@fieldName\scantokens{\texttt{#1}\noexpand}\endgroup}
\begingroup\lccode`\~=`\_\relax
   \lowercase{\endgroup\def\@fieldName{\catcode`\_=\active \let~\_}}
\makeatother

\begin{document}

   \title{\gaia\ Data Release 4}
   \subtitle{The \gaia\ ESA archive}

   \author{J. H. J. de Bruijne\inst{\ref{inst:ESTEC}}
        \and S. Massalkhi\inst{\ref{inst:Quasar}}
        \and H. C\'anovas\inst{\ref{inst:TPZ}}
        \and P. Garc\'{\i}a-Lario\inst{\ref{inst:ESAC}}
        \and J. Bakker\inst{\ref{inst:ESAC}}
        \and E. Utrilla Molina\inst{\ref{inst:SSC}}
        \and A. Mora\inst{\ref{inst:TPZ}}
        \and J. Saiz Santos\inst{\ref{inst:StarionES}}
        \and C. R\'{\i}os D\'{\i}az\inst{\ref{inst:StarionES}}
        \and J. Fern\'{a}ndez Hern\'{a}ndez\inst{\ref{inst:StarionES}}
        \and J. Oliveira\inst{\ref{inst:SSC}}
        \and P. De Teodoro\inst{\ref{inst:SSC}}
        \and I. A. van Wolde\inst{\ref{inst:Sterrewacht}}
        \and D. Baines\inst{\ref{inst:Quasar},\ref{inst:ESAC}}
        \and T. Alonso\inst{\ref{inst:StarionES}}
        \and E. Anglada Varela\inst{\ref{inst:StarionNL}}
        \and J. L. C\'{a}novas\inst{\ref{inst:StarionES}}
        \and M. Cuevas\inst{\ref{inst:StarionES}}
        \and V. Fern\'{a}ndez Rubio\inst{\ref{inst:StarionES}}
        \and F. Guerrero\inst{\ref{inst:StarionES}}
        \and M. Henar Sarmiento\inst{\ref{inst:SSC}}
        \and M. L\'{o}pez Caniego\inst{\ref{inst:SSC},\ref{inst:Europea}}
        \and S. Nieto\inst{\ref{inst:StarionES}}
        \and V. Olmedo\inst{\ref{inst:StarionES}}
        \and J. Osinde L\'{o}pez\inst{\ref{inst:StarionES}}
        \and H. P\'{e}rez\inst{\ref{inst:StarionES}}
        \and P. P\'{e}rez Gil\inst{\ref{inst:StarionES}}
        \and P. Pesciullesi\inst{\ref{inst:StarionES}}
        \and J. Prados Camargo\inst{\ref{inst:StarionES}}
        \and R. Prieto Prieto\inst{\ref{inst:StarionES}}
        \and A. Ramos\inst{\ref{inst:StarionES}}
        \and E. Ruiz\inst{\ref{inst:StarionES}}
        \and J. Sahlmann\inst{\ref{inst:ESAC}}
        \and A. Siles Aguilar\inst{\ref{inst:StarionES}}
        \and D. Teyssier\inst{\ref{inst:TPZ},\ref{inst:ESAC}}
        \and J. Espinosa\inst{\ref{inst:StarionES}}
        \and E. Puga\inst{\ref{inst:WinterWay}}
        \and E. Colomo\inst{\ref{inst:TPZ}}
        \and J. Dur\'{a}n\inst{\ref{inst:Serco}}
        \and J. Gonz\'{a}lez-N\'{u}\~{n}ez\inst{\ref{inst:Serco}}
        \and R. Guti\'{e}rrez-Sanch\'{e}z\inst{\ref{inst:TPZ}}
        \and E. Racero\inst{\ref{inst:Serco}}
        \and J. Salgado\inst{\ref{inst:Quasar},\ref{inst:SKAO}}
        \and J. C. Segovia Serrato\inst{\ref{inst:Serco}}}

   \institute{European Space Agency (ESA), European Space Research and Technology Centre (ESTEC), Keplerlaan 1, 2201 AZ Noordwijk, The Netherlands\label{inst:ESTEC}
   \and Quasar Science Resources S.L.~for ESA, European Space Astronomy Centre (ESAC), Camino Bajo del Castillo s/n, 28692 Villanueva de la Ca\~{n}ada, Madrid, Spain\label{inst:Quasar}
   \and Telespazio UK SL~for ESA, ESAC, Camino Bajo del Castillo s/n, 28692 Villanueva de la Ca\~{n}ada, Madrid, Spain\label{inst:}\label{inst:TPZ}
   \and European Space Agency (ESA), ESAC, Camino Bajo del Castillo s/n, 28692 Villanueva de la Ca\~{n}ada, Madrid, Spain\label{inst:ESAC}
   \and SSC Space Spain for ESA, ESAC, Camino Bajo del Castillo s/n, 28692 Villanueva de la Ca\~{n}ada, Madrid, Spain\label{inst:SSC}
   \and Starion Espa\~{n}a S.L.U.~for ESA, ESAC, Camino Bajo del Castillo s/n, 28692 Villanueva de la Ca\~{n}ada, Madrid, Spain\label{inst:StarionES}
   \and Sterrewacht Leiden, Postbus 9513, 2300 RA Leiden, The Netherlands\label{inst:Sterrewacht}
   \and Starion Nederland B.V.~for ESA, ESAC, Camino Bajo del Castillo s/n, 28692 Villanueva de la Ca\~{n}ada, Madrid, Spain\label{inst:StarionNL}
   \and Winter Way for ESA, ESAC, Camino Bajo del Castillo s/n, 28692 Villanueva de la Ca\~{n}ada, Madrid, Spain\label{inst:WinterWay}
   \and Serco Netherlands B.V.~for ESA, ESAC, Camino Bajo del Castillo s/n, 28692 Villanueva de la Ca\~{n}ada, Madrid, Spain\label{inst:Serco}
   \and Universidad Europea de Madrid, 28670, Madrid, Spain\label{inst:Europea}
   \and SKAO, Jodrell Bank, Lower Withington, Macclesfield, SK11 9FT, Cheshire, United Kingdom\label{inst:SKAO}
   }

   \date{Received December 2, 2026}

   \abstract
   {The \gaia\ ESA archive (GEA) at the ESAC Science Data Centre (ESDC) acts as the main one-stop shop for the scientific community to access all public data of the European Space Agency (ESA) \gaia\ astrometry mission.}
   {\gaia's fourth data release (\gaia\ DR4) is served from the \gaia\ archive, using standard International Virtual Observatory Alliance (IVOA) protocols, as a combination of 120 tables -- accessible through the table access protocol (TAP) -- and about two dozen more complex and varied data products -- accessible through the DataLink protocol -- such as epoch astrometry, spectra, light curves (epoch photometry), and Markov-Chain Monte Carlo samples.} 
   {The data can be accessed through a web GUI, using the astroquery.gaia Python package, via a bulk-download repository containing Parquet files with a sky-tessellated partitioning, using a command-line interface, and through the ESASky web portal. The web GUI offers basic search as well as advanced query functionalities based on the astronomical data query language (ADQL), visualisation services for single objects as well as data in bulk, a cross-match module, seamless connections to TAP servers offered by other astronomy data centres such as CDS/VizieR, user documentation including the complete data model of all \gaia\ DR4 data products, and extensive help pages including Jupyter notebook tutorials. The archive offers a self-registration service, and authenticated users can make use of a dedicated user space to store user tables and queries, share these with other users, and benefit from no limit on the number of rows that is returned for their queries as well as extended time-out quotas.}
   {We describe the archive functionalities, present the various access methods of the \gaia\ DR4 data, summarise "what's new" compared to \gaia\ DR3, and provide scientific use cases with associated workflows and concrete advice on how to optimally access and work with the data.}
   {}

   \keywords{Astronomical data bases -- Catalogs -- Surveys -- Virtual observatory tools -- Astrometry -- The Galaxy}

\maketitle
\nolinenumbers

\section{Introduction}

\gaia\ is the European Space Agency (\href{https://www.esa.int/}{ESA}) astrometry mission providing a stereoscopic census of the Milky Way and beyond \citep{2016A&A...595A...1G}. Launched in December 2013, and operated until January 2025, its intermediate data releases have revolutionised astronomy. \gaia's science operations take place at the European Space Astronomy Centre (ESAC, Madrid, Spain) while the processing of the data has been entrusted to the \gaia\ Data Processing and Analysis Consortium (\href{https://www.cosmos.esa.int/web/gaia/dpac}{DPAC}).

The ESAC Science Data Centre (\href{https://www.cosmos.esa.int/web/esdc}{ESDC}; \citealt{2019ASPC..521....3A,2020ASPC..522..371A}) 
is also referred to as the ESA Digital Library of the Universe and designs, develops, implements, and operates the \href{http://archives.esac.esa.int/}{ESA space science archives} for all astronomy, planetary science, and heliophysics missions. ESDC is also responsible for the long-term preservation of all data from ESA's science missions. In particular, ESDC has implemented and operated the \gaia\ ESA Archive (GEA; \url{http://archives.esac.esa.int/gaia/}) since \gaia\ Data Release 1 \citep{2016A&A...595A...2G,2017A&C....21...22S,2020ASPC..527..385G}. This archive has been designed to (i) allow easy, flexible, reliable, reproducible, and open access to as well as exploitation and visualisation of \gaia\ data products by the scientific community at large, (ii) support the build-up and validation of each data release by DPAC before its public release, and (iii) enable the distribution of the \gaia\ products to partner and affiliate data centres as well as the legacy preservation of all data of all data releases. The use of open data policies and of standard protocols and services right from the start has been instrumental to achieve these goals.

The Virtual Observatory \citep[VO;][]{2025ASPC..541...68A} is an early initiative embodying the principles now known as FAIR (findable, accessible, interoperable, and reusable), which represent the vision that astronomical datasets and resources should work and be accessible as a seamless whole, regardless of their format, wavelength domain, or originating telescope/instrument/space mission. Since its inception in the early 2000s, many astronomical projects, including \gaia, and astronomical data centres, including ESDC, are working towards this goal. The International Virtual Observatory Alliance (\href{https://www.ivoa.net/}{IVOA}) is the organisation that defines the open-source technical standards and protocols that enable the VO. The VO has transformed the way in which astronomers access and analyse astronomical data and has enabled multi-wavelength and cross-mission science. ESDC has been one of the pioneers in the development and implementation of VO-based services and tools \citep{2023eas..conf.2186M}. 
\gaia's fourth data release (\gaia\ DR4; \citealt{DR4_release_paper}) consists of 120 tables and 21 more complex and varied data products such as blue and red spectro-photometer (BP/RP) and radial-velocity spectrograph (RVS) spectra, light curves (epoch photometry), epoch astrometry, and Markov-Chain Monte Carlo (MCMC) samples. In the archive back-end, the tabular data are stored in a relational database whereas the other, more complex products are stored in Parquet files, only the searchable metadata of which are also stored in the database. Both types of data products can be retrieved through IVOA protocols: the table access protocol (TAP) for tables and the DataLink protocol for all other products. The back-end of the \gaia\ archive consists of a server that accepts user requests using the IVOA DataLink and TAP protocols, the latter with astronomical data query language (ADQL) as convenient and versatile interface. The archive provides access to the \gaia\ data through a web-based graphical user interface (GUI), a bulk-download repository, and a command-line interface (CLI). The popular \href{https://astroquery.readthedocs.io/en/latest/gaia/gaia.html}{astroquery.gaia} Python package \citep{2019AJ....157...98G} implements a wrapper around the latter. Since the archive has been designed around standard IVOA protocols, all data can also be accessed through \href{https://www.ivoa.net/astronomers/applications.html}{VO-compatible clients} such as, for example, \href{https://www.star.bris.ac.uk/~mbt/topcat/}{TOPCAT} \citep{2005ASPC..347...29T}.

This paper is organised as follows. Sect.~\ref{sec:data} summarises the fourth \gaia\ data release (\gaia\ DR4) in relation to the \gaia\ ESA archive. Archive protocols are described in Sect.~\ref{sec:protocols}. Sect.~\ref{sec:interfaces} introduces the various archive interfaces. The benefits for authenticated users are highlighted in Sect.~\ref{sec:authenticated_users}. Tools in and miscellaneous subjects associated with the archive, including user support and tips and tricks, are described in Sects~\ref{sec:tools} and \ref{sec:miscel}, respectively. Sect.~\ref{sec:use_cases} describes a number of scientific use cases and presents optimised workflows to extract science from the data in the archive. It concludes with a summary of "what's new" in (the \gaia\ archive for) \gaia\ DR4 compared to \gaia\ DR3 (Sect.~\ref{subsec:what's_new}).

\section{Data}\label{sec:data}

\subsection{\gaia\ data}\label{subsec:dr4}

\gaia\ DR4 \citep{DR4_release_paper}, which supersedes all previous data releases \citep{2016A&A...595A...2G,2018A&A...616A...1G,2021A&A...649A...1G,2023A&A...674A...1G} including the Focused Product Release (\href{https://www.cosmos.esa.int/web/gaia/focused-product-release}{2023}), contains carefully consolidated (mean) astrometric, photometric, and spectroscopic parameters of almost two billion stars in the Milky Way as well as significant samples of extragalactic objects. The main table in the \gaia\ archive for these objects is the \fieldName{gaia\_source} table (with solar-system objects stored in the \fieldName{sso\_source} table) which contains a high-quality, curated subset of some two billion sources that have both high-quality astrometry and photometry (see Appendix~\ref{sec:gaia_source} for details). In addition to this high-quality subset, four \fieldName{all\_source} tables contain homogeneous data for \emph{all} 2.7 billion sources that have been processed (\fieldName{all\_source\_astrometry}, \fieldName{all\_source\_photometry}, \fieldName{all\_source\_rvs}, and \fieldName{all\_source\_flags}). Complementary information on, for instance, multiplicity, photometric variability, and astrophysical parameters is provided for a large fraction of sources in $\sim$115 additional tables.

In addition to all tabular data products, \gaia\ DR4 includes 21 non-tabular data products such as, for example, mean and epoch BP/RP and RVS spectra, epoch astrometry and images, epoch photometry (light curves), radial-velocity time series, and Markov-Chain Monte Carlo samples of the astrophysical parameters pipeline. The epoch data refer to the timeseries of individual observations (transits) underlying the (mean) source-level catalogue parameters. A small set of auxiliary data, for instance photometric passbands, can be found on the anonymous FTP server \href{ftp.cosmos.esa.int}{ftp.cosmos.esa.int} in the \fieldName{GAIA\_PUBLIC\_DATA} folder; this server is accessible through FTP clients or the terminal but not through a web browser.

All \gaia\ DR4 tables live in the \fieldName{gaiadr4} namespace in the \gaia\ archive database (see Appendix~\ref{sec:infrastructure} for the infrastructure of the archive). Namespaces, table names within the namespace, and field names within a table are separated by dots; for instance the main \gaia\ source identifier (\fieldName{source\_id}) field in the main \fieldName{gaia\_source} table of \gaia\ DR4 can be addressed in the \gaia\ archive as \fieldName{gaiadr4.gaia\_source.source\_id}. The presence of one namespace per data release allows the co-existence of all data in one archive, including various 'versions' of data products with the same name (e.g., the \fieldName{gaia\_source} table), which is key for reproducibility of query results and legacy preservation.

\subsection{External catalogues and pre-computed cross-matches}\label{subsec:external_catalogues}

For user convenience, the \gaia\ archive hosts (curated) copies of selected external catalogues. For historical reasons, these live in several namespaces (see Appendix~\ref{sec:external_catalogues}). Pre-computed convenience tables that cross-match \gaia\ sources with these external catalogues were published in earlier data releases but such tables do not exist for \gaia\ DR4. As explained in Appendix~\ref{sec:cross-match-workaround}, users can identify candidate matches between \gaia\ DR4 sources and external catalogues by using the cross-match tables published in \gaia\ DR3 with the \fieldName{gaiadr4.dr3_neighbourhood} table, with the obvious drawback that such cross-matches do not benefit from the improved astrometry published in \gaia\ DR4.

\section{IVOA protocols}\label{sec:protocols}

The \gaia\ archive revolves around several \href{https://www.ivoa.net/documents/}{IVOA standards}: the table access protocol and universal worker scheme (TAP and UWS; Sect.~\ref{subsec:TAP}) and astronomical data query language (ADQL; Sect.~\ref{subsec:ADQL}), the DataLink protocol (Sect.~\ref{subsec:DataLink}), and the simple cone search protocol (Sect.~\ref{subsec:CS}). It also implements IVOA user-defined ADQL functions (Sect.~\ref{subsec:UDFs}).

\subsection{TAP and UWS}\label{subsec:TAP}

The IVOA table access protocol (\href{https://www.ivoa.net/documents/TAP/}{TAP}) supports querying astronomical (source) catalogues as well as general (database) tables and associated metadata. In \gaia\ data releases, the \gaia\ source identifier (\fieldName{source\_id}) represents the unique (64-bit integer) key that discriminates between objects within all (source-based) tables and that allows to join such tables. A related identifier is the \gaia\ designation, which is a string (character) that equals the source identifier preceded by the \gaia\ data release (e.g., '\gaia\ DR4 30343944744320').

The standard IVOA TAP protocol \citep{2019ivoa.spec.0927D} does not support user authentication and hence does not define how to handle proprietary data and/or how to share data or (non-volatile) user tables with other users. Since these were requirements for the \gaia\ archive, ESDC has developed TAP+, a backward-compatible extension of TAP that meets these needs (Sect.~\ref{sec:authenticated_users}).

Both TAP and TAP+ support synchronous and asynchronous queries. In the first case, the response to the user request is generated 'on-the-fly' and delivered immediately, i.e., as soon as it has been processed by the server. In the second case, the server starts a background job that executes the user request; only once the job/query is finished, the results can be retrieved. The execution of asynchronous jobs is defined in standard TAP by the IVOA universal worker service pattern (UWS; \citealt{2016ivoa.spec.1024H}); this protocol has been extended for the \gaia\ archive through the creation of the UWS+ pattern. 

\subsection{ADQL}\label{subsec:ADQL}

The TAP/TAP+ protocol (Sect.~\ref{subsec:TAP}) supports (database) queries through the astronomical data query language (\href{https://www.ivoa.net/documents/ADQL/}{ADQL}). The IVOA standard ADQL protocol \citep{2023ivoa.spec.1215M} implements a dialect of structured query language (SQL) and also incorporates celestial, geometrical functions such as \texttt{CIRCLE}, \texttt{DISTANCE}, and \texttt{OVERLAPS}.
\href{https://gea.esac.esa.int/tap-server/tap/examples}{ADQL query examples} are provided in the archive (Sect.~\ref{subsubsec:advanced_search}). As an example, the query to retrieve five rows from the \fieldName{gaiadr4.gaia\_source} table, limited to the fields \fieldName{ra} and \fieldName{dec}, among all sources for which the  parallax uncertainty is better than 10\% ($\varpi / \sigma_\varpi > 10$) reads:
\begin{verbatim}
SELECT TOP 5 ra, dec FROM gaiadr4.gaia_source
WHERE parallax_over_error > 10.0
\end{verbatim}
Adding the condition that the sources need to have epoch radial velocities can be achieved by adding a join to the \fieldName{all\_source\_flags} table using \fieldName{source\_id} as join parameter:
\begin{verbatim}
SELECT TOP 5 ra, dec FROM gaiadr4.gaia_source AS
gs JOIN gaiadr4.all_source_flags AS asf USING
(source_id) WHERE gs.parallax_over_error > 10.0
AND asf.has_epoch_rv = 'TRUE'
\end{verbatim}

\subsection{DataLink}\label{subsec:DataLink}

The IVOA \href{https://www.ivoa.net/documents/DataLink/}{DataLink} protocol \citep{2023ivoa.spec.1215B} is a generic protocol allowing the linking of (discovery) metadata to access of the data themselves. In the case of \gaia\ DR4, three linking parameters exist: \fieldName{source\_id}, \fieldName{transit\_id}, and \fieldName{image\_id}. The \gaia\ source identifier (\fieldName{source\_id}) is the unique key that discriminates between objects while the transit identifier (\fieldName{transit\_id}) discriminates the epoch-level data for a given source; \fieldName{image\_id} is only relevant for two data products, the crowded-field images and their associated epoch astrometry. The \gaia\ archive offers two data structures ('serialisations') that (may) differ in the way in which arrays (of arrays) are represented (serialised) and that differ in the way the data is structured for requests that involve multiple sources (or transits or images). The default \fieldName{DATAMODEL\_GAIA} has been defined by the DPAC consortium and is described in the \gaia\ DR4 data model in the \href{https://gea.esac.esa.int/archive/documentation/GDR4/index.html}{on-line documentation}; it is typically the most compact although not necessarily the most intuitive representation to use. \fieldName{DATAMODEL\_STANDARD} follows IVOA standard data models in case they exist (for example \href{https://www.ivoa.net/documents/Notes/LightCurveTimeSeries/index.html}{Time Series} for light curves or \href{https://www.ivoa.net/documents/SpectrumDM/}{Spectrum} for mean RVS spectra; see Table~\ref{tab:DataLink_right}), which optimises interoperability and eases interpretation of the data. For two products (\fieldName{crowded\_field\_image} and \fieldName{residual\_image}), data are only accessible from the archive with the \fieldName{DATAMODEL\_STANDARD} data structure and FITS output format.

A typical DataLink workflow selects a set of sources (or transits or images) meeting astrophysical selection criteria defined by the user using the TAP(+) protocol and then, for the resulting subset of data, i.e., for the resulting list of \fieldName{source\_id}'s (or \fieldName{transit\_id}'s or \fieldName{image\_id}'s), uses the DataLink protocol to download the DataLink products, for instance the RVS mean spectra. The 21 DataLink products are distinguished by their 'retrieval type', e.g., \fieldName{MEAN\_SPECTRUM\_RVS} for RVS mean spectra (see Tables~\ref{tab:DataLink_left}--\ref{tab:DataLink_right} in Appendix~\ref{sec:DataLink_tables} for an overview).

\subsection{Simple Cone Search}\label{subsec:CS}

The IVOA (simple) \href{https://www.ivoa.net/documents/ConeSearch/}{cone search (CS)} protocol \cite{2008ivoa.specQ0222P} allows to retrieve matches from a positional catalogue of astronomical sources, i.e., a catalogue in which the records contain celestial coordinates. A cone-search query is based on a user-defined sky position and an angular distance (search radius), defining a cone on the sky centred on the sky position. The archive returns, formatted as a \href{https://www.ivoa.net/documents/VOTable/}{VOTable} \citep{2025ivoa.spec.0116O}, a list of astronomical sources from the catalogue which positions lie within the cone (see also Sect.~\ref{subsec:CLI}).

\begin{figure*}[th]
    \centering
    \includegraphics[width=0.8\textwidth]{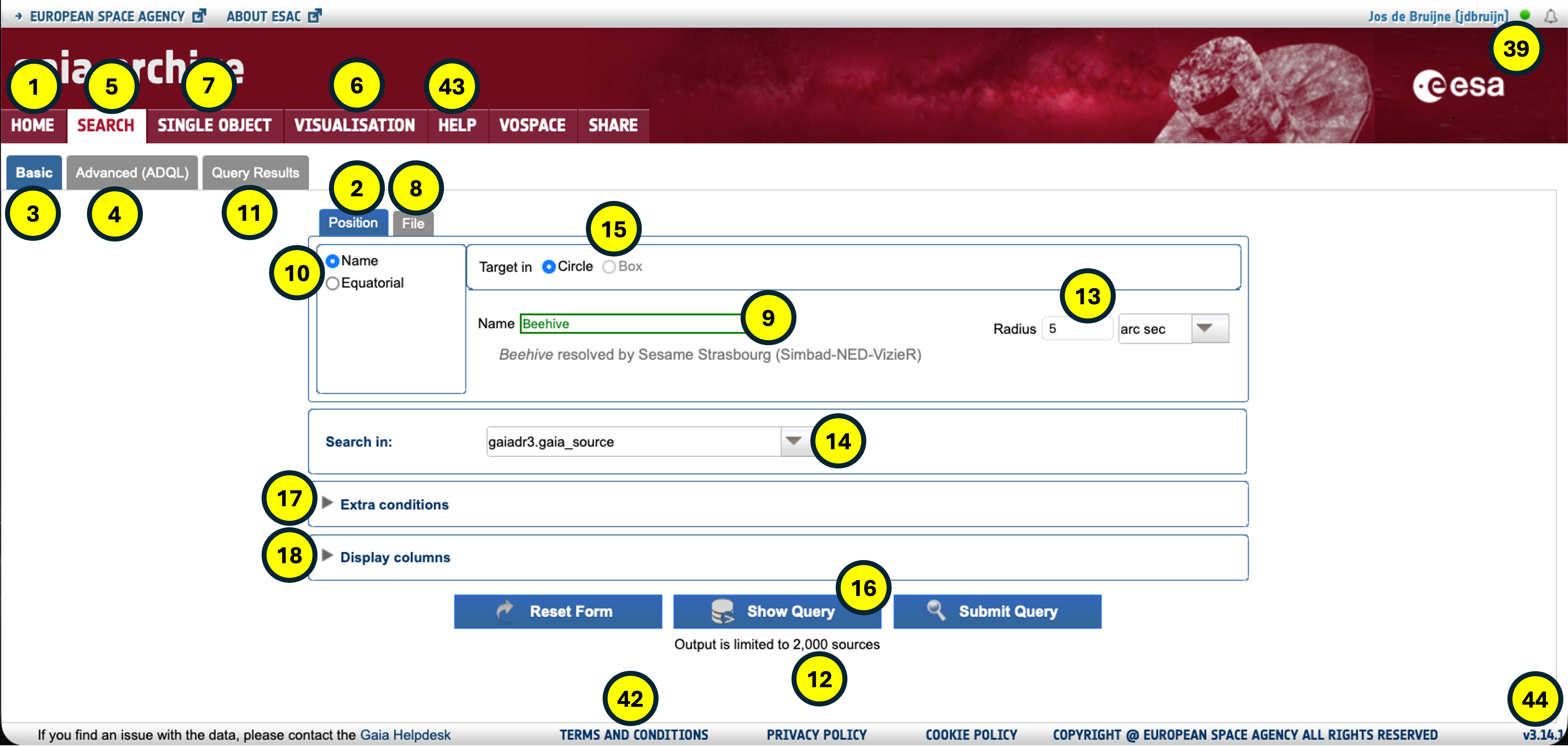}
    \caption{'SEARCH - Basic' tab of the \gaia\ ESA archive web GUI (Sect.~\ref{subsubsec:basic_search}). The functionalities highlighted by numbers in yellow circles are discussed in the main text.}
    \label{fig:webGUI_basic_search}
\end{figure*}

\subsection{User-defined ADQL functions (UDFs)}\label{subsec:UDFs}

User-defined functions (UDFs) are an extension of ADQL (Sect.~\ref{subsec:ADQL}). The \gaia\ archive offers two UDF types:
\begin{itemize}
    \item UDFs with an \fieldName{esdc\_} or \fieldName{gaia\_} pre-fix that only exist at ESDC, for instance \texttt{GAIA\_HEALPIX\_INDEX(n, source\_id)} that returns the HEALPix index of order $n$ for a given \fieldName{source\_id} (see Sects.~\ref{subsec:bulk_download} and \ref{subsec:HRD});
    \item UDFs with an \fieldName{ivo\_} pre-fix that have agreed-upon semantics and identical behaviour between different IVOA service providers such as ESDC and \href{https://www.g-vo.org/}{GAVO}. Examples are \texttt{IVO\_EPOCH\_PROP\_POS($\ldots$)} that propagates the celestial coordinates of an object to a user-provided epoch, and \texttt{IVO\_SIMBADPOINT($\ldots$)} that, for a user-provided source name or identifier, queries the \href{https://cds.unistra.fr/cgi-bin/Sesame}{CDS Sesame name resolver service} and returns the celestial coordinates at today's epoch.
\end{itemize}
The UDFs available in the \gaia\ archive and their syntax are declared on \url{https://gea.esac.esa.int/tap-server/tap/functions}. The IVOA \href{https://www.ivoa.net/documents/udf-catalogue/}{UDF catalogue}, including examples, is described in \citet{2024ivoa.spec.1107C}.

\section{Interfaces}\label{sec:interfaces}

\begin{figure*}[th]
    \centering
    \includegraphics[width=0.8\textwidth]{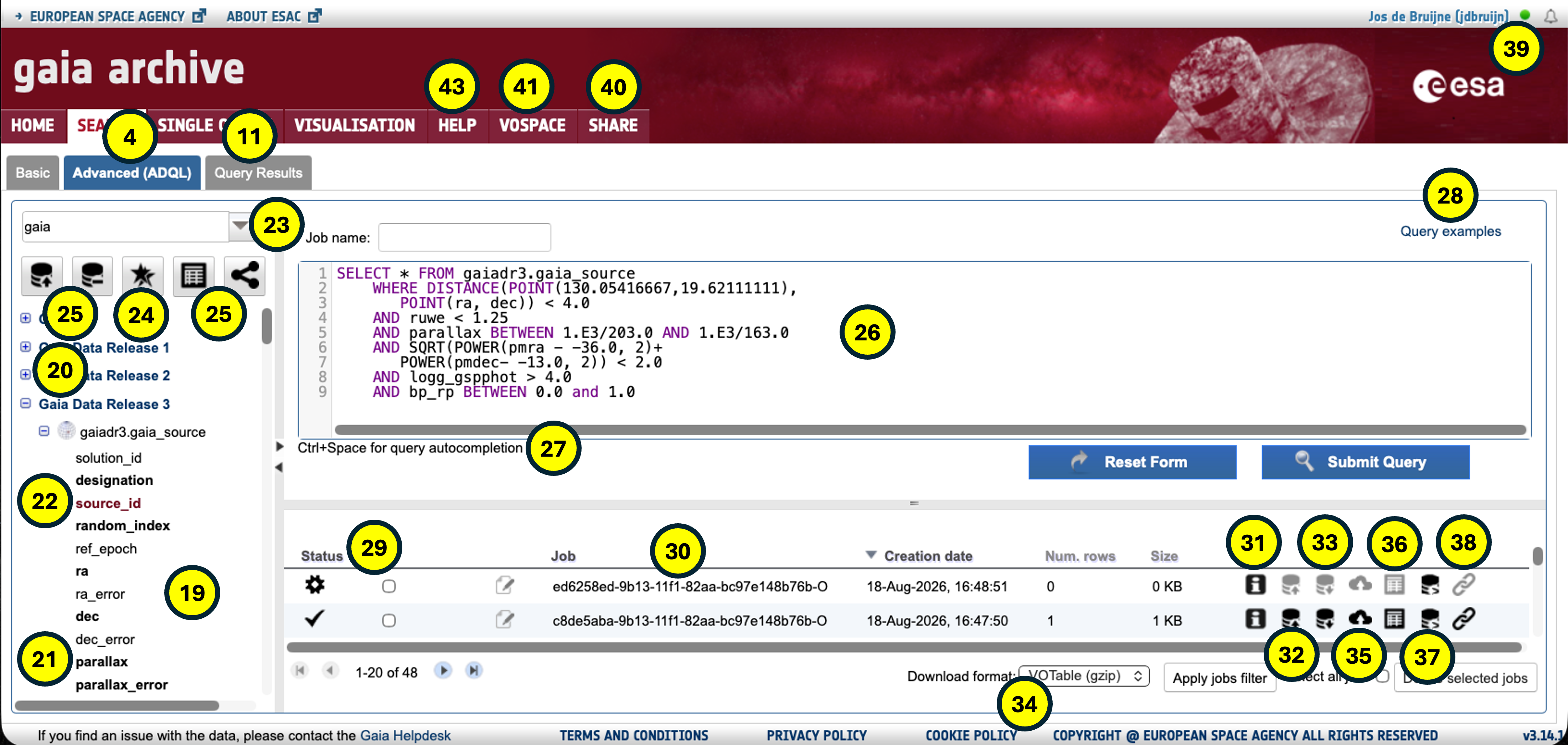}
    \caption{'SEARCH - Advanced (ADQL)' tab of the \gaia\ ESA archive web GUI (Sect.~\ref{subsubsec:advanced_search}). The functionalities highlighted by numbers in yellow circles are discussed in the main text.}
    \label{fig:webGUI_advanced_search}
\end{figure*}

Throughout the remainder of this paper, yellow-circled numbers like \yellowcircled{$n$} indicate features and functionalities that can be accessed in the archive as shown in Figs.~\ref{fig:webGUI_basic_search} and \ref{fig:webGUI_advanced_search}.

\subsection{Web GUI}\label{subsec:GUI}

The landing page \yellowcircled{1} of the \gaia\ ESA archive (GEA) is \url{https://archives.esac.esa.int/gaia/}. It features several cards linking to \gaia\ mission and \gaia\ DR4 resources (for instance 
the \href{https://www.cosmos.esa.int/web/gaia/data-release-4}{\gaia\ DR4 landing page}) plus several tabs for the main archive features, including a link to the \href{https://www.cosmos.esa.int/web/gaia-users/archive/release-notes}{archive release notes} \yellowcircled{44}. The basic \yellowcircled{3} and advanced \yellowcircled{4} search tabs within the 'SEARCH' tab \yellowcircled{5} are explained below while the visualisation and exploration tabs \yellowcircled{6}\yellowcircled{7} and tools are explained in Sect.~\ref{sec:tools}.

\subsubsection{Basic search}\label{subsubsec:basic_search}

The basic search form \yellowcircled{3}, under the tab 'SEARCH - Basic', is meant for quick access to data of single objects \yellowcircled{2} or short lists of objects \yellowcircled{8}, up to a few thousand sources (it is advisable to upload longer lists as user tables for joining or cross-matching them with the desirable table(s) in the archive). Unless a \gaia\ source identifier or designation is entered, the form queries the \href{https://cds.unistra.fr/cgi-bin/Sesame}{CDS Sesame name resolver service} \yellowcircled{9} for the user-provided name or coordinates \yellowcircled{10} and returns \yellowcircled{11} all matches (if needed, limited to the 2000 closest ones in angular separation on the sky \yellowcircled{12}) within the selected search radius ($5\arcsec$ by default \yellowcircled{13}) from the user-selected table (default \fieldName{gaiadr4.gaia\_source} \yellowcircled{14}). The form also supports box searches \yellowcircled{15} and properly takes into account that the Sesame name resolver returns source coordinates at epoch J2000.0 by propagating them to the reference epoch of the selected table (J2017.5 for \gaia\ DR4 tables \yellowcircled{16}). 'Extra conditions' \yellowcircled{17} on any field in the target table can be added (for instance, \texttt{parallax\_over\_error >= 10.0}) and the default selection of fields that are returned can be customised under 'Display columns' \yellowcircled{18}. The basic form only supports positional tables of non-solar-system objects, i.e., tables that contain source coordinates. Details and usage examples are provided \href{https://www.cosmos.esa.int/web/gaia-users/archive/extract-data\#SearchSingleSourceTutorial}{here}.

\subsubsection{Advanced (ADQL) search}\label{subsubsec:advanced_search}

The advanced search form \yellowcircled{4}, under the tab 'SEARCH - Advanced (ADQL)', consists of three panels.

On the left is the ADQL tables tree panel \yellowcircled{19} with expandable nodes that show all TAP tables served by the archive \yellowcircled{20}. Each data release is contained within a dedicated branch and has its own namespace (e.g., \fieldName{gaiadr4} for \gaia\ DR4; Sect.~\ref{sec:data}) with further sub-branches to visually guide the user through the many data products. Each table can be expanded to show all fields (columns). Field names that are displayed in bold font \yellowcircled{21} have an associated index defined in the database, which speeds up queries, while fields displayed in red font \yellowcircled{22} are primary keys, i.e., they only take unique values. When clicking on a table or a table field, a pop-up tooltip with metadata appears. This contains information on, for instance, the product size (number of rows) or the unit and short description of the field. Hyperlinks in the tooltips allow quick exploration ('Show first 20 rows', which opens the 'SEARCH - Query results' tab \yellowcircled{11}) or bring the user to the data model ('Click here for more information') that is part of the \href{https://gea.esac.esa.int/archive/documentation/GDR4/index.html}{on-line documentation}. At the top of the panel, access is provided to the external TAP feature (Sect.~\ref{subsec:external_TAP} \yellowcircled{23}), the cross-match tool (Sect.~\ref{subsec:xmatch} \yellowcircled{24}), and user-table management (upload, delete, edit, and share; Sect.~\ref{subsec:user_tables} \yellowcircled{25}).

On the top right is the ADQL query panel \yellowcircled{26}. This console takes free-text input (with a Ctrl+Space autocompletion feature \yellowcircled{27}) allowing users to write arbitrary queries for (asynchronous) execution. Didactic \href{https://gea.esac.esa.int/tap-server/tap/examples}{ADQL query examples} \yellowcircled{28}, which can be copied into the form upon a mouse click, are provided in the top-right corner (see also Sect.~\ref{sec:use_cases}); a regular web search will return ADQL cook books, cheat sheets, etc. Although the database has been optimised and indexes have been defined for many fields in many tables, (complex) queries may either time out or generate excessive amounts of data (see Sect.~\ref{sec:authenticated_users} and Table~\ref{tab:quotas} for the quotas that apply \yellowcircled{39}). Advice to proceed in such cases is given in Appendix~\ref{subsec:query_tips}. Parallel execution of queries is supported but limited as indicated in Table~\ref{tab:quotas}.

On the bottom right is the job results panel \yellowcircled{29} that contains one line per submitted ADQL query. Each query has a unique job identifier (e.g., '84ed18d2-f6c2-10f0-a3d5-bc97f148b76b-O' \yellowcircled{30}) that can be referenced in other queries. The job icons, from left to right, launch a multi-tab pop-up window with job details \yellowcircled{31}, including an error message in case of failed jobs, create a user table from the query output \yellowcircled{32}, download the job results \yellowcircled{33} in a user-selected format (e.g., \href{https://www.ivoa.net/documents/VOTable/}{VOTable}, \href{https://fits.gsfc.nasa.gov/fits_standard.html}{FITS}, or \href{https://github.com/astropy/astropy-APEs/blob/main/APE6.rst}{ECSV} \yellowcircled{34}), 
upload the job results to VOSpace for sharing (Sect.~\ref{subsubsec:VOSpace}; \yellowcircled{35}), 
display the job results \yellowcircled{36}, after which they open in the 'Query Results' tab \yellowcircled{11}, show the underlying ADQL query \yellowcircled{37}, and access the DataLink products for the sources and/or transits and/or crowded-field images that have been returned by the query (Sect.~\ref{subsec:DataLink}; \yellowcircled{38}).

More details and usage examples are provided \href{https://www.cosmos.esa.int/web/gaia-users/archive/extract-data\#ADQLsyntaxTutorial}{here}.

\subsection{Command line}\label{subsec:CLI}

The archive supports a command-line interface to the TAP+ and DataLink servers (\url{https://gea.esac.esa.int/tap-server/tap/} and \url{https://gea.esac.esa.int/data-server/datalink/links}, respectively). This interface supports all features (e.g., authenticated access, asynchronous queries, etc.). Usage examples, writing the output dataset to a file instead of the standard output (terminal/screen), are:
\begin{itemize}
\item \texttt{curl "https://gea.esac.esa.int/tap-server/tap/
sync?REQUEST=doQuery\&LANG=ADQL\&FORMAT=VOTable\&
QUERY=SELECT+TOP+5+source\_id,ra,dec+FROM+
gaiadr4.gaia\_source" > out.xml}
\item \texttt{curl "https://gea.esac.esa.int/data-server/
data?RETRIEVAL\_TYPE=EPOCH\_PHOTOMETRY\&ID= 30343944744320\&RELEASE=Gaia+DR4\&FORMAT=FITS" > out.fits}
\item \texttt{curl "https://gea.esac.esa.int/tap-server/
conesearch?TABLE=gaiadr4.gaia\_source\&IDCOL=
source\_id\&RACOL=ra\&DECCOL=dec\&RA=3.0\&DEC=
15.0\&SR=0.1" > out.xml}
\end{itemize}

The first command uses the TAP+ protocol and retrieves five rows from the \fieldName{gaiadr4.gaia\_source} table, limited to the fields \fieldName{source\_id}, \fieldName{ra}, and \fieldName{dec}, and stores the data in a VOTable file (\fieldName{out.xml}). The second command uses the DataLink protocol and retrieves the epoch photometry product for one specific source and stores the data in a FITS file (\fieldName{out.fits}). The third command uses the cone search protocol and retrieves all entries from \fieldName{gaiadr4.gaia\_source} that lie within a cone of (search) radius $0\fdg1$ centred on $(\alpha, \delta) = (3\fdg0, 15\fdg0)$ and stores the data in a VOTable (\fieldName{out.xml}). Further details and usage examples are provided \href{https://www.cosmos.esa.int/web/gaia-users/archive/programmatic-access\#CommandLine_Tap}{here}.

\subsection{Python (astroquery.gaia and Jupyter notebooks)}\label{subsec:astroquery}

While the standard IVOA TAP (Sect.~\ref{subsec:TAP}) protocol and other protocols have been implemented in the \href{https://pyvo.readthedocs.io/en/latest/}{PyVO} sub-package of astropy \citep{2022ApJ...935..167A}, the \href{https://astroquery.readthedocs.io/en/latest/gaia/gaia.html}{astroquery.gaia} package \citep{2019AJ....157...98G} provides a Python wrapper to the command-line interface described in Sect.~\ref{subsec:CLI}. This package covers all functionalities, i.e., anonymous and authenticated access (Sect.~\ref{sec:authenticated_users}), TAP+ and ADQL queries (Sects.~\ref{subsec:TAP} and \ref{subsec:ADQL}), and DataLink access (Sect.~\ref{subsec:DataLink}). A simple \texttt{from astroquery.gaia import Gaia} loads the package (see the \href{https://astroquery.readthedocs.io/en/latest/gaia/gaia.html}{documentation}) and example Jupyter notebooks, for instance to access DataLink products (Sect.~\ref{subsec:DataLink}) or to use the bulk-download repository (Sect.~\ref{subsec:bulk_download}), are available on GitHub at \url{https://github.com/esa/gaia-jupyter-notebooks}. The latter is a 'living repository' with evolving and growing contents. Further details and usage examples are provided \href{https://www.cosmos.esa.int/web/gaia-users/archive/notebooks}{here}.

\subsection{Bulk-download repository}\label{subsec:bulk_download}

In addition to \gaia\ DR4 being accessible through the \gaia\ archive, the \href{https://cdn.gea.esac.esa.int/}{bulk-download repository} represents a second, and independent access point. This repository contains the full dataset (with exceptions described in Appendix~\ref{subsec:golden_sample}), with a dedicated folder (and subfolders) per data product, formatted in (Apache) Parquet files with VO-compatible (scientific) metadata embedded using the \href{https://www.ivoa.net/documents/Notes/VOParquet/}{IVOA VOParquet} convention. Since the repository is served through a content delivery network (CDN) that stores the data in an object store, a command-line \texttt{wget {-}{-}recursive} does not work for bulk download. A curl-based shell script (available \href{https://www.cosmos.esa.int/web/gaia/faqs\#bulk-download-2020}{here}) is provided as alternative. A bulk download of a product, for instance the full \gaia\ DR4 \fieldName{gaia\_source} table (586~GB), just requires: \texttt{./bulk\_download.sh "gdr4/gaia\_source/"}.

In the repository, every source-based product uses the same partitioning of the data into folders and files that is based on a single reference product, namely \fieldName{all\_source\_astrometry} (see Appendix~\ref{subsec:partitioning} for the partitioning of non-source-based tables). The \gaia\ DR4 partitioning is based on sky position through the Hierarchical Equal Area iso-Latitude Pixelisation \citep[HEALPix;][]{2011ascl.soft07018G}. Across the sky, HEALPix tiles have different resolution levels (i.e., areas on the sky) in order to ensure they contain at most 3.5~million sources in \fieldName{all\_source\_astrometry} so that partitions can be loaded into memory for efficient parallel processing (see Appendix~\ref{sec:Iceberg}). The \gaia\ DR4 partitioning contains 1788 tiles of HEALPix levels between 2 and 6 (both included) and the largest partition of the \fieldName{gaia\_source} and \fieldName{all\_source\_astrometry} tables is $\sim$1~GB in Parquet files.

Further details and usage examples are provided \href{https://www.cosmos.esa.int/web/gaia-users/archive/extract-data#bulk_download}{here}.

\begin{table*}[th]
\caption{\gaia\ archive user quotas applicable at the time of publication. The up-to-date values can be found \href{https://www.cosmos.esa.int/web/gaia-users/archive/collaborate\#GaiaArchiveUserQuotas}{here}.}
\label{tab:quotas}
\centering
\begin{tabular}{l c c}
\hline\hline
Item & Anonymous & Authenticated\\
\hline
Synchronous query time-out & 60~sec & 60~sec\\
Asynchronous query time-out & 1~min & 120~min\\
Maximum number of queued queries & 50 & 50\\
Maximum number of active queries & 100 & 5\\
Maximum number of rows returned per query & 50\,000 & unlimited\\
Maximum number of sources per query for DataLink & 50 & 5000\\
Query (job) retention time & 24 h & unlimited\\
Persistent jobs (ADQL query output) & N/A & 20 GB\\
User tables & N/A & 1 GB\\
\hline
\end{tabular}
\tablefoot{The maximum number of active and queued queries for anonymous users is for the total pool of anonymous users at any given time.}
\end{table*}

\section{Authenticated users}\label{sec:authenticated_users}
 
The TAP+ protocol supports two access modes (cf.\ Sect.~\ref{subsec:TAP}):
\begin{itemize}
\item Anonymous: this is the standard mode in which a user can execute ADQL queries and upload VOTables to be used in 'on-the-fly' queries albeit such tables will be removed once the query has been executed. In this mode, query results only remain available for a limited amount of time (of order 24 hours).
\item Authenticated: after logging into the archive \yellowcircled{39}, ADQL queries and their results are private and associated to the user and remain permanently available (until deleted through user action). In addition, authenticated users can use the cross-match functionality in the archive (Sect.~\ref{subsec:xmatch}; \yellowcircled{24}) and they can persistently upload (user) tables \yellowcircled{25} in their private user space that can be used in queries as well as in cross-match operations and that can be shared with other users to enable collaboration (Sect.~\ref{subsec:collaboration}; \yellowcircled{40}).
\end{itemize}
Further details are provided \href{https://www.cosmos.esa.int/web/gaia-users/archive/collaborate\#CreateUpdateGaiaAccount}{here}.

\subsection{Self-registration}\label{subsec:self_registration}

With only a name and email address needed to (re)set a password (see Sect.~\ref{subsec:special_characters} for passwords with 'special characters'), users can self-register for an archive account at \url{https://www.cosmos.esa.int/web/gaia-users/register} \yellowcircled{39}. The user id is automatically created and consists of (up to) 8 characters, namely the first letter of the first name followed by (up to) seven letters of the family name (e.g., \fieldName{mwestend} for fictitious user Michaela Westendorp).

There are limits on how much data can be retrieved and stored and how long a time-demanding query can run before timing out. These limits are different for anonymous and authenticated users (Table~\ref{tab:quotas}). All quotas \yellowcircled{39} are defined and managed at user level and, in exceptional cases and upon demonstrated need, users can request (temporary) changes to their quotas by sending a motivated request to the \gaia\ Helpdesk (Sect.~\ref{subsec:helpdesk}; \yellowcircled{43}).

\subsection{User tables}\label{subsec:user_tables}

User-defined tables can be created either using the output of a query/job \yellowcircled{32} or by uploading external data \yellowcircled{25}, either from a file on local disk or from an external URL (see Sect.~\ref{subsec:special_characters} for table names with 'special characters'). Accepted formats are \href{https://www.ivoa.net/documents/VOTable/}{VOTable}, \href{https://fits.gsfc.nasa.gov/fits_standard.html}{FITS}, CSV, enhanced CSV (\href{https://github.com/astropy/astropy-APEs/blob/main/APE6.rst}{ECSV}), and \href{https://docs.astropy.org/en/latest/io/ascii/index.html}{ASCII}. Note that, due to the way in which tables (and their associated metadata) are stored in the archive, the storage space occupied by a table uploaded from local disk to the archive user space can be more than ten times larger than the size of the file on local disk. User tables appear in the namespace \fieldName{user\_{$\langle$}user\_id{$\rangle$}} (e.g., \fieldName{user\_mwestend} for fictitious user Michaela Westendorp) and can be used in queries exactly as if they were public tables. This allows to execute and refine complex queries in various steps. Positional user tables, i.e., tables containing celestial coordinates, can be used in the cross-match tool (Sect.~\ref{subsec:xmatch}).

Further details and usage examples are provided \href{https://www.cosmos.esa.int/web/gaia-users/archive/collaborate\#UploadUserTable}{here}.

\subsection{Collaboration}\label{subsec:collaboration}

The \gaia\ archive supports two independent tools allowing interactive analysis of query results by user-selected collaborators without the need for transferring or duplicating data. Both tools are only accessible to authenticated users (Sect.~\ref{subsec:self_registration}; \yellowcircled{39}).

\subsubsection{\gaia\ archive collaboration}\label{subsubsec:sharing}

Queries can be stored into the user space and shared with user groups. These groups can be created and maintained by the user themselves, for instance in the Web GUI tab 'SHARE' \yellowcircled{40}. The sharing mechanism generates notifications to the recipients. User tables of authenticated users are only visible to their owner and to those users with whom they have been shared. Tables shared with users do not count against their user-table quota (Table~\ref{tab:quotas}). Details and usage examples are provided \href{https://www.cosmos.esa.int/web/gaia-users/archive/collaborate\#ShareUserTable}{here}.

\subsubsection{VOSpace collaboration (discontinued)}\label{subsubsec:VOSpace}

In addition to the archive-based sharing mechanism described in Sect.~\ref{subsubsec:sharing}, an IVOA \href{https://www.ivoa.net/documents/VOSpace/}{VOSpace} \citep{2018ivoa.spec.0621G} instance was connected to the \gaia\ archive, accessible for instance in the Web GUI tab 'VOSPACE' \yellowcircled{41}. With \gaia\ DR4, the ESDC VOSpace service has been discontinued.

\section{Tools}\label{sec:tools}

In addition to the main search functionalities of the archive web GUI outlined in Sect.~\ref{subsec:GUI}, the archive contains various tools, summarised in this section.

\subsection{Cross-match}\label{subsec:xmatch}

The \gaia\ archive provides a geometrical cross-match service which allows users to carry out cross-matches between (user) tables with positional (celestial coordinate) information \yellowcircled{24}. This function is only available for authenticated users (Sect.~\ref{subsec:self_registration}). Details and examples are provided \href{https://www.cosmos.esa.int/web/gaia-users/archive/combine-with-other-data\#Xmatch_1_Sect2.3}{here}.

\subsection{Single-object visualisation and exploration}\label{subsec:single_object}

The \gaia\ archive web GUI features a single-object visualisation and exploration tool under the tab 'SINGLE OBJECT' \yellowcircled{7}. This tool, which is meant for exploration and not for deep scientific analyses and which only serves the most recent data release (i.e., \gaia\ DR4), offers a name resolver to find the object of interest, an ESASky widget, a table with various tabs listing selected measured and inferred quantities, and several interactive panels displaying BP/RP and RVS spectra, light curves (epoch photometry), etc. The user guide can be found \href{https://www.cosmos.esa.int/web/gaia-users/archive/single-object}{here.}

\subsection{External TAP}\label{subsec:external_TAP}

The widespread use of IVOA protocols by astronomical data centres allows discovering and querying any public data served by any external TAP server from within the \gaia\ archive \yellowcircled{23}. In particular, this includes tens of thousands of tables from the (refereed) literature that are served by CDS/VizieR \citep{2000A&AS..143...23O} through their \href{https://tapvizier.cds.unistra.fr/TAPVizieR/tap}{TAP server}. As an example, the 251 candidate Hyades cluster members identified in \cite{2018MNRAS.477.3197R} can be queried, after switching from the \gaia\ to the VizieR TAP server, using the ADQL query \texttt{SELECT * FROM "J/MNRAS/477/3197/table"}. The resulting job can subsequently be manipulated as local \gaia\ archive job results. Further details and examples are provided \href{https://www.cosmos.esa.int/web/gaia-users/archive/extract-data\#ad_feats_job_Sect_2}{here}.

\subsection{Bulk data visualisation}\label{subsec:GAVS}

In addition to the single-object visualisation tool (Sect.~\ref{subsec:single_object}; \yellowcircled{7}), the \gaia\ archive web GUI also features a visualisation and exploration tool for \gaia\ DR4 data in bulk under the tab 'VISUALISATION' \yellowcircled{6}. This \gaia\ archive visualisation service \citep[GAVS;][]{2017A&A...605A..52M} provides a low-latency, interactive, multi-panel visualisation workspace with linked views supporting, for instance, sky views based on an ESASky widget, histograms and scatter plots, and user tables. The user guide can be found \href{https://www.cosmos.esa.int/web/gaia-users/archive/visualisation}{here.}

\section{Miscellaneous}\label{sec:miscel}

\subsection{License, DOI, and credits and citations}\label{subsec:license_DOI_credits}

\gaia\ data are distributed under the \href{https://creativecommons.org/licenses/by-nc/3.0/igo/deed.en}{CC BY-NC 3.0 IGO} license \yellowcircled{42}. For details and guidelines concerning (commercial) use of the Gaia data, please see the \href{https://www.cosmos.esa.int/web/esdc/terms-and-conditions}{terms and conditions} for the use of data in and service of the \href{http://archives.esac.esa.int/}{ESA space science archives}.

Most datasets in the \href{http://archives.esac.esa.int/}{ESA space science archives}, including \gaia\ data in the \gaia\ archive, come with digital object identifiers \citep[DOIs;][]{2025ASPC..541..281S}. \href{https://www.ivoa.net/documents/Notes/DOI4Archives/}{DOIs} provide unique and permanent identifiers to provide stable, long-lasting links to digital objects, allowing users to easily locate and access them. \gaia\ data DOIs are provided \href{https://www.cosmos.esa.int/web/esdc/doi/gaia}{here}.

When using \gaia\ data, users are requested to acknowledge the entities that were involved in their creation. Each data release comes with its own acknowledgements and its own \href{https://www.cosmos.esa.int/web/gaia-users/credits}{credit and citation instructions}.

\subsection{ESA Datalabs science platform}\label{subsec:EDL}

\href{https://datalabs.esa.int/}{ESA Datalabs} \citep{2024sdm..book....1N} is ESA's Docker- and Kubernetes-based science platform, sitting on top of its astronomy, planetary science, and heliophysics datasets, that combines (big) data discovery and exploitation, open science, and collaborative research and processing services ('move your code to the data in your web browser'). Users can \href{https://www.cosmos.esa.int/web/datalabs}{self-register for an account} that comes with a private, persistent storage area. User files are private by default but can be shared with other registered users. ESA Datalabs also supports teams of users and team workspaces. ESA Datalabs offers a growing catalogue of (data) apps, including, for example, \href{https://www.star.bris.ac.uk/~mbt/topcat/}{TOPCAT}, \href{https://sites.google.com/cfa.harvard.edu/saoimageds9}{DS9}, and \href{https://jupyter.org}{JupyterLab}, as well as mission-specific apps. User-selected datasets can be added (mounted) to one's workspace after which they appear as just another folder accessible through a Jupyter notebook.

For \gaia\ DR4, ESA Datalabs offers a dedicated '\gaia\ DR4' app that opens with a welcome page explaining its contents of Jupyter notebook tutorials (Sect.~\ref{subsec:external_catalogues}) and guiding users to get started. The full \gaia\ DR4 dataset, i.e., the (bulk-download) file repository with Parquet files (Sect.~\ref{subsec:bulk_download}), can be mounted in ESA Datalabs and can hence be accessed directly without the need for (massive) data transfer.

\subsection{ESASky -- ESA's window to the universe}\label{subsec:ESASky}

\href{https://sky.esa.int/}{ESASky} \citep{2025ASPC..541....3B} is an ESDC-developed, browser-based, all-sky scientific discovery and exploration portal that, without barriers or the need of prior knowledge, provides open access to science-ready data products for cosmic objects across the electromagnetic spectrum from many astronomical space missions, including \href{https://www.esa.int/Science_Exploration/Space_Science/Hipparcos_overview}{Hipparcos} and \gaia. This all-inclusive interactive celestial atlas contains over 500\,000 images, 300\,000 spectra, and all 2 billion sources from the main \gaia\ DR4 \fieldName{gaia\_source} table as well as the \fieldName{crowded\_field\_source} table. The \href{https://www.cosmos.esa.int/web/esdc/esasky-interface\#TSVIEW}{ESASky time-series viewer}, making use of the DataLink protocol (Sect.~\ref{subsec:DataLink}), displays the \gaia\ DR4 field-of-view transit level epoch photometry (light curves) for the G, BP, and RP bands (from the \fieldName{epoch\_photometry} product). ESASky also offers a \href{https://www.cosmos.esa.int/web/esdc/esasky-skies}{\gaia\ (so far \gaia\ DR3-based) sky}, i.e., a Hierarchical Progressive Surveys \citep[\href{https://www.ivoa.net/documents/HiPS/}{HiPS};][]{2017ivoa.spec.0519F} background map intended for visualisation.

\subsection{Partner data centres}\label{subsec:partners}

\begin{figure*}
    \centering
    \includegraphics[width=0.67\textwidth]{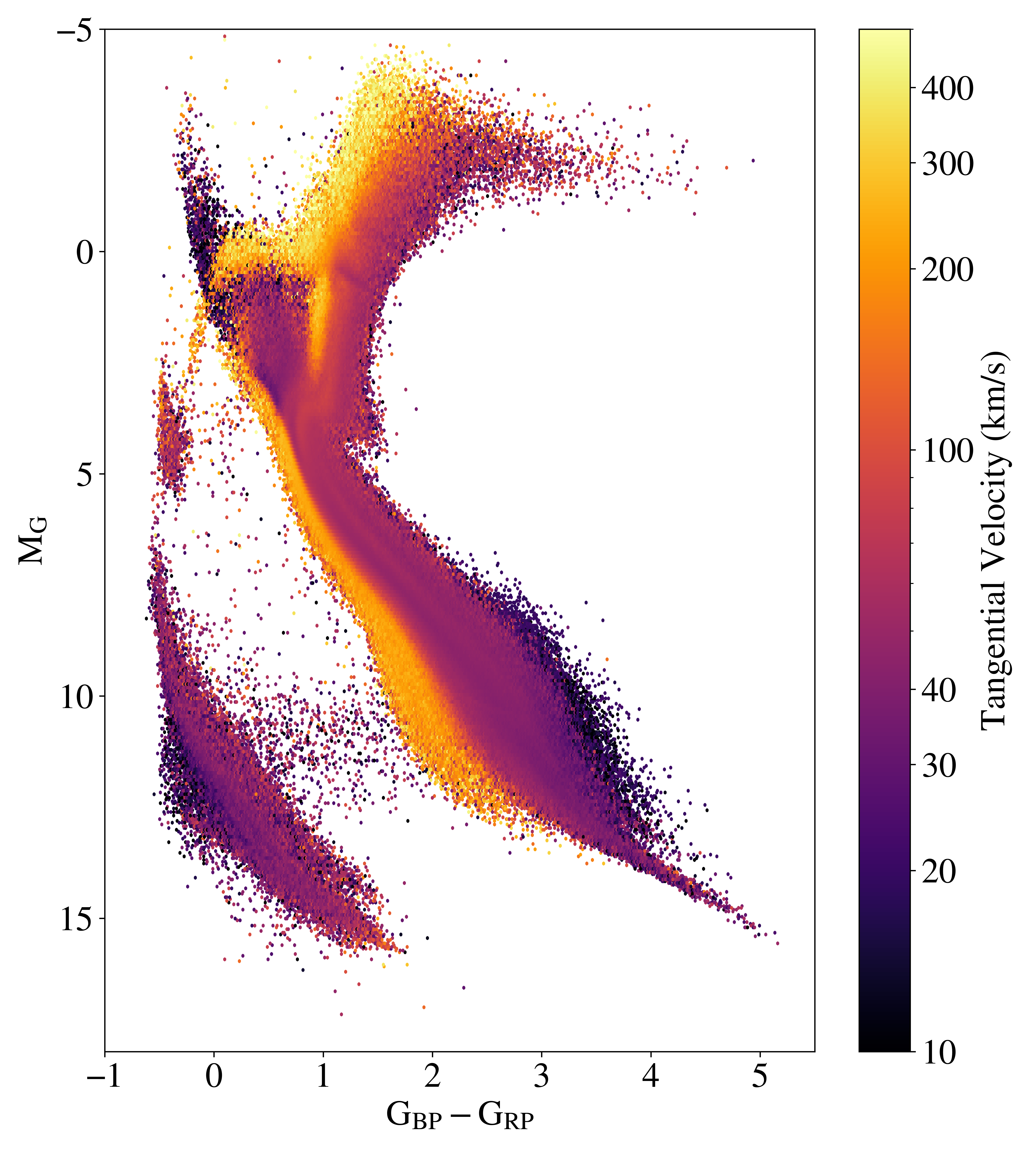}
    \caption{High-quality \gaia\ DR4 observational Hertzsprung--Russell diagram ($M_G$ versus $G_\mathrm{BP}-G_\mathrm{RP}$) with 18\,721\,026 sources (see Sect.~\ref{subsec:HRD}). The colour coding uses tangential velocity which naturally splits the main sequence and the giant branch into low-metallicity halo (large tangential velocity) and solar-metallicity disk stars (small tangential velocity).}
    \label{fig:HRD}
\end{figure*}

In addition to the \gaia\ ESA archive, which is the main and authoritative (legacy) repository of all \gaia\ data, several (DPAC) \href{https://www.cosmos.esa.int/web/gaia/data-access\#PartnerDataCentres}{partner data centres} offer access to (sometimes subsets of) the \gaia\ data. Some partners offer extra services, for instance integration of the \gaia\ DR4 source catalogue in \href{https://simbad.u-strasbg.fr/}{CDS/Simbad} \citep{2000A&AS..143....9W} or provision of tables through the Flatiron Institute Data Exploration and Comparison Hub \href{http://flathub.flatironinstitute.org/}{(Flathub)} science platform \citep{2022AAS...24021503H}.

\subsection{Affiliate data centres}\label{subsec:affiliates}

In addition to the \gaia\ ESA archive and the partner data centres (Sect.~\ref{subsec:partners}), some other institutes host a full (or sometimes partial) copy of the \gaia\ data. Some of these \href{https://www.cosmos.esa.int/web/gaia/data-access\#AffiliateDataCentres}{affiliate data centres} host a local copy for internal use only, whereas others make their copy available to the(ir local) community.

\subsection{Archive user guide and user support}\label{subsec:helpdesk}

Ample user support is available. Foremost, the \href{https://www.cosmos.esa.int/web/gaia-users/archive/help}{archive user guide} is accessible through the web GUI tab 'HELP' \yellowcircled{43}. The user guide describes all archive features in detail and provides many examples, including Jupyter notebook tutorials (Sect.~\ref{subsec:astroquery}). The \href{https://www.cosmos.esa.int/web/gaia}{\gaia\ Cosmos website} features an \href{https://gaia.esac.esa.int/gaiastatus/}{archive health status semaphore} and also contains an \href{https://www.cosmos.esa.int/web/gaia/faqs}{FAQ} and a list of \href{https://www.cosmos.esa.int/web/gaia/dr4-known-issues}{\gaia\  DR4 'known issues'} that are \emph{not} reported in the \href{https://www.cosmos.esa.int/web/gaia/dr4-papers}{papers} or \href{https://gea.esac.esa.int/archive/documentation/GDR4/index.html}{on-line documentation} that accompany the release. Remaining questions can be addressed to the \href{https://www.cosmos.esa.int/web/gaia/gaia-helpdesk}{\gaia\ Helpdesk}.

\section{\gaia\ DR4 use cases \& "what's new" in \gaia\ DR4}\label{sec:use_cases}

The \href{https://www.cosmos.esa.int/web/gaia-users/archive/help}{archive user guide} (Sect.~\ref{subsec:helpdesk}; \yellowcircled{43}) contains extensive material and guidance, for novice and experienced users, on archive features, ADQL, DataLink access, etc. This section is not meant to summarise this resource and/or to provide a gentle introduction but presents a number of real-life use cases and recommended approaches for them. It focuses on the workflow rather than on the specific interface (web GUI \yellowcircled{3}\yellowcircled{4}\yellowcircled{5}, command line, or astroquery.gaia; Sect.~\ref{sec:interfaces}). This section refers to a fictitious user Michaela Westendorp who self-registered for an archive account \yellowcircled{39} and was assigned user id \fieldName{mwestend} (see Sect.~\ref{subsec:self_registration}). This section concludes with a summary of changes in (the \gaia\ archive for) \gaia\ DR4 compared to \gaia\ DR3 (Sect.~\ref{subsec:what's_new}).

\subsection{I want to create a high-quality observational Hertzsprung--Russell diagram for well-behaved sources}\label{subsec:HRD}

In essence, this use case boils down to applying adequate filters on the \fieldName{gaiadr4.gaia\_source} table.

The first step involves basic filtering of \fieldName{gaia\_source} on astrometric and photometric quality criteria. For astrometry, we also filter on sources for which the signal-to-noise ratio of the parallax is sufficiently high ($>$$10$) such that the inverse of the measured parallax is an accurate, unbiased estimate of the distance \citep{2018A&A...616A...9L,2021AJ....161..147B}. We also filter on sources for which the renormalised unit weight error (RUWE) gives confidence that the \gaia\ DR4 astrometry is compatible with a single source \citep[\texttt{RUWE < 1.15};][]{2026MNRAS.548ag654G}. For photometry, we filter on sources for which the signal-to-noise ratio of the mean $G$, BP, and RP fluxes is high, using thresholds of 20 for BP and RP and 50 for the $G$-band.

The next filter only retains sources with negligible extinction and reddening. For this, following \citet{HRD_DR3}, we make use of a user table (Sect.~\ref{subsec:user_tables}) named \fieldName{user\_mwestend.lallement\_hpx7}. This table, which has been constructed in an offline exercise \citep[][]{van_wolde_2026_22129167} and subsequently uploaded to the archive, contains 196\,608 rows, one for each level-7 HEALPix index of the sky tessellation \cite{2011ascl.soft07018G}, and six columns: a counter, the coordinates of the centre of the HEALPix tile, the level-7 HEALPix index (\fieldName{hpx7}), and the parallax (\fieldName{par}, in mas) and associated distance (\fieldName{dist}, in pc) at which the accumulated monochromatic extinction at 550~nm (A550) along the line of sight from the Sun reaches $\text{A}550 = 0.05$~mag in the \gaia\ DR3 3D extinction model from \cite{2022A&A...661A.147L} (with high-galactic-latitude sight lines never reaching that value having $\text{par} = 0$). 

Finally, we filter on the {\it corrected} photometric flux excess factor \citep[$C^\ast$;][their sect.~9.4]{2021A&A...649A...3R}. This factor quantifies the ratio of the sum of the integrated BP and RP fluxes to the total $G$-band flux of the source, minus the same ratio for well-behaved single sources with the same $\text{BP} - \text{RP}$ colour index in low-density areas on the sky (this subtraction refers to the word {\it 'corrected'}). This quantity is close to 0 when the fluxes in all bands are consistent, indicative of a high-quality, unblended point source. The expected standard deviation of the corrected flux excess factor ($\sigma_{C^\ast}$) depends on $G$ magnitude \citep[][cf.\ their eq.~18 for \gaia\ DR3]{2021A&A...649A...3R}. We apply $\pm$$3\sigma$ clipping ($|C^\star| < 3\,\sigma_{C^\ast}$) after refitting the relation on the sample that results after applying all filters mentioned above. As already found by \cite{HRD_DR3} for \gaia\ DR3, AGB stars require special treatment in this clipping explaining why the AGB branch in our final sample is artificially under-represented.

All in all, anticipating to colour code the HRD with tangential velocity ($v_{\rm tan} = 4.74~ \text{pm}~ \text{parallax}^{-1}$) as proxy for metallicity and age, the above steps translate into this ADQL query:
\begin{verbatim}
SELECT g.source_id, g.bp_rp, g.phot_g_mean_mag +
  5.0*LOG10(g.parallax) - 10.0 AS m_g, 
  4.74 * pm / parallax AS v_tan
FROM gaiadr4.gaia_source AS g
JOIN user_mwestend.lallement_hpx7 AS ism
  ON ism.hpx = GAIA_HEALPIX_INDEX(7, g.source_id)
WHERE g.parallax_over_error > 10
  AND g.ruwe < 1.15
  AND g.parallax > ism.par
  AND g.phot_g_mean_flux_over_error > 50
  AND g.phot_rp_mean_flux_over_error > 20
  AND g.phot_bp_mean_flux_over_error > 20
  AND (g.unreliable_astrometry = 'False' OR
       g.unreliable_astrometry IS NULL) 
  AND (g.unreliable_g_photometry = 'False' OR
       g.unreliable_g_photometry IS NULL)
  AND ABS(GAIA_PHOT_BP_RP_EXCESS_FACTOR_CORR(
    g.phot_g_mean_flux, g.phot_bp_mean_flux,
    g.phot_rp_mean_flux, g.bp_rp, 'DR4')) <
    3.0 * (0.001827449 + 1.424312E-17 *
    POWER(g.phot_g_mean_mag, 11.940127))
\end{verbatim}
This query returns 18\,721\,026 sources in a few minutes and weighs 499~MB. Note the use of pre-computed fields (e.g., \fieldName{parallax\_over\_error} and \fieldName{bp\_rp}) and of the explicit \texttt{JOIN} + \texttt{ON} operator, both boosting query performance (Appendix~\ref{subsec:query_tips}), and of the user-defined functions \href{https://www.cosmos.esa.int/web/gaia-users/archive/writing-queries\#adql_syntax__S2.3}{\texttt{GAIA\_HEALPIX\_INDEX}} and \href{https://www.cosmos.esa.int/web/gaia-users/archive/writing-queries#adql_syntax__S2}{\texttt{GAIA\_PHOT\_BP\_RP\_EXCESS\_FACTOR\_CORR}} (Sect.~\ref{subsec:UDFs}).

The resulting observational Hertzsprung--Russell diagram is shown in Fig.~\ref{fig:HRD}, with \gaia\ DR2 and DR3 versions shown in \citet{2018A&A...616A..10G} and \citet{HRD_DR3}, respectively. The \gaia\ DR4 version shows, in addition to the tangential-velocity-segregated Milky Way populations, remarkable details linked to star formation and stellar evolution, including the red and asymptotic giant branches, the red clump, the blue horizontal branch, the white-dwarf Q-branch, young stellar objects above the main sequence, hot sub-dwarfs \citep{2022A&A...662A..40C}, blue stragglers, the cataclysmic variable hook \citep{2024A&A...683A.247D}, etc.

\subsection{I want to 'see' magnetic braking in the Beehive cluster}\label{subsec:magnetic_braking}

\begin{figure}
    \centering
    \includegraphics[width=\linewidth]{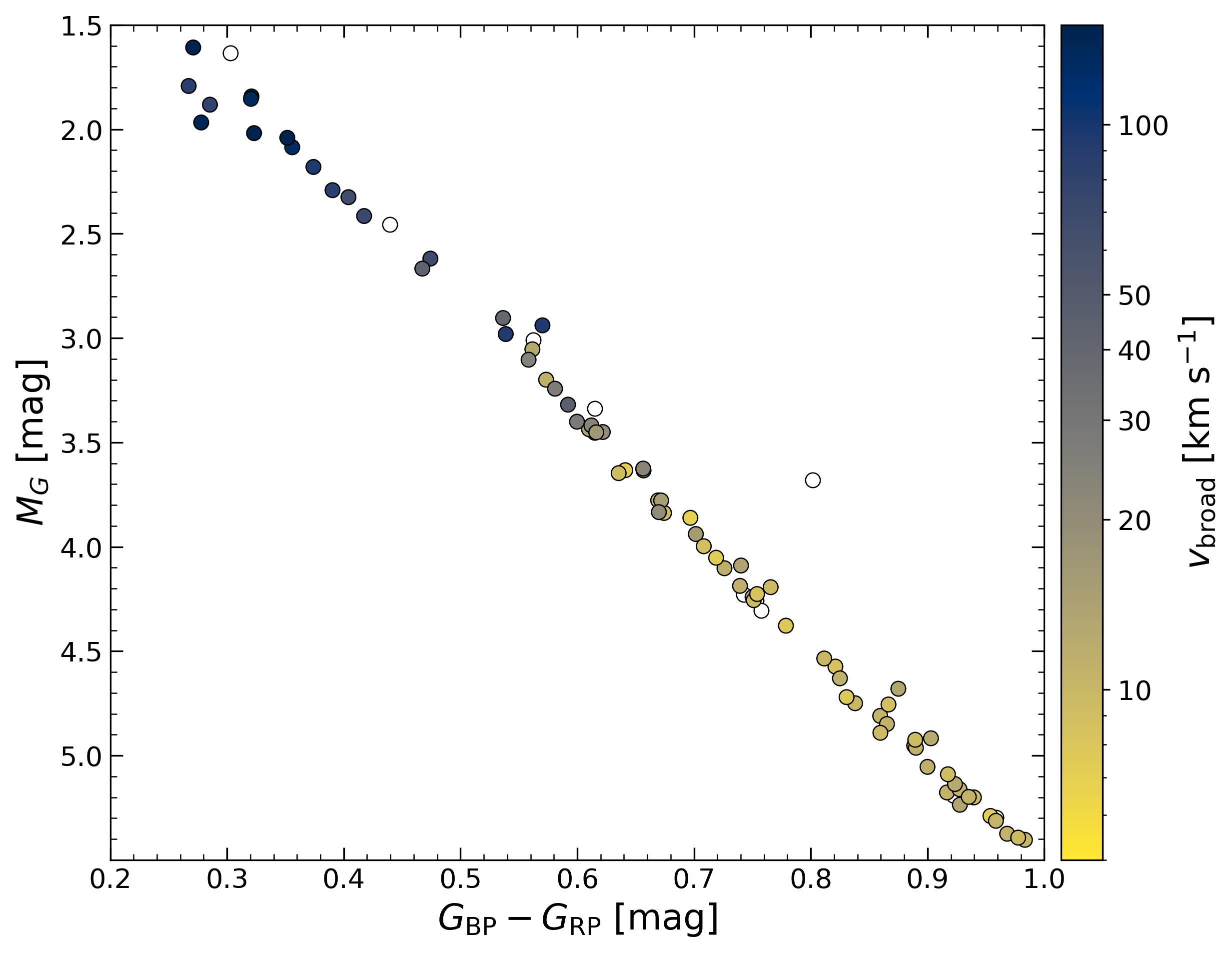}
    \caption{Absolute $G$-band magnitude versus $\text{BP}-\text{RP}$ colour index for 86 main-sequence candidate members of the Beehive cluster with $\text{BP}-\text{RP} \in [0,1]$~mag, colour coded by \fieldName{vbroad}, the rotational line broadening parameter extracted from RVS spectra. The open circles denote sources without \fieldName{vbroad} value.}
    \label{fig:Beehive}
\end{figure}

This use case consists of selecting the main-sequence members of the cluster, based on parallax and proper motion, and averaging the rotational broadening velocity parameter (\fieldName{vbroad}) extracted from the RVS spectra in bins of $\text{BP}-\text{RP}$ colour index. In this case, the two steps can be dealt with through two successive queries (connected through a user table or a job upload) but can also be combined as a query within a query:
\begin{verbatim}
SELECT bp_rp_index / 8 AS bp_rp_bin, rot, n
FROM (SELECT FLOOR(bp_rp * 8) AS bp_rp_index,
  AVG(vbroad) AS rot, COUNT(*) AS n
  FROM gaiadr4.gaia_source
    WHERE DISTANCE(IVO_SIMBADPOINT('Beehive'),
       POINT(ra, dec)) < 4.0
    AND ruwe < 1.15
    AND parallax BETWEEN 1.E3/203.0 AND 1.E3/163.0
    AND SQRT(POWER(pmra - -36.0, 2)+
       POWER(pmdec- -13.0, 2)) < 2.0
    AND logg > 4.0
    AND bp_rp BETWEEN 0.0 and 1.0
    GROUP BY bp_rp_index) AS candidate_members
ORDER BY bp_rp_bin ASC
\end{verbatim}

The inner query (with alias \texttt{AS candidate\_members}) selects, in the most simplistic way using a circle with 2~mas~yr$^{-1}$ radius in the vector-point diagram and a hard-coded distance range of 40~pc centred on the mean distance of the cluster, all well-behaved (\texttt{RUWE < 1.15}) non-giant candidate cluster members (\texttt{logg > 4.0}) of the Beehive cluster, also known as Praesepe or NGC 2632, using a cone search centred on the cluster coordinates on the sky from Simbad (based on the \texttt{IVO\_SIMBADPOINT} UDF; Sect.~\ref{subsec:UDFs}) and (rounded) values for the mean distance and proper motion from \cite{2025AJ....169..326L}. The celestial cone search (\texttt{WHERE DISTANCE($\ldots$) < 4.0}) uses a radius of $4^{\circ}$ which corresponds to $\sim$12~pc at the distance of the cluster centre \citep[cf.\ the 10.77~pc tidal radius in][]{2019A&A...627A...4R}. Again, due to the proximity of the cluster, parallaxes (even for the faintest objects) can reliably be inverted to distance estimates. This query returns 86 rows (candidate members).

The outer query does the actual binning of the \fieldName{vbroad} data in $\text{BP}-\text{RP}$ bins. The factor 8 generates bins of width $1/8=0.125$~mag in $\text{BP}-\text{RP}$. The full query runs in a few minutes and returns just six rows, representing the six populated $\text{BP}-\text{RP}$ bins in the selected interval $[0, 1]$. The averaged \fieldName{vbroad} values in each bin (\fieldName{rot}; Table~\ref{tab:magnetc_braking}; see also Fig.~\ref{fig:Beehive}) clearly show how magnetic braking -- the dynamo-driven process in stars with convective envelopes in which the magnetised wind removes angular momentum, slowing its rotation as it ages -- changes the broadening velocity of spectral lines at the Kraft break \citep[][and references therein]{2026arXiv260120008S} from above 100~km~s$^{-1}$ for early and mid-A-type stars ($\text{BP}-\text{RP} < 0.3$~mag) to $\sim$10~km~s$^{-1}$ for mid-F-type and less massive stars ($\text{BP}-\text{RP} > 0.6$~mag).

\begin{table}[ht]
\centering
\caption{Outcome of the query in Sect.~\ref{subsec:magnetic_braking}.}
\label{tab:magnetc_braking}
    \begin{tabular}{c r r}
    \hline\hline
    \fieldName{bp\_rp\_bin} &\fieldName{rot} &\fieldName{n}\\
    \hline
    0.250 & 132.6 &11\\
    0.375 &  67.4 & 6\\
    0.500 &  33.8 &16\\
    0.625 &  12.6 &16\\
    0.750 &   9.6 &17\\
    0.875 &  10.5 &20\\
    \hline
    \end{tabular}
    \tablefoot{The \fieldName{bp\_rp\_bin} value denotes the start of the $\text{BP}-\text{RP}$ bin; the Beehive cluster has negligible reddening/colour excess. The unit of the average rotational broadening (\fieldName{rot}) is km~s$^{-1}$. The last column denotes the number of candidate members in each bin, summing up to 86.}
\end{table}

\subsection{I want to construct a high-fidelity quasar sample}\label{subsec:QSOs}

\begin{figure}
    \centering
    \includegraphics[width=0.95\columnwidth]{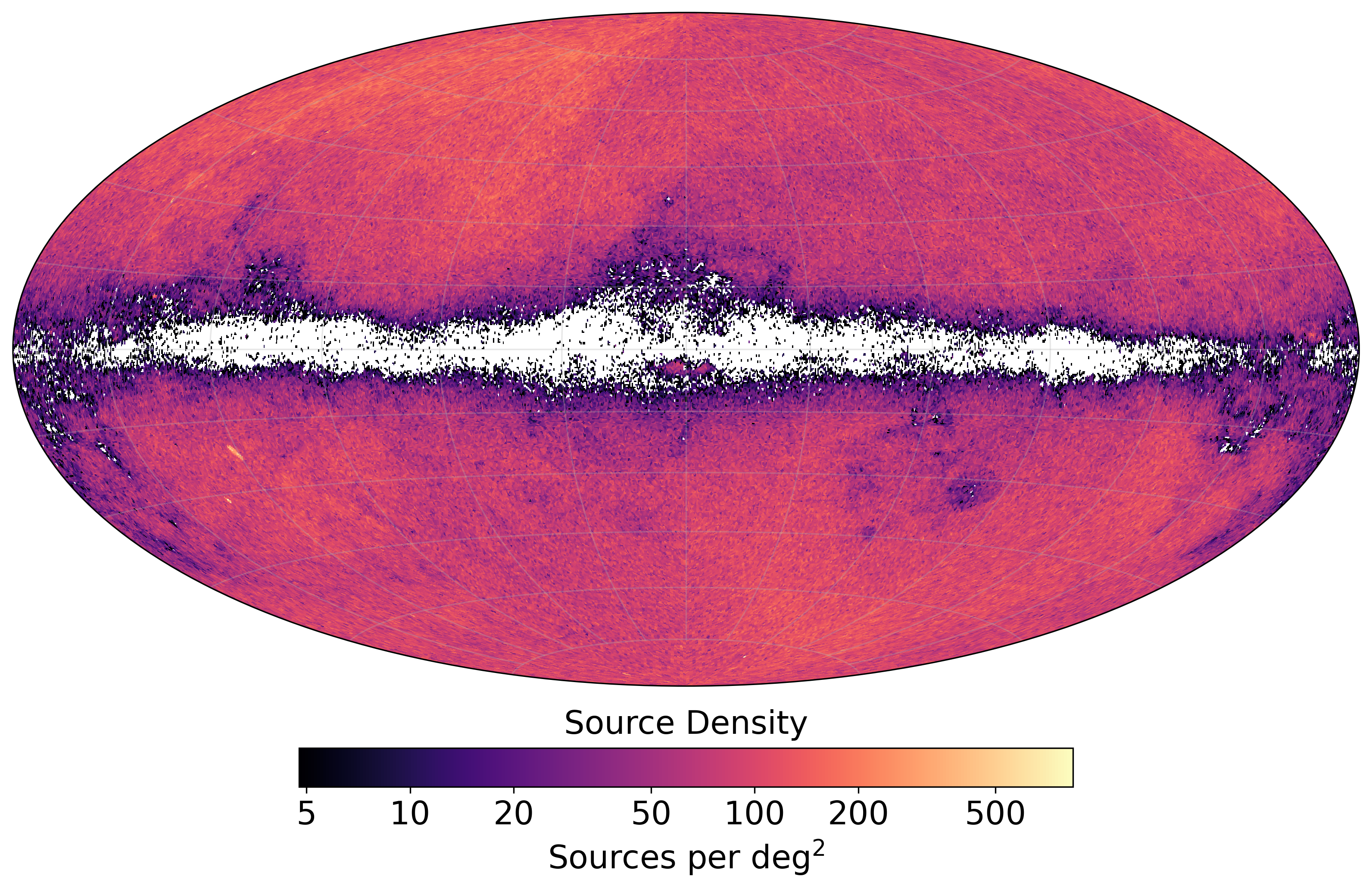}
    \caption{Sky distribution of the \gaia\ DR4 purer quasar subsample ($2\,919\,600$ sources) in the \fieldName{qso\_candidates} table. The source density is shown at HEALPixel level 7 ($\sim$0.210~deg$^2$ cells) in a Hammer–Aitoff projection in Galactic coordinates.}
    \label{fig:quasars_sky}
\end{figure}

The starting point for this use case is the \fieldName{gaiadr4.qso\_candidates} table, which defines the \gaia\ DR4 quasar {\it candidate} sample. This table integrates quasar results derived by various processing modules dedicated to extragalactic sources \citep[see section~9.5 in][]{DR4_release_paper}. By design, this sample favours completeness over purity, and thus contains contaminants such as stars and galaxies. Here, we aim to extract a purer quasar sample. 

\begin{figure*}
    \centering
    \includegraphics[width=\textwidth]{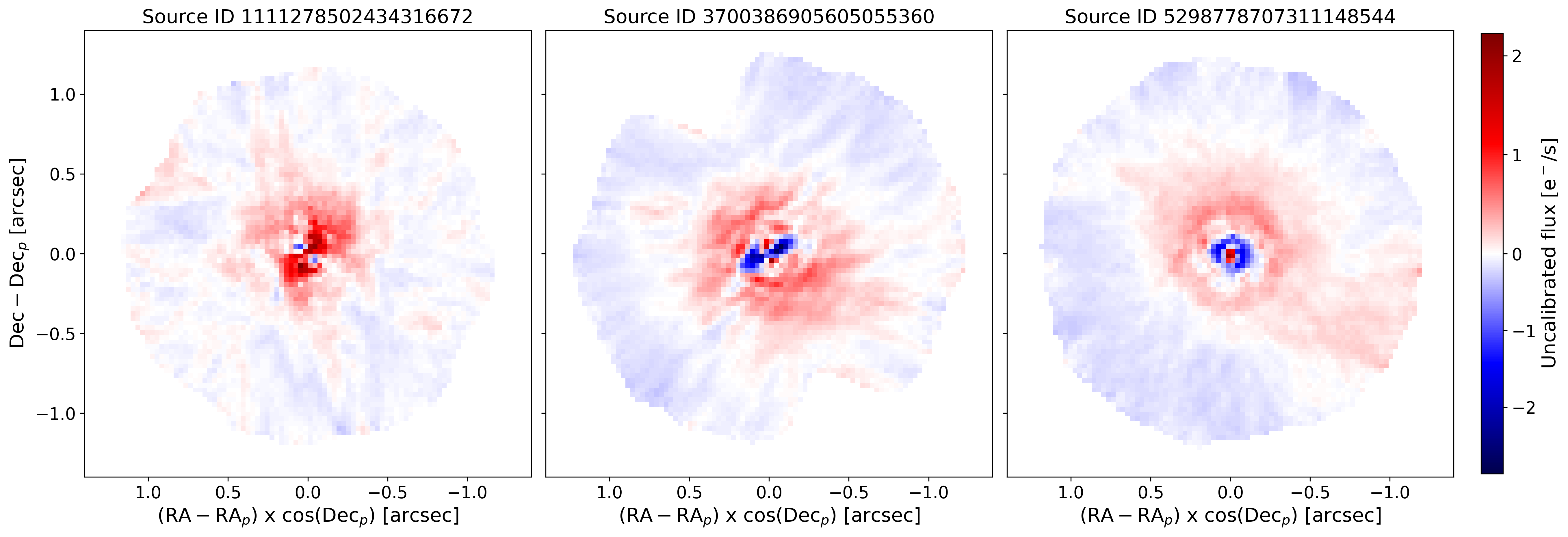}
    \caption{\gaia\ residual images \citep{DR4-DPACP-284} of three quasar candidates, from left to right: \gaia\ DR4 1111278502434316672 (a blazar), \gaia\ DR4 3700386905605055360 (3C~273), and \gaia\ DR4 5298778707311148544 (a Seyfert-1 galaxy). The coordinates are expressed as offsets in right ascension (RA) and declination (Dec) from the position of the source (denoted by the subscript $p$), located at the image centre $(0, 0)$. The colour map is scaled from the minimum flux (dark blue) to the maximum flux (dark red), with zero excess flux shown in white.}
    \label{fig:quasars_residual_images}
\end{figure*}

One approach is to restrict the selection to high-quality sources that have been used to define the \gaia\ DR4 celestial reference frame (CRF4) in \fieldName{gaiadr4.gaia_crf_source} \citep{DR4-DPACP-229}. This provides an astrometrically ultra-pure sample but excludes genuine quasars with spurious parallaxes or proper motions due to time-variable source structure or measurement noise, for instance. Instead, we construct a purer selection by taking the union of the samples from the \gaia\ DR4 modules that prioritise purity over completeness. Specifically, we retain sources that are included in \gaia\ CRF4 (\fieldName{gaia\_crf\_source = 'True'}). We also retain sources that underwent morphological analysis in the extended objects (EO) module (\fieldName{host\_galaxy\_flag != 4}). From the discrete source classifier (DSC), which uses spectroscopic (BP/RP), photometric, and astrometric data, we retain sources in the joint sample, i.e., those with a probability greater than 0.5 of being a quasar according to all DSC classifiers (\fieldName{classlabel\_dsc\_joint = 'quasar'}). We further retain sources classified as AGN by the Vari-classification module based on their photometric light curves (\fieldName{vari\_best\_class\_name = 'AGN'}). Finally, we retain sources with a measured fractional variability in the $G$-band (\fieldName{fractional\_variability\_g IS NOT NULL}). The following ADQL query joins these candidates with the \fieldName{gaia\_source} table to retrieve their basic data:
\begin{verbatim}
SELECT g.source_id, g.ra, g.dec, g.phot_g_mean_mag,
  g.phot_bp_mean_mag, g.phot_rp_mean_mag, g.pm
FROM gaiadr4.gaia_source AS g
JOIN gaiadr4.qso_candidates AS qso
  USING(source_id)
WHERE (qso.gaia_crf_source = 'True'
  OR qso.host_galaxy_flag != 4
  OR qso.classlabel_dsc_joint = 'quasar'
  OR qso.vari_best_class_name = 'AGN'
  OR qso.fractional_variability_g IS NOT NULL)
\end{verbatim}
This query executes within a few minutes and returns $2\,919\,600$ sources. We refer to this set as the \gaia\ DR4 purer quasar subsample and show its sky distribution in Galactic coordinates in Fig.~\ref{fig:quasars_sky}. The prominent white band along the Galactic plane highlights the `zone of avoidance' where dust extinction and stellar crowding hinder the detection and reliable identification of quasars at optical wavelengths.

The query result can be uploaded \yellowcircled{32} as a user table \fieldName{qso_query_final} in the user space \yellowcircled{39}, which can then be edited \yellowcircled{25} to flag its \fieldName{ra} and \fieldName{dec} columns as right ascension and declination. This creates positional database indexes on the coordinates, so they can be used efficiently in spatial queries.

Once uploaded, the table can be combined with any other \gaia\ DR4 table. As an example, joining it with \fieldName{gaiadr4.all_source_flags} and filtering on \fieldName{has_residual_image = 'True'} finds the sources with \gaia\ residual images \citep{DR4-DPACP-284}:
\begin{verbatim}
SELECT qso.source_id
FROM user_mwestend.qso_query_final AS qso
JOIN gaiadr4.all_source_flags AS flags
  USING(source_id)
WHERE flags.has_residual_image = 'True'
\end{verbatim}
This query identifies three quasar candidates with residual images which can be downloaded via the DataLink protocol \yellowcircled{38} in FITS format and \fieldName{DATAMODEL_STANDARD} structure (Appendix~\ref{sec:DataLink_tables}). Figure~\ref{fig:quasars_residual_images} shows the corresponding images, with 3C~273, the optically brightest quasar in the sky, in the middle panel. Its well-known optical jet \citep{1963Natur.197.1040S} extends from $\sim$12 to 22~arcseconds from the core, lying beyond the $\sim$1.3~arcsecond radius covered by the residual image.

\begin{figure*}
    \centering
    \includegraphics[width=\textwidth]{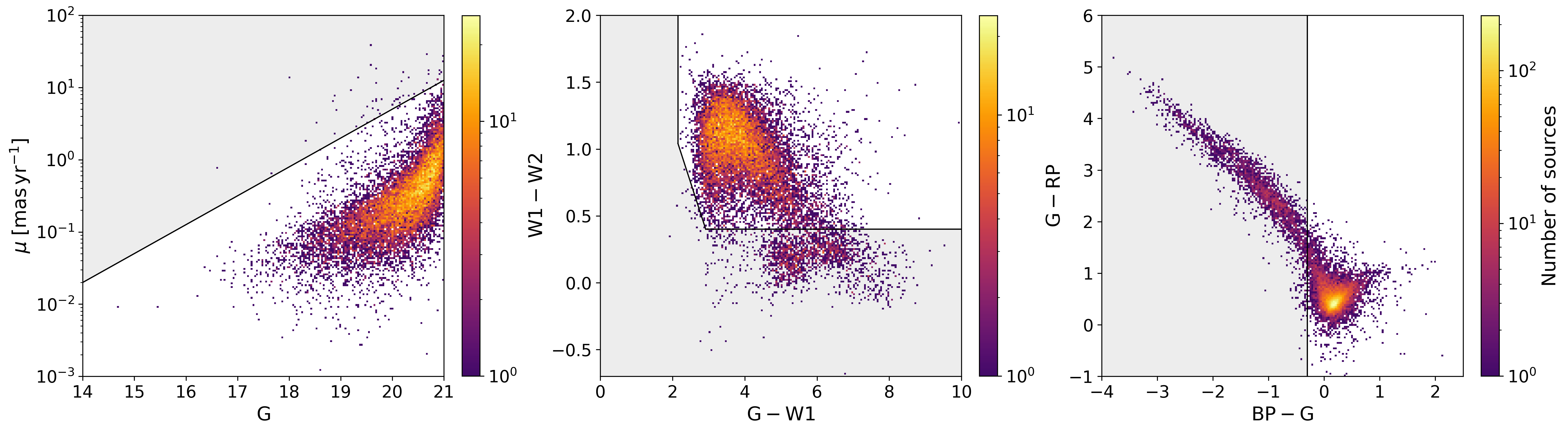}
    \caption{Quaia cuts overlaid on the Galactic-poles subsample ($15\,672$ sources). \textit{Left}: \gaia\ DR4 proper motion, $\mu$, vs $G$. \textit{Middle}: CatWISE–\gaia\ colour–colour diagram showing $W1-W2$ vs $G-W1$. \textit{Right}: \gaia\ colour–colour diagram showing $G-RP$ vs $BP-G$. The black lines indicate the Quaia cuts and the grey shaded region indicates where sources are excluded. The colour bar shows the number of sources on a logarithmic scale.}
    \label{fig:quaia_cuts}
\end{figure*}

Next, we explore how the purer quasar subsample can be further cleaned using astrometric and photometric criteria, following the Quaia approach by \cite{2024ApJ...964...69S}. We focus on two circular regions of radius $5^\circ$ centred on both the north and south Galactic poles, and cross-match the quasar candidates with the external CatWISE2020 catalogue (\fieldName{external.catwise2020}; Appendix~\ref{sec:external_catalogues}) using a maximum angular separation at source level of $1\arcsec$ to retrieve the WISE W1 (3.4~$\mu$m) and W2 (4.6~$\mu$m) magnitudes:
\begin{verbatim}
  SELECT qso.*, cw.w1mpro_pm, cw.w2mpro_pm
  FROM user_mwestend.qso_query_final AS qso
  JOIN external.catwise2020 AS cw
      ON DISTANCE(qso.ra, qso.dec, 
      cw.ra_icrs, cw.de_icrs) < 1.0/3600.0
  WHERE DISTANCE(qso.ra, qso.dec, 
  192.85948, 27.12825) <= 5.0
    AND DISTANCE(cw.ra_icrs, cw.de_icrs, 
    192.85948, 27.12825) <= 5.0
UNION
  SELECT qso.*, cw.w1mpro_pm, cw.w2mpro_pm
  FROM user_mwestend.qso_query_final AS qso
  JOIN external.catwise2020 AS cw
      ON DISTANCE(qso.ra, qso.dec, 
      cw.ra_icrs, cw.de_icrs) < 1.0/3600.0
  WHERE DISTANCE(qso.ra, qso.dec, 
  12.85948, -27.12825) <= 5.0
    AND DISTANCE(cw.ra_icrs, cw.de_icrs, 
    12.85948, -27.12825) <= 5.0
\end{verbatim}
This query executes within a few minutes and returns $15\,672$ sources, which we call the Galactic-poles subsample. Following \cite[][their eq.~1]{2024ApJ...964...69S}, we apply a cut on the \gaia\ DR4 proper motion ($\mu$), since quasars are expected to exhibit negligible proper motions due to their cosmic distances. This cut depends on the $G$-band magnitude, becoming less restrictive due to increased measurement noise: 
\begin{equation}
\mu < 10^{0.4(G-18.25)}\ \mathrm{[mas\,yr^{-1}]}.
\end{equation}
The left panel of Fig.~\ref{fig:quaia_cuts} shows the $G$–$\mu$ distribution of the Galactic-poles subsample, with the cut overlaid. The grey shading marks the excluded region which contains 59 sources.  This astrometric criterion cannot distinguish quasars from galaxies, which also exhibit negligible proper motions. We therefore apply additional colour cuts using \gaia\ DR4 and CatWISE2020 photometry. Stars typically exhibit bluer $W1-W2$ and $G-W1$ colours than quasars, while galaxies tend to have bluer $W1-W2$ but redder $G-W1$ colours, as well as bluer $BP-G$ and redder $G-RP$ colours. Following the Quaia colour cuts (eq.~3 of \citealt{2024ApJ...964...69S}), we retain sources satisfying:
\begin{eqnarray}
G-W1 &>& 2.15,\nonumber\\
W1-W2 &>& 0.4,\nonumber\\
BP-G &>& -0.3,\nonumber\\
(G-W1) + 1.2~ (W1-W2) &>& 3.4.
\end{eqnarray}
The middle and right panels of Fig.~\ref{fig:quaia_cuts} show the corresponding colour$-$colour distributions, with the above cuts overlaid. These cuts further exclude $2\,916$ sources in regions of the colour spaces occupied by galaxies (fig.~4 in \citealt{2024ApJ...964...69S}), thereby helping to remove potential galaxy contaminants. In total, the proper-motion and colour cuts exclude $2\,975$ of the $15\,672$ sources ($\sim$19\%) of the Galactic-poles subsample, yielding a further cleaned sample of \gaia\ DR4 quasar candidates.

\subsection{"What's new" in (the archive for) \gaia\ DR4}\label{subsec:what's_new}

The main changes in (the \gaia\ archive for) \gaia\ DR4 compared to \gaia\ DR3 can be summarised as:
\begin{itemize}
\item The main \fieldName{gaia\_source} table is no longer homogeneous but a general-purpose convenience table with astrometric, photometric, and spectroscopic data from mixed origins. The \fieldName{all\_source\_*} tables have been added to \gaia\ DR4 with homogeneous outputs of the main astrometric, photometric, and spectroscopic pipelines. See Appendix~\ref{sec:gaia_source} and \citet{DR4_release_paper} for details.
\item The \fieldName{gaia\_source\_lite} table, which was a column-wise reduced version of the \fieldName{gaiadr3.gaia\_source} catalogue, is no longer present for \gaia\ DR4 since it is not beneficial with the new, column-oriented database back-end (see also Appendix~\ref{sec:infrastructure}).
\item Parallel execution of queries is still supported but limited as indicated in Table~\ref{tab:quotas}. In addition, row and query time-out limits have been updated.
\item Pre-computed cross-matches with external catalogues are no longer provided and users are advised to use the {\it Gaia}\ DR3 cross-matches with \fieldName{gaiadr4.dr3_neighbourhood} as bridging table. See Appendix~\ref{sec:cross-match-workaround} for details.
\item The ESDC VOSpace service has been discontinued (Sect.~\ref{subsubsec:VOSpace}).
\item For \gaia\ DR4, the bulk-download repository contains (VO)Parquet instead of ECSV files. See Sect.~\ref{subsec:bulk_download} for details.
\item The partitioning of the bulk-download repository for \gaia\ DR4 is hierarchical, based on a HEALPix sky tessellation. See Sect.~\ref{subsec:bulk_download} and Appendix~\ref{subsec:partitioning} for details.
\item The bulk-download repository only contains high-signal-to-noise ('golden sample') subsets of the six large epoch datasets. See Appendix~\ref{subsec:golden_sample} for details.
\item The bulk-download repository contains a copy of the \fieldName{gaia\_source} table named \fieldName{gaia\_source\_with\_rv} that is limited to sources with full, six-dimensional phase-space information. See Appendix~\ref{subsec:gaia_source_rv} for details. 
\item In addition to \fieldName{source\_id}, the DataLink protocol has two new linking parameters, \fieldName{transit\_id} and \fieldName{image\_id}. See Sect.~\ref{subsec:DataLink} for details.
\item The names of the data structures in the DataLink protocol have changed from \fieldName{RAW} to \fieldName{DATAMODEL\_GAIA} and from \fieldName{INDIVIDUAL} to \fieldName{DATAMODEL\_STANDARD}. See Sect.~\ref{subsec:DataLink} and Table~\ref{tab:DataLink_left} for details.
\item The retrieval type for the \fieldName{mcmc\_samples\_gsp\_phot} DataLink product has changed from \fieldName{MCMC\_GSPPHOT} to \fieldName{MCMC\_GSP\_PHOT} (see Table~\ref{tab:DataLink_right}).
\end{itemize}

\section{Conclusions}\label{sec:conclusions}

The \gaia\ ESA archive is the primary and authoritative access point for all public \gaia\ DR4 data products. The archive serves the full data release, comprising 120 tabular products and 21 DataLink products, through standard IVOA protocols, ensuring FAIR, interoperable, and reproducible access to the data. 

The archive provides multiple and complementary access routes, including a web GUI, command-line and Python interfaces, a bulk-download repository based on VOParquet files, and integration with services such as ESASky and the ESA Datalabs science platform. In addition to data discovery and retrieval, it offers advanced functionalities including authenticated user spaces, data sharing and collaboration tools, cross-matching capabilities, access to external TAP servers, visualisation services, and extensive user support. 

Compared to \gaia\ DR3, the archive has evolved to support the significantly expanded volume (426~TB) and complexity of \gaia\ DR4, including a new data format (VOParquet), additional DataLink linking parameters and products, a hierarchical HEALPix-based bulk-download partitioning scheme, and a modernised, scalable back-end infrastructure. Together, these capabilities provide the astronomical community with efficient and guaranteed access to all public \gaia\ data releases.

\begin{acknowledgements}

The \gaia\ ESA archive development started around 2012 and many individuals, beyond the co-authors, have contributed to it over the years, in particular Christophe Arviset, Michal \v{D}urovi\v{c}, Jos\'{e} Hern\'{a}ndez, Fredrik H\"{u}lphers, Miguel Marcos Santos, Bruno Mer\'{\i}n, Pedro Osuna, and Daniel Tapiador. The \gaia\ archive visualisation service \citep[GAVS;][]{2017A&A...605A..52M} has been developed for the DPAC at CENTRA - University of Lisbon and Fork Research Portugal. The \gaia\ archive single-object visualisation tool and GAVS make use, through the ESASky widget, of Aladin Lite \citep{2025ASPC..538...97B}, a lightweight sky atlas developed by the Centre de Donn\'{e}es astronomiques de Strasbourg (CDS), Strasbourg Observatory, France. This work presents results from the European Space Agency (ESA) space mission \gaia. \gaia\ data are being processed by the \gaia\ Data Processing and Analysis Consortium (DPAC). Funding for the DPAC is provided by national institutions, in particular the institutions participating in the \gaia\ Multilateral Agreement (MLA). The \gaia\ mission website is \url{https://www.cosmos.esa.int/gaia}. The \gaia\ archive website is \url{https://archives.esac.esa.int/gaia}. The detailed list of acknowledgements for the \gaia\ mission and data processing can be found in \citet{DR4_release_paper} and at \url{https://gea.esac.esa.int/archive/documentation/GDR4/Miscellaneous/sec_acknowl}. Instructions for how to acknowledge the use of \gaia\ data are given at \url{https://www.cosmos.esa.int/web/gaia-users/credits}.
\end{acknowledgements}

\bibliographystyle{aa} 
\bibliography{gea} 

@MISC{2026gdr4.reptE..18U,
       author = {{Utrilla}, E. and {Escribano}, J.J. and {Mints}, A. and {et al.}},
        title = "{Gaia DR4 documentation Chapter 18: Consolidation}",
 howpublished = {Gaia DR4 documentation, European Space Agency; Gaia Data Processing and Analysis Consortium, online at \href{https://gea.esac.esa.int/archive/documentation/GDR4/index.html}{ESA}, id. 18},
         year = 2026,
        month = dec,
          eid = {18},
        pages = {18},
       adsurl = {https://ui.adsabs.harvard.edu/abs/2026gdr4.reptE..18U}
}

@MISC{2026gdr4.reptE..20M,
       author = {{Mora}, A.},
        title = "{Gaia DR4 documentation Chapter 20: Cross-match with external catalogues}",
 howpublished = {Gaia DR4 documentation, European Space Agency; Gaia Data Processing and Analysis Consortium, online at \href{https://gea.esac.esa.int/archive/documentation/GDR4/index.html}{ESA}, id. 20},
         year = 2026,
        month = dec,
          eid = {20},
        pages = {20},
       adsurl = {https://ui.adsabs.harvard.edu/abs/2026gdr4.reptE..20M}
}

@MISC{2026gdr4.reptE..21M,
       author = {{Mora}, A. and {de Bruijne}, J. and {Utrilla}, E. and {C\'anovas}, H. and {Massalkhi}, S.},
        title = "{Gaia DR4 documentation Chapter 21: Cross-match with \gaia\ DR3}",
 howpublished = {Gaia DR4 documentation, European Space Agency; Gaia Data Processing and Analysis Consortium, online at \href{https://gea.esac.esa.int/archive/documentation/GDR4/index.html}{ESA}, id. 20},
         year = 2026,
        month = dec,
          eid = {20},
        pages = {20},
       adsurl = {https://ui.adsabs.harvard.edu/abs/2026gdr4.reptE..21M}
}

@ARTICLE{2026MNRAS.548ag654G,
       author = {{Guerriero}, F. and {Penoyre}, Z. and {Brown}, A.~G.~A.},
        title = "{Nominal thresholds for good astrometric fits, and prospects for binary detectability, for the full extended Gaia mission}",
      journal = {\mnras},
         year = 2026,
        month = may,
       volume = {548},
       number = {2},
          eid = {stag654},
        pages = {stag654},
          doi = {10.1093/mnras/stag654},
archivePrefix = {arXiv},
       eprint = {2511.02476},
 primaryClass = {astro-ph.SR},
       adsurl = {https://ui.adsabs.harvard.edu/abs/2026MNRAS.548ag654G}
}

@INPROCEEDINGS{2019ASPC..521....3A,
       author = {{Arviset}, Christophe and {Baines}, Deborah and {Barbarisi}, Isa and {Besse}, Sebastien and {de Marchi}, Guido and {Martinez}, Beatriz and {Masson}, Arnaud and {Merin}, Bruno and {Salgado}, Jesus},
        title = "{From ISO to Gaia: a 20-years Journey through Data Archives Management}",
    booktitle = {Astronomical Data Analysis Software and Systems XXVI},
         year = 2019,
       editor = {{Molinaro}, Marco and {Shortridge}, Keith and {Pasian}, Fabio},
       series = {Astronomical Society of the Pacific Conference Series},
       volume = {521},
        month = oct,
        pages = {3},
       adsurl = {https://ui.adsabs.harvard.edu/abs/2019ASPC..521....3A}
}

@INPROCEEDINGS{2020ASPC..522..371A,
       author = {{Arviset}, Christophe and {Baines}, Deborah and {Barbarisi}, Isa and {Arevalo}, Maria and {Besse}, Sebastien and {Fernandez}, Monica and {Martinez}, Beatriz and {Masson}, Arnaud and {Merin}, Bruno and {Salgado}, Jesus and {Henar Sarmiento}, Maria and {de Marchi}, Guido},
        title = "{ESAC Science Archives and ESASky}",
    booktitle = {Astronomical Data Analysis Software and Systems XXVII},
         year = 2020,
       editor = {{Ballester}, Pascal and {Ibsen}, Jorge and {Solar}, Mauricio and {Shortridge}, Keith},
       series = {Astronomical Society of the Pacific Conference Series},
       volume = {522},
        month = apr,
        pages = {371},
       adsurl = {https://ui.adsabs.harvard.edu/abs/2020ASPC..522..371A}
}

@ARTICLE{2016A&A...595A...1G,
       author = {{Gaia Collaboration} and {Prusti}, T. and {de Bruijne}, J.~H.~J. and {Brown}, A.~G.~A. and {Vallenari}, A. and {Babusiaux}, C. and {Bailer-Jones}, C.~A.~L. and {Bastian}, U. and {Biermann}, M. and {Evans}, D.~W. and {Eyer}, L. and {Jansen}, F. and {Jordi}, C. and {Klioner}, S.~A. and {Lammers}, U. and {Lindegren}, L. and {Luri}, X. and {Mignard}, F. and {Milligan}, D.~J. and {Panem}, C. and {Poinsignon}, V. and {Pourbaix}, D. and {Randich}, S. and {Sarri}, G. and {Sartoretti}, P. and {Siddiqui}, H.~I. and {Soubiran}, C. and {Valette}, V. and {van Leeuwen}, F. and {Walton}, N.~A. and {Aerts}, C. and {Arenou}, F. and {Cropper}, M. and {Drimmel}, R. and {H{\o}g}, E. and {Katz}, D. and {Lattanzi}, M.~G. and {O'Mullane}, W. and {Grebel}, E.~K. and {Holland}, A.~D. and {Huc}, C. and {Passot}, X. and {Bramante}, L. and {Cacciari}, C. and {Casta{\~n}eda}, J. and {Chaoul}, L. and {Cheek}, N. and {De Angeli}, F. and {Fabricius}, C. and {Guerra}, R. and {Hern{\'a}ndez}, J. and {Jean-Antoine-Piccolo}, A. and {Masana}, E. and {Messineo}, R. and {Mowlavi}, N. and {Nienartowicz}, K. and {Ord{\'o}{\~n}ez-Blanco}, D. and {Panuzzo}, P. and {Portell}, J. and {Richards}, P.~J. and {Riello}, M. and {Seabroke}, G.~M. and {Tanga}, P. and {Th{\'e}venin}, F. and {Torra}, J. and {Els}, S.~G. and {Gracia-Abril}, G. and {Comoretto}, G. and {Garcia-Reinaldos}, M. and {Lock}, T. and {Mercier}, E. and {Altmann}, M. and {Andrae}, R. and {Astraatmadja}, T.~L. and {Bellas-Velidis}, I. and {Benson}, K. and {Berthier}, J. and {Blomme}, R. and {Busso}, G. and {Carry}, B. and {Cellino}, A. and {Clementini}, G. and {Cowell}, S. and {Creevey}, O. and {Cuypers}, J. and {Davidson}, M. and {De Ridder}, J. and {de Torres}, A. and {Delchambre}, L. and {Dell'Oro}, A. and {Ducourant}, C. and {Fr{\'e}mat}, Y. and {Garc{\'\i}a-Torres}, M. and {Gosset}, E. and {Halbwachs}, J.-L. and {Hambly}, N.~C. and {Harrison}, D.~L. and {Hauser}, M. and {Hestroffer}, D. and {Hodgkin}, S.~T. and {Huckle}, H.~E. and {Hutton}, A. and {Jasniewicz}, G. and {Jordan}, S. and {Kontizas}, M. and {Korn}, A.~J. and {Lanzafame}, A.~C. and {Manteiga}, M. and {Moitinho}, A. and {Muinonen}, K. and {Osinde}, J. and {Pancino}, E. and {Pauwels}, T. and {Petit}, J.-M. and {Recio-Blanco}, A. and {Robin}, A.~C. and {Sarro}, L.~M. and {Siopis}, C. and {Smith}, M. and {Smith}, K.~W. and {Sozzetti}, A. and {Thuillot}, W. and {van Reeven}, W. and {Viala}, Y. and {Abbas}, U. and {Abreu Aramburu}, A. and {Accart}, S. and {Aguado}, J.~J. and {Allan}, P.~M. and {Allasia}, W. and {Altavilla}, G. and {{\'A}lvarez}, M.~A. and {Alves}, J. and {Anderson}, R.~I. and {Andrei}, A.~H. and {Anglada Varela}, E. and {Antiche}, E. and {Antoja}, T. and {Ant{\'o}n}, S. and {Arcay}, B. and {Atzei}, A. and {Ayache}, L. and {Bach}, N. and {Baker}, S.~G. and {Balaguer-N{\'u}{\~n}ez}, L. and {Barache}, C. and {Barata}, C. and {Barbier}, A. and {Barblan}, F. and {Baroni}, M. and {Barrado y Navascu{\'e}s}, D. and {Barros}, M. and {Barstow}, M.~A. and {Becciani}, U. and {Bellazzini}, M. and {Bellei}, G. and {Bello Garc{\'\i}a}, A. and {Belokurov}, V. and {Bendjoya}, P. and {Berihuete}, A. and {Bianchi}, L. and {Bienaym{\'e}}, O. and {Billebaud}, F. and {Blagorodnova}, N. and {Blanco-Cuaresma}, S. and {Boch}, T. and {Bombrun}, A. and {Borrachero}, R. and {Bouquillon}, S. and {Bourda}, G. and {Bouy}, H. and {Bragaglia}, A. and {Breddels}, M.~A. and {Brouillet}, N. and {Br{\"u}semeister}, T. and {Bucciarelli}, B. and {Budnik}, F. and {Burgess}, P. and {Burgon}, R. and {Burlacu}, A. and {Busonero}, D. and {Buzzi}, R. and {Caffau}, E. and {Cambras}, J. and {Campbell}, H. and {Cancelliere}, R. and {Cantat-Gaudin}, T. and {Carlucci}, T. and {Carrasco}, J.~M. and {Castellani}, M. and {Charlot}, P. and {Charnas}, J. and {Charvet}, P. and {Chassat}, F. and {Chiavassa}, A. and {Clotet}, M. and {Cocozza}, G. and {Collins}, R.~S. and {Collins}, P. and {Costigan}, G.},
        title = "{The Gaia mission}",
      journal = {\aap},
         year = 2016,
        month = nov,
       volume = {595},
          eid = {A1},
        pages = {A1},
          doi = {10.1051/0004-6361/201629272},
archivePrefix = {arXiv},
       eprint = {1609.04153},
 primaryClass = {astro-ph.IM},
       adsurl = {https://ui.adsabs.harvard.edu/abs/2016A&A...595A...1G}
}

@ARTICLE{2017A&C....21...22S,
       author = {{Salgado}, J. and {Gonz{\'a}lez-N{\'u}{\~n}ez}, J. and {Guti{\'e}rrez-S{\'a}nchez}, R. and {Segovia}, J.~C. and {Dur{\'a}n}, J. and {Hern{\'a}ndez}, J.~L. and {Arviset}, C.},
        title = "{The ESA Gaia Archive: Data Release 1}",
      journal = {Astronomy and Computing},
         year = 2017,
        month = oct,
       volume = {21},
        pages = {22-26},
          doi = {10.1016/j.ascom.2017.08.002},
archivePrefix = {arXiv},
       eprint = {1710.10509},
 primaryClass = {astro-ph.IM},
       adsurl = {https://ui.adsabs.harvard.edu/abs/2017A&C....21...22S}
}

@INPROCEEDINGS{2023eas..conf.2186M,
       author = {{Mer{\'\i}n}, Bruno and {de Marchi}, Guido and {de Bruijne}, Jos and {Isaak}, Kate and {Bhatawdekar}, Rachana and {P{\'e}rez}, H{\'e}ctor and {Le{\'o}n}, Ignacio and {Baines}, Deborah and {Arviset}, Christophe},
        title = "{How the VO powers the archives at the ESAC Science Data Centre}",
    booktitle = {EAS2023, European Astronomical Society Annual Meeting},
         year = 2023,
        month = jul,
          eid = {2186},
        pages = {2186},
       adsurl = {https://ui.adsabs.harvard.edu/abs/2023eas..conf.2186M}
}

@INPROCEEDINGS{2020ASPC..527..385G,
       author = {{Gonz\'alez{\textendash}N\'u\~nez}, J. and {Salgado}, J. and {Gutierrez{\textendash}Sanchez}, R. and {Segovia}, J.~C. and {Duran}, J. and {Racero}, E. and {Marcos}, M. and {Mora}, A. and {Bakker}, J. and {Lammers}, U. and {Merin}, B. and {Arviset}, C. and {Aguado{\textendash}Agelet}, F.},
        title = "{Maximising Data Reach: Bringing the Gaia Dataset to the World}",
    booktitle = {Astronomical Data Analysis Software and Systems XXIX},
         year = 2020,
       editor = {{Pizzo}, R. and {Deul}, E.~R. and {Mol}, J.~D. and {de Plaa}, J. and {Verkouter}, H.},
       series = {Astronomical Society of the Pacific Conference Series},
       volume = {527},
        month = jan,
        pages = {385},
       adsurl = {https://ui.adsabs.harvard.edu/abs/2020ASPC..527..385G}
}

@MISC{2019ivoa.spec.0927D,
       author = {{Dowler}, Patrick and {Rixon}, Guy and {Tody}, Doug and {Demleitner}, Markus},
        title = "{Table Access Protocol Version 1.1}",
 howpublished = {IVOA Recommendation 27 September 2019},
         year = 2019,
        month = sep,
        pages = {927},
          doi = {10.5479/ADS/bib/2019ivoa.spec.0927D},
       adsurl = {https://ui.adsabs.harvard.edu/abs/2019ivoa.spec.0927D}
}

@MISC{2023ivoa.spec.1215M,
       author = {{Mantelet}, Gr{\'e}gory and {Morris}, Dave and {Demleitner}, Markus and {Dowler}, Pat and {Lusted}, Jeff and {Nieto-Santisteban}, Maria A. and {Ohishi}, Masatoshi and {O'Mullane}, William and {Ortiz}, Inaki and {Osuna}, Pedro and {Shirasaki}, Yuji and {Szalay}, Alexander},
        title = "{Astronomical Data Query Language Version 2.1}",
 howpublished = {IVOA Recommendation 15 December 2023},
         year = 2023,
        month = dec,
        pages = {1215},
          doi = {10.5479/ADS/bib/2023ivoa.spec.1215M},
       adsurl = {https://ui.adsabs.harvard.edu/abs/2023ivoa.spec.1215M}
}

@ARTICLE{2017A&A...605A..52M,
       author = {{Moitinho}, A. and {Krone-Martins}, A. and {Savietto}, H. and {Barros}, M. and {Barata}, C. and {Falc{\~a}o}, A.~J. and {Fernandes}, T. and {Alves}, J. and {Silva}, A.~F. and {Gomes}, M. and {Bakker}, J. and {Brown}, A.~G.~A. and {Gonz{\'a}lez-N{\'u}{\~n}ez}, J. and {Gracia-Abril}, G. and {Guti{\'e}rrez-S{\'a}nchez}, R. and {Hern{\'a}ndez}, J. and {Jordan}, S. and {Luri}, X. and {Merin}, B. and {Mignard}, F. and {Mora}, A. and {Navarro}, V. and {O'Mullane}, W. and {Sagrist{\`a} Sell{\'e}s}, T. and {Salgado}, J. and {Segovia}, J.~C. and {Utrilla}, E. and {Arenou}, F. and {de Bruijne}, J.~H.~J. and {Jansen}, F. and {McCaughrean}, M. and {O'Flaherty}, K.~S. and {Taylor}, M.~B. and {Vallenari}, A.},
        title = "{Gaia Data Release 1. The archive visualisation service}",
      journal = {\aap},
         year = 2017,
        month = sep,
       volume = {605},
          eid = {A52},
        pages = {A52},
          doi = {10.1051/0004-6361/201731059},
archivePrefix = {arXiv},
       eprint = {1708.00195},
 primaryClass = {astro-ph.IM},
       adsurl = {https://ui.adsabs.harvard.edu/abs/2017A&A...605A..52M}
}

@INPROCEEDINGS{2025ASPC..541....3B,
       author = {{Baines}, Deborah and {Mer{\'\i}n}, Bruno and {L{\'o}pez-Caniego}, Marcos and {Norman}, Henrik and {Matsson}, Philip and {Espinosa}, Javier and {Puga}, Elena and {Marantos}, Alexandros},
        title = "{ESASky: Unveiling the Universe Through Multi-Wavelength and Time Domain Exploration}",
    booktitle = {Astronomical Society of the Pacific Conference Series},
         year = 2025,
       editor = {{Jacques}, Alice and {Seaman}, Robert and {Gandilo}, Natalie and {Linder}, Tyler},
       series = {Astronomical Society of the Pacific Conference Series},
       volume = {541},
        month = oct,
        pages = {3},
          doi = {10.26624/NGAI6509},
       adsurl = {https://ui.adsabs.harvard.edu/abs/2025ASPC..541....3B}
}

@software{2019ascl.soft05008K,
       author = {{Koposov}, S. and {Bartunov}, O.},
        title = "{Q3C: A PostgreSQL package for spatial queries and cross-matches of large astronomical catalogs}",
 howpublished = {Astrophysics Source Code Library, record ascl:1905.008},
         year = 2019,
        month = may,
          eid = {ascl:1905.008},
archivePrefix = {ascl},
       eprint = {1905.008},
       adsurl = {https://ui.adsabs.harvard.edu/abs/2019ascl.soft05008K}
}

@MISC{2016ivoa.spec.1024H,
       author = {{Harrison}, P.~A. and {Rixon}, G.},
        title = "{Universal Worker Service Pattern Version 1.1}",
 howpublished = {IVOA Recommendation 24 October 2016},
         year = 2016,
        month = oct,
        pages = {1024},
          doi = {10.5479/ADS/bib/2016ivoa.spec.1024H},
       adsurl = {https://ui.adsabs.harvard.edu/abs/2016ivoa.spec.1024H}
}

@INPROCEEDINGS{2004ASPC..314..225C,
       author = {{Chilingarian}, I. and {Bartunov}, O. and {Richter}, J. and {Sigaev}, T.},
        title = "{PostgreSQL: the Suitable DBMS Solution for Astronomy and Astrophysics}",
    booktitle = {Astronomical Data Analysis Software and Systems (ADASS) XIII},
         year = 2004,
       editor = {{Ochsenbein}, Francois and {Allen}, Mark G. and {Egret}, Daniel},
       series = {Astronomical Society of the Pacific Conference Series},
       volume = {314},
        month = jul,
        pages = {225},
       adsurl = {https://ui.adsabs.harvard.edu/abs/2004ASPC..314..225C}
}

@MISC{2018ivoa.spec.0621G,
       author = {{Graham}, Matthew and {Major}, Brian and {Morris}, Dave and {Rixon}, Guy and {Dowler}, Pat and {Schaaff}, Andr{\'e} and {Tody}, Doug},
        title = "{VOSpace Version 2.1}",
 howpublished = {IVOA Recommendation 21 June 2018},
         year = 2018,
        month = jun,
        pages = {621},
          doi = {10.5479/ADS/bib/2018ivoa.spec.0621G},
       adsurl = {https://ui.adsabs.harvard.edu/abs/2018ivoa.spec.0621G}
}

@ARTICLE{DR4_release_paper,
       author = {{Gaia Collaboration} and {Brown}, A.~G.~A. and {et al.}},
        title = "{Gaia Data Release 4: Summary of the content and survey properties}",
      journal = {\aap},
         year = 2026,
        month = dec,
       volume = {},
          eid = {in press},
        pages = {in press}
}

@article{DR4-DPACP-284,
        author = {{Harrison}, D.L. and {C\'{a}novas}, H. and {Hodgkin}, S.T.},
        title = "{Gaia Data Release 4: Diffuse light imaging}",
        year = 2026,
        journal = {in press}
}

@article{DR4-DPACP-229,
        author = {{Klioner}, S. and {Gerlach}, E. and {lindegren}, L. and {Mignard}, F.},
        title = "{Gaia Data Release 4: Gaia Celestial Reference Frame 4}",
        year = 2026,
        journal = {in press}
}

@dataset{van_wolde_2026_22129167,
  author       = {Van Wolde, I.A. and
                  de Bruijne, Jos and
                  Brown, Anthony},
  title        = {Gaia ESA Archive user table for 3D dust map of
                   Lallement et al. (2022), \url{https://doi.org/10.5281/zenodo.22129167}'
                  },
  month        = aug,
  year         = 2026,
  publisher    = {Zenodo},
  version      = {1.0},
  doi          = {10.5281/zenodo.22129167},
  url          = {https://doi.org/10.5281/zenodo.22129167},
}

@ARTICLE{1963Natur.197.1040S,
       author = {{Schmidt}, M.},
        title = "{3C 273 : A Star-Like Object with Large Red-Shift}",
      journal = {\nat},
         year = 1963,
        month = mar,
       volume = {197},
       number = {4872},
        pages = {1040},
          doi = {10.1038/1971040a0},
       adsurl = {https://ui.adsabs.harvard.edu/abs/1963Natur.197.1040S}
}

@ARTICLE{HRD_DR3,
       author = {{Van Wolde}, I.A. and {de Bruijne}, J.H.J. and {Brown}, A.G.A. },
        title = "{A high-fidelity observational Hertzsprung-Russell diagram from Gaia DR3: A reproducible field sample for morphological studies, model comparison, and outreach}",
      journal = {PASP},
         year = 2026,
        month = {},
       volume = {},
          eid = {submitted},
        pages = {submitted}
}

@INPROCEEDINGS{2001misk.conf..631K,
       author = {{Kunszt}, Peter Z. and {Szalay}, Alexander S. and {Thakar}, Aniruddha R.},
        title = "{The Hierarchical Triangular Mesh}",
    booktitle = {Mining the Sky},
         year = 2001,
       editor = {{Banday}, Anthony J. and {Zaroubi}, Saleem and {Bartelmann}, Matthias},
        month = jan,
        pages = {631},
          doi = {10.1007/10849171_83},
       adsurl = {https://ui.adsabs.harvard.edu/abs/2001misk.conf..631K}
}

@INPROCEEDINGS{2005ASPC..347...29T,
       author = {{Taylor}, M.~B.},
        title = "{TOPCAT \& STIL: Starlink Table/VOTable Processing Software}",
    booktitle = {Astronomical Data Analysis Software and Systems XIV},
         year = 2005,
       editor = {{Shopbell}, P. and {Britton}, M. and {Ebert}, R.},
       series = {Astronomical Society of the Pacific Conference Series},
       volume = {347},
        month = dec,
        pages = {29},
       adsurl = {https://ui.adsabs.harvard.edu/abs/2005ASPC..347...29T}
}

@MISC{2023ivoa.spec.1215B,
       author = {{Bonnarel}, Fran{\c{c}}ois and {Dowler}, Patrick and {Michel}, Laurent and {Demleitner}, Markus and {Taylor}, Mark},
        title = "{IVOA DataLink Version 1.1}",
 howpublished = {IVOA Recommendation 15 December 2023},
         year = 2023,
        month = dec,
        pages = {1215},
          doi = {10.5479/ADS/bib/2023ivoa.spec.1215B},
       adsurl = {https://ui.adsabs.harvard.edu/abs/2023ivoa.spec.1215B}
}

@MISC{2008ivoa.specQ0222P,
       author = {{Plante}, Raymond and {Williams}, Roy and {Hanisch}, Robert and {Szalay}, Alex},
        title = "{Simple Cone Search Version 1.03}",
 howpublished = {IVOA Recommendation 22 February 2008},
         year = 2008,
        month = feb,
        pages = {222},
          doi = {10.5479/ADS/bib/2008ivoa.specQ0222P},
archivePrefix = {arXiv},
       eprint = {1110.0498},
 primaryClass = {astro-ph.IM},
       adsurl = {https://ui.adsabs.harvard.edu/abs/2008ivoa.specQ0222P}
}

@MISC{2024ivoa.spec.1107C,
       author = {{Juaristi Campillo}, Jon and {Demleitner}, Markus and {Civera}, Tamara},
        title = "{Catalogue of ADQL User Defined Functions Version 1.2}",
 howpublished = {IVOA Endorsed Note 07 November 2024},
         year = 2024,
        month = nov,
        pages = {1107},
       adsurl = {https://ui.adsabs.harvard.edu/abs/2024ivoa.spec.1107C}
}

@MISC{2025ivoa.spec.0116O,
       author = {{Ochsenbein}, Fran{\c{c}}ois and {Taylor}, Mark and {Donaldson}, Tom and {Williams}, Roy and {Davenhall}, Clive and {Demleitner}, Markus and {Durand}, Daniel and {Fernique}, Pierre and {Giaretta}, David and {Hanisch}, Robert and {McGlynn}, Tom and {Szalay}, Alez and {Wicenec}, Andreas},
        title = "{VOTable Format Definition Version 1.5}",
 howpublished = {IVOA Recommendation 16 January 2025},
         year = 2025,
        month = jan,
        pages = {116},
       adsurl = {https://ui.adsabs.harvard.edu/abs/2025ivoa.spec.0116O}
}

@ARTICLE{2019AJ....157...98G,
   author = {{Ginsburg}, A. and {Sip{\H o}cz}, B.~M. and {Brasseur}, C.~E. and
	{Cowperthwaite}, P.~S. and {Craig}, M.~W. and {Deil}, C. and
	{Guillochon}, J. and {Guzman}, G. and {Liedtke}, S. and {Lian Lim}, P. and
	{Lockhart}, K.~E. and {Mommert}, M. and {Morris}, B.~M. and
	{Norman}, H. and {Parikh}, M. and {Persson}, M.~V. and {Robitaille}, T.~P. and
	{Segovia}, J.-C. and {Singer}, L.~P. and {Tollerud}, E.~J. and
	{de Val-Borro}, M. and {Valtchanov}, I. and {Woillez}, J. and
	{The Astroquery collaboration} and {a subset of the astropy collaboration}
	},
    title = "{astroquery: An Astronomical Web-querying Package in Python}",
  journal = {\aj},
archivePrefix = "arXiv",
   eprint = {1901.04520},
 primaryClass = "astro-ph.IM",
     year = 2019,
    month = mar,
   volume = 157,
      eid = {98},
    pages = {98},
      doi = {10.3847/1538-3881/aafc33},
   adsurl = {https://adsabs.harvard.edu/abs/2019AJ....157...98G}
}

@ARTICLE{2018A&A...616A..10G,
       author = {{Gaia Collaboration} and {Babusiaux}, C. and {van Leeuwen}, F. and {Barstow}, M.~A. and {Jordi}, C. and {Vallenari}, A. and {Bossini}, D. and {Bressan}, A. and {Cantat-Gaudin}, T. and {van Leeuwen}, M. and {Brown}, A.~G.~A. and {Prusti}, T. and {de Bruijne}, J.~H.~J. and {Bailer-Jones}, C.~A.~L. and {Biermann}, M. and {Evans}, D.~W. and {Eyer}, L. and {Jansen}, F. and {Klioner}, S.~A. and {Lammers}, U. and {Lindegren}, L. and {Luri}, X. and {Mignard}, F. and {Panem}, C. and {Pourbaix}, D. and {Randich}, S. and {Sartoretti}, P. and {Siddiqui}, H.~I. and {Soubiran}, C. and {Walton}, N.~A. and {Arenou}, F. and {Bastian}, U. and {Cropper}, M. and {Drimmel}, R. and {Katz}, D. and {Lattanzi}, M.~G. and {Bakker}, J. and {Cacciari}, C. and {Casta{\~n}eda}, J. and {Chaoul}, L. and {Cheek}, N. and {De Angeli}, F. and {Fabricius}, C. and {Guerra}, R. and {Holl}, B. and {Masana}, E. and {Messineo}, R. and {Mowlavi}, N. and {Nienartowicz}, K. and {Panuzzo}, P. and {Portell}, J. and {Riello}, M. and {Seabroke}, G.~M. and {Tanga}, P. and {Th{\'e}venin}, F. and {Gracia-Abril}, G. and {Comoretto}, G. and {Garcia-Reinaldos}, M. and {Teyssier}, D. and {Altmann}, M. and {Andrae}, R. and {Audard}, M. and {Bellas-Velidis}, I. and {Benson}, K. and {Berthier}, J. and {Blomme}, R. and {Burgess}, P. and {Busso}, G. and {Carry}, B. and {Cellino}, A. and {Clementini}, G. and {Clotet}, M. and {Creevey}, O. and {Davidson}, M. and {De Ridder}, J. and {Delchambre}, L. and {Dell'Oro}, A. and {Ducourant}, C. and {Fern{\'a}ndez-Hern{\'a}ndez}, J. and {Fouesneau}, M. and {Fr{\'e}mat}, Y. and {Galluccio}, L. and {Garc{\'\i}a-Torres}, M. and {Gonz{\'a}lez-N{\'u}{\~n}ez}, J. and {Gonz{\'a}lez-Vidal}, J.~J. and {Gosset}, E. and {Guy}, L.~P. and {Halbwachs}, J.-L. and {Hambly}, N.~C. and {Harrison}, D.~L. and {Hern{\'a}ndez}, J. and {Hestroffer}, D. and {Hodgkin}, S.~T. and {Hutton}, A. and {Jasniewicz}, G. and {Jean-Antoine-Piccolo}, A. and {Jordan}, S. and {Korn}, A.~J. and {Krone-Martins}, A. and {Lanzafame}, A.~C. and {Lebzelter}, T. and {L{\"o}ffler}, W. and {Manteiga}, M. and {Marrese}, P.~M. and {Mart{\'\i}n-Fleitas}, J.~M. and {Moitinho}, A. and {Mora}, A. and {Muinonen}, K. and {Osinde}, J. and {Pancino}, E. and {Pauwels}, T. and {Petit}, J.-M. and {Recio-Blanco}, A. and {Richards}, P.~J. and {Rimoldini}, L. and {Robin}, A.~C. and {Sarro}, L.~M. and {Siopis}, C. and {Smith}, M. and {Sozzetti}, A. and {S{\"u}veges}, M. and {Torra}, J. and {van Reeven}, W. and {Abbas}, U. and {Abreu Aramburu}, A. and {Accart}, S. and {Aerts}, C. and {Altavilla}, G. and {{\'A}lvarez}, M.~A. and {Alvarez}, R. and {Alves}, J. and {Anderson}, R.~I. and {Andrei}, A.~H. and {Anglada Varela}, E. and {Antiche}, E. and {Antoja}, T. and {Arcay}, B. and {Astraatmadja}, T.~L. and {Bach}, N. and {Baker}, S.~G. and {Balaguer-N{\'u}{\~n}ez}, L. and {Balm}, P. and {Barache}, C. and {Barata}, C. and {Barbato}, D. and {Barblan}, F. and {Barklem}, P.~S. and {Barrado}, D. and {Barros}, M. and {Bartholom{\'e} Mu{\~n}oz}, L. and {Bassilana}, J.-L. and {Becciani}, U. and {Bellazzini}, M. and {Berihuete}, A. and {Bertone}, S. and {Bianchi}, L. and {Bienaym{\'e}}, O. and {Blanco-Cuaresma}, S. and {Boch}, T. and {Boeche}, C. and {Bombrun}, A. and {Borrachero}, R. and {Bouquillon}, S. and {Bourda}, G. and {Bragaglia}, A. and {Bramante}, L. and {Breddels}, M.~A. and {Brouillet}, N. and {Br{\"u}semeister}, T. and {Brugaletta}, E. and {Bucciarelli}, B. and {Burlacu}, A. and {Busonero}, D. and {Butkevich}, A.~G. and {Buzzi}, R. and {Caffau}, E. and {Cancelliere}, R. and {Cannizzaro}, G. and {Carballo}, R. and {Carlucci}, T. and {Carrasco}, J.~M. and {Casamiquela}, L. and {Castellani}, M. and {Castro-Ginard}, A. and {Charlot}, P. and {Chemin}, L. and {Chiavassa}, A. and {Cocozza}, G. and {Costigan}, G. and {Cowell}, S. and {Crifo}, F. and {Crosta}, M. and {Crowley}, C. and {Cuypers}, J. and {Dafonte}, C. and {Damerdji}, Y. and {Dapergolas}, A. and {David}, P. and {David}, M. and {de Laverny}, P.},
        title = "{Gaia Data Release 2. Observational Hertzsprung-Russell diagrams}",
      journal = {\aap},
         year = 2018,
        month = aug,
       volume = {616},
          eid = {A10},
        pages = {A10},
          doi = {10.1051/0004-6361/201832843},
archivePrefix = {arXiv},
       eprint = {1804.09378},
 primaryClass = {astro-ph.SR},
       adsurl = {https://ui.adsabs.harvard.edu/abs/2018A&A...616A..10G}
}

@ARTICLE{2023A&A...674A...1G,
       author = {{Gaia Collaboration} and {Vallenari}, A. and {Brown}, A.~G.~A. and {Prusti}, T. and {de Bruijne}, J.~H.~J. and {Arenou}, F. and {Babusiaux}, C. and {Biermann}, M. and {Creevey}, O.~L. and {Ducourant}, C. and {Evans}, D.~W. and {Eyer}, L. and {Guerra}, R. and {Hutton}, A. and {Jordi}, C. and {Klioner}, S.~A. and {Lammers}, U.~L. and {Lindegren}, L. and {Luri}, X. and {Mignard}, F. and {Panem}, C. and {Pourbaix}, D. and {Randich}, S. and {Sartoretti}, P. and {Soubiran}, C. and {Tanga}, P. and {Walton}, N.~A. and {Bailer-Jones}, C.~A.~L. and {Bastian}, U. and {Drimmel}, R. and {Jansen}, F. and {Katz}, D. and {Lattanzi}, M.~G. and {van Leeuwen}, F. and {Bakker}, J. and {Cacciari}, C. and {Casta{\~n}eda}, J. and {De Angeli}, F. and {Fabricius}, C. and {Fouesneau}, M. and {Fr{\'e}mat}, Y. and {Galluccio}, L. and {Guerrier}, A. and {Heiter}, U. and {Masana}, E. and {Messineo}, R. and {Mowlavi}, N. and {Nicolas}, C. and {Nienartowicz}, K. and {Pailler}, F. and {Panuzzo}, P. and {Riclet}, F. and {Roux}, W. and {Seabroke}, G.~M. and {Sordo}, R. and {Th{\'e}venin}, F. and {Gracia-Abril}, G. and {Portell}, J. and {Teyssier}, D. and {Altmann}, M. and {Andrae}, R. and {Audard}, M. and {Bellas-Velidis}, I. and {Benson}, K. and {Berthier}, J. and {Blomme}, R. and {Burgess}, P.~W. and {Busonero}, D. and {Busso}, G. and {C{\'a}novas}, H. and {Carry}, B. and {Cellino}, A. and {Cheek}, N. and {Clementini}, G. and {Damerdji}, Y. and {Davidson}, M. and {de Teodoro}, P. and {Nu{\~n}ez Campos}, M. and {Delchambre}, L. and {Dell'Oro}, A. and {Esquej}, P. and {Fern{\'a}ndez-Hern{\'a}ndez}, J. and {Fraile}, E. and {Garabato}, D. and {Garc{\'\i}a-Lario}, P. and {Gosset}, E. and {Haigron}, R. and {Halbwachs}, J.-L. and {Hambly}, N.~C. and {Harrison}, D.~L. and {Hern{\'a}ndez}, J. and {Hestroffer}, D. and {Hodgkin}, S.~T. and {Holl}, B. and {Jan{\ss}en}, K. and {Jevardat de Fombelle}, G. and {Jordan}, S. and {Krone-Martins}, A. and {Lanzafame}, A.~C. and {L{\"o}ffler}, W. and {Marchal}, O. and {Marrese}, P.~M. and {Moitinho}, A. and {Muinonen}, K. and {Osborne}, P. and {Pancino}, E. and {Pauwels}, T. and {Recio-Blanco}, A. and {Reyl{\'e}}, C. and {Riello}, M. and {Rimoldini}, L. and {Roegiers}, T. and {Rybizki}, J. and {Sarro}, L.~M. and {Siopis}, C. and {Smith}, M. and {Sozzetti}, A. and {Utrilla}, E. and {van Leeuwen}, M. and {Abbas}, U. and {{\'A}brah{\'a}m}, P. and {Abreu Aramburu}, A. and {Aerts}, C. and {Aguado}, J.~J. and {Ajaj}, M. and {Aldea-Montero}, F. and {Altavilla}, G. and {{\'A}lvarez}, M.~A. and {Alves}, J. and {Anders}, F. and {Anderson}, R.~I. and {Anglada Varela}, E. and {Antoja}, T. and {Baines}, D. and {Baker}, S.~G. and {Balaguer-N{\'u}{\~n}ez}, L. and {Balbinot}, E. and {Balog}, Z. and {Barache}, C. and {Barbato}, D. and {Barros}, M. and {Barstow}, M.~A. and {Bartolom{\'e}}, S. and {Bassilana}, J.-L. and {Bauchet}, N. and {Becciani}, U. and {Bellazzini}, M. and {Berihuete}, A. and {Bernet}, M. and {Bertone}, S. and {Bianchi}, L. and {Binnenfeld}, A. and {Blanco-Cuaresma}, S. and {Blazere}, A. and {Boch}, T. and {Bombrun}, A. and {Bossini}, D. and {Bouquillon}, S. and {Bragaglia}, A. and {Bramante}, L. and {Breedt}, E. and {Bressan}, A. and {Brouillet}, N. and {Brugaletta}, E. and {Bucciarelli}, B. and {Burlacu}, A. and {Butkevich}, A.~G. and {Buzzi}, R. and {Caffau}, E. and {Cancelliere}, R. and {Cantat-Gaudin}, T. and {Carballo}, R. and {Carlucci}, T. and {Carnerero}, M.~I. and {Carrasco}, J.~M. and {Casamiquela}, L. and {Castellani}, M. and {Castro-Ginard}, A. and {Chaoul}, L. and {Charlot}, P. and {Chemin}, L. and {Chiaramida}, V. and {Chiavassa}, A. and {Chornay}, N. and {Comoretto}, G. and {Contursi}, G. and {Cooper}, W.~J. and {Cornez}, T. and {Cowell}, S. and {Crifo}, F. and {Cropper}, M. and {Crosta}, M. and {Crowley}, C. and {Dafonte}, C. and {Dapergolas}, A. and {David}, M. and {David}, P. and {de Laverny}, P. and {De Luise}, F. and {De March}, R.},
        title = "{Gaia Data Release 3. Summary of the content and survey properties}",
      journal = {\aap},
         year = 2023,
        month = jun,
       volume = {674},
          eid = {A1},
        pages = {A1},
          doi = {10.1051/0004-6361/202243940},
archivePrefix = {arXiv},
       eprint = {2208.00211},
 primaryClass = {astro-ph.GA},
       adsurl = {https://ui.adsabs.harvard.edu/abs/2023A&A...674A...1G}
}

@ARTICLE{2021A&A...649A...1G,
       author = {{Gaia Collaboration} and {Brown}, A.~G.~A. and {Vallenari}, A. and {Prusti}, T. and {de Bruijne}, J.~H.~J. and {Babusiaux}, C. and {Biermann}, M. and {Creevey}, O.~L. and {Evans}, D.~W. and {Eyer}, L. and {Hutton}, A. and {Jansen}, F. and {Jordi}, C. and {Klioner}, S.~A. and {Lammers}, U. and {Lindegren}, L. and {Luri}, X. and {Mignard}, F. and {Panem}, C. and {Pourbaix}, D. and {Randich}, S. and {Sartoretti}, P. and {Soubiran}, C. and {Walton}, N.~A. and {Arenou}, F. and {Bailer-Jones}, C.~A.~L. and {Bastian}, U. and {Cropper}, M. and {Drimmel}, R. and {Katz}, D. and {Lattanzi}, M.~G. and {van Leeuwen}, F. and {Bakker}, J. and {Cacciari}, C. and {Casta{\~n}eda}, J. and {De Angeli}, F. and {Ducourant}, C. and {Fabricius}, C. and {Fouesneau}, M. and {Fr{\'e}mat}, Y. and {Guerra}, R. and {Guerrier}, A. and {Guiraud}, J. and {Jean-Antoine Piccolo}, A. and {Masana}, E. and {Messineo}, R. and {Mowlavi}, N. and {Nicolas}, C. and {Nienartowicz}, K. and {Pailler}, F. and {Panuzzo}, P. and {Riclet}, F. and {Roux}, W. and {Seabroke}, G.~M. and {Sordo}, R. and {Tanga}, P. and {Th{\'e}venin}, F. and {Gracia-Abril}, G. and {Portell}, J. and {Teyssier}, D. and {Altmann}, M. and {Andrae}, R. and {Bellas-Velidis}, I. and {Benson}, K. and {Berthier}, J. and {Blomme}, R. and {Brugaletta}, E. and {Burgess}, P.~W. and {Busso}, G. and {Carry}, B. and {Cellino}, A. and {Cheek}, N. and {Clementini}, G. and {Damerdji}, Y. and {Davidson}, M. and {Delchambre}, L. and {Dell'Oro}, A. and {Fern{\'a}ndez-Hern{\'a}ndez}, J. and {Galluccio}, L. and {Garc{\'\i}a-Lario}, P. and {Garcia-Reinaldos}, M. and {Gonz{\'a}lez-N{\'u}{\~n}ez}, J. and {Gosset}, E. and {Haigron}, R. and {Halbwachs}, J.-L. and {Hambly}, N.~C. and {Harrison}, D.~L. and {Hatzidimitriou}, D. and {Heiter}, U. and {Hern{\'a}ndez}, J. and {Hestroffer}, D. and {Hodgkin}, S.~T. and {Holl}, B. and {Jan{\ss}en}, K. and {Jevardat de Fombelle}, G. and {Jordan}, S. and {Krone-Martins}, A. and {Lanzafame}, A.~C. and {L{\"o}ffler}, W. and {Lorca}, A. and {Manteiga}, M. and {Marchal}, O. and {Marrese}, P.~M. and {Moitinho}, A. and {Mora}, A. and {Muinonen}, K. and {Osborne}, P. and {Pancino}, E. and {Pauwels}, T. and {Petit}, J.-M. and {Recio-Blanco}, A. and {Richards}, P.~J. and {Riello}, M. and {Rimoldini}, L. and {Robin}, A.~C. and {Roegiers}, T. and {Rybizki}, J. and {Sarro}, L.~M. and {Siopis}, C. and {Smith}, M. and {Sozzetti}, A. and {Ulla}, A. and {Utrilla}, E. and {van Leeuwen}, M. and {van Reeven}, W. and {Abbas}, U. and {Abreu Aramburu}, A. and {Accart}, S. and {Aerts}, C. and {Aguado}, J.~J. and {Ajaj}, M. and {Altavilla}, G. and {{\'A}lvarez}, M.~A. and {{\'A}lvarez Cid-Fuentes}, J. and {Alves}, J. and {Anderson}, R.~I. and {Anglada Varela}, E. and {Antoja}, T. and {Audard}, M. and {Baines}, D. and {Baker}, S.~G. and {Balaguer-N{\'u}{\~n}ez}, L. and {Balbinot}, E. and {Balog}, Z. and {Barache}, C. and {Barbato}, D. and {Barros}, M. and {Barstow}, M.~A. and {Bartolom{\'e}}, S. and {Bassilana}, J.-L. and {Bauchet}, N. and {Baudesson-Stella}, A. and {Becciani}, U. and {Bellazzini}, M. and {Bernet}, M. and {Bertone}, S. and {Bianchi}, L. and {Blanco-Cuaresma}, S. and {Boch}, T. and {Bombrun}, A. and {Bossini}, D. and {Bouquillon}, S. and {Bragaglia}, A. and {Bramante}, L. and {Breedt}, E. and {Bressan}, A. and {Brouillet}, N. and {Bucciarelli}, B. and {Burlacu}, A. and {Busonero}, D. and {Butkevich}, A.~G. and {Buzzi}, R. and {Caffau}, E. and {Cancelliere}, R. and {C{\'a}novas}, H. and {Cantat-Gaudin}, T. and {Carballo}, R. and {Carlucci}, T. and {Carnerero}, M.~I. and {Carrasco}, J.~M. and {Casamiquela}, L. and {Castellani}, M. and {Castro-Ginard}, A. and {Castro Sampol}, P. and {Chaoul}, L. and {Charlot}, P. and {Chemin}, L. and {Chiavassa}, A. and {Cioni}, M.-R.~L. and {Comoretto}, G. and {Cooper}, W.~J. and {Cornez}, T. and {Cowell}, S. and {Crifo}, F. and {Crosta}, M. and {Crowley}, C. and {Dafonte}, C. and {Dapergolas}, A. and {David}, M. and {David}, P.},
        title = "{Gaia Early Data Release 3. Summary of the contents and survey properties}",
      journal = {\aap},
         year = 2021,
        month = may,
       volume = {649},
          eid = {A1},
        pages = {A1},
          doi = {10.1051/0004-6361/202039657},
archivePrefix = {arXiv},
       eprint = {2012.01533},
 primaryClass = {astro-ph.GA},
       adsurl = {https://ui.adsabs.harvard.edu/abs/2021A&A...649A...1G}
}

@ARTICLE{2018A&A...616A...1G,
       author = {{Gaia Collaboration} and {Brown}, A.~G.~A. and {Vallenari}, A. and {Prusti}, T. and {de Bruijne}, J.~H.~J. and {Babusiaux}, C. and {Bailer-Jones}, C.~A.~L. and {Biermann}, M. and {Evans}, D.~W. and {Eyer}, L. and {Jansen}, F. and {Jordi}, C. and {Klioner}, S.~A. and {Lammers}, U. and {Lindegren}, L. and {Luri}, X. and {Mignard}, F. and {Panem}, C. and {Pourbaix}, D. and {Randich}, S. and {Sartoretti}, P. and {Siddiqui}, H.~I. and {Soubiran}, C. and {van Leeuwen}, F. and {Walton}, N.~A. and {Arenou}, F. and {Bastian}, U. and {Cropper}, M. and {Drimmel}, R. and {Katz}, D. and {Lattanzi}, M.~G. and {Bakker}, J. and {Cacciari}, C. and {Casta{\~n}eda}, J. and {Chaoul}, L. and {Cheek}, N. and {De Angeli}, F. and {Fabricius}, C. and {Guerra}, R. and {Holl}, B. and {Masana}, E. and {Messineo}, R. and {Mowlavi}, N. and {Nienartowicz}, K. and {Panuzzo}, P. and {Portell}, J. and {Riello}, M. and {Seabroke}, G.~M. and {Tanga}, P. and {Th{\'e}venin}, F. and {Gracia-Abril}, G. and {Comoretto}, G. and {Garcia-Reinaldos}, M. and {Teyssier}, D. and {Altmann}, M. and {Andrae}, R. and {Audard}, M. and {Bellas-Velidis}, I. and {Benson}, K. and {Berthier}, J. and {Blomme}, R. and {Burgess}, P. and {Busso}, G. and {Carry}, B. and {Cellino}, A. and {Clementini}, G. and {Clotet}, M. and {Creevey}, O. and {Davidson}, M. and {De Ridder}, J. and {Delchambre}, L. and {Dell'Oro}, A. and {Ducourant}, C. and {Fern{\'a}ndez-Hern{\'a}ndez}, J. and {Fouesneau}, M. and {Fr{\'e}mat}, Y. and {Galluccio}, L. and {Garc{\'\i}a-Torres}, M. and {Gonz{\'a}lez-N{\'u}{\~n}ez}, J. and {Gonz{\'a}lez-Vidal}, J.~J. and {Gosset}, E. and {Guy}, L.~P. and {Halbwachs}, J.-L. and {Hambly}, N.~C. and {Harrison}, D.~L. and {Hern{\'a}ndez}, J. and {Hestroffer}, D. and {Hodgkin}, S.~T. and {Hutton}, A. and {Jasniewicz}, G. and {Jean-Antoine-Piccolo}, A. and {Jordan}, S. and {Korn}, A.~J. and {Krone-Martins}, A. and {Lanzafame}, A.~C. and {Lebzelter}, T. and {L{\"o}ffler}, W. and {Manteiga}, M. and {Marrese}, P.~M. and {Mart{\'\i}n-Fleitas}, J.~M. and {Moitinho}, A. and {Mora}, A. and {Muinonen}, K. and {Osinde}, J. and {Pancino}, E. and {Pauwels}, T. and {Petit}, J.-M. and {Recio-Blanco}, A. and {Richards}, P.~J. and {Rimoldini}, L. and {Robin}, A.~C. and {Sarro}, L.~M. and {Siopis}, C. and {Smith}, M. and {Sozzetti}, A. and {S{\"u}veges}, M. and {Torra}, J. and {van Reeven}, W. and {Abbas}, U. and {Abreu Aramburu}, A. and {Accart}, S. and {Aerts}, C. and {Altavilla}, G. and {{\'A}lvarez}, M.~A. and {Alvarez}, R. and {Alves}, J. and {Anderson}, R.~I. and {Andrei}, A.~H. and {Anglada Varela}, E. and {Antiche}, E. and {Antoja}, T. and {Arcay}, B. and {Astraatmadja}, T.~L. and {Bach}, N. and {Baker}, S.~G. and {Balaguer-N{\'u}{\~n}ez}, L. and {Balm}, P. and {Barache}, C. and {Barata}, C. and {Barbato}, D. and {Barblan}, F. and {Barklem}, P.~S. and {Barrado}, D. and {Barros}, M. and {Barstow}, M.~A. and {Bartholom{\'e} Mu{\~n}oz}, S. and {Bassilana}, J.-L. and {Becciani}, U. and {Bellazzini}, M. and {Berihuete}, A. and {Bertone}, S. and {Bianchi}, L. and {Bienaym{\'e}}, O. and {Blanco-Cuaresma}, S. and {Boch}, T. and {Boeche}, C. and {Bombrun}, A. and {Borrachero}, R. and {Bossini}, D. and {Bouquillon}, S. and {Bourda}, G. and {Bragaglia}, A. and {Bramante}, L. and {Breddels}, M.~A. and {Bressan}, A. and {Brouillet}, N. and {Br{\"u}semeister}, T. and {Brugaletta}, E. and {Bucciarelli}, B. and {Burlacu}, A. and {Busonero}, D. and {Butkevich}, A.~G. and {Buzzi}, R. and {Caffau}, E. and {Cancelliere}, R. and {Cannizzaro}, G. and {Cantat-Gaudin}, T. and {Carballo}, R. and {Carlucci}, T. and {Carrasco}, J.~M. and {Casamiquela}, L. and {Castellani}, M. and {Castro-Ginard}, A. and {Charlot}, P. and {Chemin}, L. and {Chiavassa}, A. and {Cocozza}, G. and {Costigan}, G. and {Cowell}, S. and {Crifo}, F. and {Crosta}, M. and {Crowley}, C. and {Cuypers}, J. and {Dafonte}, C. and {Damerdji}, Y. and {Dapergolas}, A. and {David}, P. and {David}, M. and {de Laverny}, P. and {De Luise}, F.},
        title = "{Gaia Data Release 2. Summary of the contents and survey properties}",
      journal = {\aap},
         year = 2018,
        month = aug,
       volume = {616},
          eid = {A1},
        pages = {A1},
          doi = {10.1051/0004-6361/201833051},
archivePrefix = {arXiv},
       eprint = {1804.09365},
 primaryClass = {astro-ph.GA},
       adsurl = {https://ui.adsabs.harvard.edu/abs/2018A&A...616A...1G}
}

@ARTICLE{2016A&A...595A...2G,
       author = {{Gaia Collaboration} and {Brown}, A.~G.~A. and {Vallenari}, A. and {Prusti}, T. and {de Bruijne}, J.~H.~J. and {Mignard}, F. and {Drimmel}, R. and {Babusiaux}, C. and {Bailer-Jones}, C.~A.~L. and {Bastian}, U. and {Biermann}, M. and {Evans}, D.~W. and {Eyer}, L. and {Jansen}, F. and {Jordi}, C. and {Katz}, D. and {Klioner}, S.~A. and {Lammers}, U. and {Lindegren}, L. and {Luri}, X. and {O'Mullane}, W. and {Panem}, C. and {Pourbaix}, D. and {Randich}, S. and {Sartoretti}, P. and {Siddiqui}, H.~I. and {Soubiran}, C. and {Valette}, V. and {van Leeuwen}, F. and {Walton}, N.~A. and {Aerts}, C. and {Arenou}, F. and {Cropper}, M. and {H{\o}g}, E. and {Lattanzi}, M.~G. and {Grebel}, E.~K. and {Holland}, A.~D. and {Huc}, C. and {Passot}, X. and {Perryman}, M. and {Bramante}, L. and {Cacciari}, C. and {Casta{\~n}eda}, J. and {Chaoul}, L. and {Cheek}, N. and {De Angeli}, F. and {Fabricius}, C. and {Guerra}, R. and {Hern{\'a}ndez}, J. and {Jean-Antoine-Piccolo}, A. and {Masana}, E. and {Messineo}, R. and {Mowlavi}, N. and {Nienartowicz}, K. and {Ord{\'o}{\~n}ez-Blanco}, D. and {Panuzzo}, P. and {Portell}, J. and {Richards}, P.~J. and {Riello}, M. and {Seabroke}, G.~M. and {Tanga}, P. and {Th{\'e}venin}, F. and {Torra}, J. and {Els}, S.~G. and {Gracia-Abril}, G. and {Comoretto}, G. and {Garcia-Reinaldos}, M. and {Lock}, T. and {Mercier}, E. and {Altmann}, M. and {Andrae}, R. and {Astraatmadja}, T.~L. and {Bellas-Velidis}, I. and {Benson}, K. and {Berthier}, J. and {Blomme}, R. and {Busso}, G. and {Carry}, B. and {Cellino}, A. and {Clementini}, G. and {Cowell}, S. and {Creevey}, O. and {Cuypers}, J. and {Davidson}, M. and {De Ridder}, J. and {de Torres}, A. and {Delchambre}, L. and {Dell'Oro}, A. and {Ducourant}, C. and {Fr{\'e}mat}, Y. and {Garc{\'\i}a-Torres}, M. and {Gosset}, E. and {Halbwachs}, J.-L. and {Hambly}, N.~C. and {Harrison}, D.~L. and {Hauser}, M. and {Hestroffer}, D. and {Hodgkin}, S.~T. and {Huckle}, H.~E. and {Hutton}, A. and {Jasniewicz}, G. and {Jordan}, S. and {Kontizas}, M. and {Korn}, A.~J. and {Lanzafame}, A.~C. and {Manteiga}, M. and {Moitinho}, A. and {Muinonen}, K. and {Osinde}, J. and {Pancino}, E. and {Pauwels}, T. and {Petit}, J.-M. and {Recio-Blanco}, A. and {Robin}, A.~C. and {Sarro}, L.~M. and {Siopis}, C. and {Smith}, M. and {Smith}, K.~W. and {Sozzetti}, A. and {Thuillot}, W. and {van Reeven}, W. and {Viala}, Y. and {Abbas}, U. and {Abreu Aramburu}, A. and {Accart}, S. and {Aguado}, J.~J. and {Allan}, P.~M. and {Allasia}, W. and {Altavilla}, G. and {{\'A}lvarez}, M.~A. and {Alves}, J. and {Anderson}, R.~I. and {Andrei}, A.~H. and {Anglada Varela}, E. and {Antiche}, E. and {Antoja}, T. and {Ant{\'o}n}, S. and {Arcay}, B. and {Bach}, N. and {Baker}, S.~G. and {Balaguer-N{\'u}{\~n}ez}, L. and {Barache}, C. and {Barata}, C. and {Barbier}, A. and {Barblan}, F. and {Barrado y Navascu{\'e}s}, D. and {Barros}, M. and {Barstow}, M.~A. and {Becciani}, U. and {Bellazzini}, M. and {Bello Garc{\'\i}a}, A. and {Belokurov}, V. and {Bendjoya}, P. and {Berihuete}, A. and {Bianchi}, L. and {Bienaym{\'e}}, O. and {Billebaud}, F. and {Blagorodnova}, N. and {Blanco-Cuaresma}, S. and {Boch}, T. and {Bombrun}, A. and {Borrachero}, R. and {Bouquillon}, S. and {Bourda}, G. and {Bouy}, H. and {Bragaglia}, A. and {Breddels}, M.~A. and {Brouillet}, N. and {Br{\"u}semeister}, T. and {Bucciarelli}, B. and {Burgess}, P. and {Burgon}, R. and {Burlacu}, A. and {Busonero}, D. and {Buzzi}, R. and {Caffau}, E. and {Cambras}, J. and {Campbell}, H. and {Cancelliere}, R. and {Cantat-Gaudin}, T. and {Carlucci}, T. and {Carrasco}, J.~M. and {Castellani}, M. and {Charlot}, P. and {Charnas}, J. and {Chiavassa}, A. and {Clotet}, M. and {Cocozza}, G. and {Collins}, R.~S. and {Costigan}, G. and {Crifo}, F. and {Cross}, N.~J.~G. and {Crosta}, M. and {Crowley}, C. and {Dafonte}, C. and {Damerdji}, Y. and {Dapergolas}, A. and {David}, P. and {David}, M. and {De Cat}, P.},
        title = "{Gaia Data Release 1. Summary of the astrometric, photometric, and survey properties}",
      journal = {\aap},
         year = 2016,
        month = nov,
       volume = {595},
          eid = {A2},
        pages = {A2},
          doi = {10.1051/0004-6361/201629512},
archivePrefix = {arXiv},
       eprint = {1609.04172},
 primaryClass = {astro-ph.IM},
       adsurl = {https://ui.adsabs.harvard.edu/abs/2016A&A...595A...2G}
}

@dataset{2014yCat.2328....0C,
       author = {{Cutri}, R.~M. and {Wright}, E.~L. and {Conrow}, T. and {Fowler}, J.~W. and {Eisenhardt}, P.~R.~M. and {Grillmair}, C. and {Kirkpatrick}, J.~D. and {Masci}, F. and {McCallon}, H.~L. and {Wheelock}, S.~L. and {Fajardo-Acosta}, S. and {Yan}, L. and {Benford}, D. and {Harbut}, M. and {Jarrett}, T. and {Lake}, S. and {Leisawitz}, D. and {Ressler}, M.~E. and {Stanford}, S.~A. and {Tsai}, C.-W. and {Liu}, F. and {Helou}, G. and {Mainzer}, A. and {Gettngs}, D. and {Gonzalez}, A. and {Hoffman}, D. and {Marsh}, K.~A. and {Padgett}, D. and {Skrutskie}, M.~F. and {Beck}, R. and {Papin}, M. and {Wittman}, M.},
        title = "{VizieR Online Data Catalog: AllWISE Data Release (Cutri+ 2013)}",
 howpublished = {VizieR On-line Data Catalog: II/328.  Originally published in: IPAC/Caltech (2013)},
         year = 2021,
        month = feb,
          eid = {II/328},
       adsurl = {https://ui.adsabs.harvard.edu/abs/2014yCat.2328....0C}
}

@ARTICLE{2010AJ....139.2440R,
       author = {{Roeser}, S. and {Demleitner}, M. and {Schilbach}, E.},
        title = "{The PPMXL Catalog of Positions and Proper Motions on the ICRS. Combining USNO-B1.0 and the Two Micron All Sky Survey (2MASS)}",
      journal = {\aj},
         year = 2010,
        month = jun,
       volume = {139},
       number = {6},
        pages = {2440-2447},
          doi = {10.1088/0004-6256/139/6/2440},
archivePrefix = {arXiv},
       eprint = {1003.5852},
 primaryClass = {astro-ph.GA},
       adsurl = {https://ui.adsabs.harvard.edu/abs/2010AJ....139.2440R}
}

@ARTICLE{2008AJ....136..735L,
       author = {{Lasker}, Barry M. and {Lattanzi}, Mario G. and {McLean}, Brian J. and {Bucciarelli}, Beatrice and {Drimmel}, Ronald and {Garcia}, Jorge and {Greene}, Gretchen and {Guglielmetti}, Fabrizia and {Hanley}, Christopher and {Hawkins}, George and {Laidler}, Victoria G. and {Loomis}, Charles and {Meakes}, Michael and {Mignani}, Roberto and {Morbidelli}, Roberto and {Morrison}, Jane and {Pannunzio}, Renato and {Rosenberg}, Amy and {Sarasso}, Maria and {Smart}, Richard L. and {Spagna}, Alessandro and {Sturch}, Conrad R. and {Volpicelli}, Antonio and {White}, Richard L. and {Wolfe}, David and {Zacchei}, Andrea},
        title = "{The Second-Generation Guide Star Catalog: Description and Properties}",
      journal = {\aj},
         year = 2008,
        month = aug,
       volume = {136},
       number = {2},
        pages = {735-766},
          doi = {10.1088/0004-6256/136/2/735},
archivePrefix = {arXiv},
       eprint = {0807.2522},
 primaryClass = {astro-ph},
       adsurl = {https://ui.adsabs.harvard.edu/abs/2008AJ....136..735L}
}

@ARTICLE{2012ApJS..203...21A,
       author = {{Ahn}, Christopher P. and {Alexandroff}, Rachael and {Allende Prieto}, Carlos and {Anderson}, Scott F. and {Anderton}, Timothy and {Andrews}, Brett H. and {Aubourg}, {\'E}ric and {Bailey}, Stephen and {Balbinot}, Eduardo and {Barnes}, Rory and {Bautista}, Julian and {Beers}, Timothy C. and {Beifiori}, Alessandra and {Berlind}, Andreas A. and {Bhardwaj}, Vaishali and {Bizyaev}, Dmitry and {Blake}, Cullen H. and {Blanton}, Michael R. and {Blomqvist}, Michael and {Bochanski}, John J. and {Bolton}, Adam S. and {Borde}, Arnaud and {Bovy}, Jo and {Brandt}, W.~N. and {Brinkmann}, J. and {Brown}, Peter J. and {Brownstein}, Joel R. and {Bundy}, Kevin and {Busca}, N.~G. and {Carithers}, William and {Carnero}, Aurelio R. and {Carr}, Michael A. and {Casetti-Dinescu}, Dana I. and {Chen}, Yanmei and {Chiappini}, Cristina and {Comparat}, Johan and {Connolly}, Natalia and {Crepp}, Justin R. and {Cristiani}, Stefano and {Croft}, Rupert A.~C. and {Cuesta}, Antonio J. and {da Costa}, Luiz N. and {Davenport}, James R.~A. and {Dawson}, Kyle S. and {de Putter}, Roland and {De Lee}, Nathan and {Delubac}, Timoth{\'e}e and {Dhital}, Saurav and {Ealet}, Anne and {Ebelke}, Garrett L. and {Edmondson}, Edward M. and {Eisenstein}, Daniel J. and {Escoffier}, S. and {Esposito}, Massimiliano and {Evans}, Michael L. and {Fan}, Xiaohui and {Femen{\'\i}a Castell{\'a}}, Bruno and {Fern{\'a}ndez Alvar}, Emma and {Ferreira}, Leticia D. and {Filiz Ak}, N. and {Finley}, Hayley and {Fleming}, Scott W. and {Font-Ribera}, Andreu and {Frinchaboy}, Peter M. and {Garc{\'\i}a-Hern{\'a}ndez}, D.~A. and {Garc{\'\i}a P{\'e}rez}, A.~E. and {Ge}, Jian and {G{\'e}nova-Santos}, R. and {Gillespie}, Bruce A. and {Girardi}, L{\'e}o and {Gonz{\'a}lez Hern{\'a}ndez}, Jonay I. and {Grebel}, Eva K. and {Gunn}, James E. and {Guo}, Hong and {Haggard}, Daryl and {Hamilton}, Jean-Christophe and {Harris}, David W. and {Hawley}, Suzanne L. and {Hearty}, Frederick R. and {Ho}, Shirley and {Hogg}, David W. and {Holtzman}, Jon A. and {Honscheid}, Klaus and {Huehnerhoff}, J. and {Ivans}, Inese I. and {Ivezi{\'c}}, {\v{Z}}eljko and {Jacobson}, Heather R. and {Jiang}, Linhua and {Johansson}, Jonas and {Johnson}, Jennifer A. and {Kauffmann}, Guinevere and {Kirkby}, David and {Kirkpatrick}, Jessica A. and {Klaene}, Mark A. and {Knapp}, Gillian R. and {Kneib}, Jean-Paul and {Le Goff}, Jean-Marc and {Leauthaud}, Alexie and {Lee}, Khee-Gan and {Lee}, Young Sun and {Long}, Daniel C. and {Loomis}, Craig P. and {Lucatello}, Sara and {Lundgren}, Britt and {Lupton}, Robert H. and {Ma}, Bo and {Ma}, Zhibo and {MacDonald}, Nicholas and {Mack}, Claude E. and {Mahadevan}, Suvrath and {Maia}, Marcio A.~G. and {Majewski}, Steven R. and {Makler}, Martin and {Malanushenko}, Elena and {Malanushenko}, Viktor and {Manchado}, A. and {Mandelbaum}, Rachel and {Manera}, Marc and {Maraston}, Claudia and {Margala}, Daniel and {Martell}, Sarah L. and {McBride}, Cameron K. and {McGreer}, Ian D. and {McMahon}, Richard G. and {M{\'e}nard}, Brice and {Meszaros}, Sz. and {Miralda-Escud{\'e}}, Jordi and {Montero-Dorta}, Antonio D. and {Montesano}, Francesco and {Morrison}, Heather L. and {Muna}, Demitri and {Munn}, Jeffrey A. and {Murayama}, Hitoshi and {Myers}, Adam D. and {Neto}, A.~F. and {Nguyen}, Duy Cuong and {Nichol}, Robert C. and {Nidever}, David L. and {Noterdaeme}, Pasquier and {Nuza}, Sebasti{\'a}n E. and {Ogando}, Ricardo L.~C. and {Olmstead}, Matthew D. and {Oravetz}, Daniel J. and {Owen}, Russell and {Padmanabhan}, Nikhil and {Palanque-Delabrouille}, Nathalie and {Pan}, Kaike and {Parejko}, John K. and {Parihar}, Prachi and {P{\^a}ris}, Isabelle and {Pattarakijwanich}, Petchara and {Pepper}, Joshua and {Percival}, Will J. and {P{\'e}rez-Fournon}, Ismael and {P{\'e}rez-R{\`a}fols}, Ignasi and {Petitjean}, Patrick and {Pforr}, Janine and {Pieri}, Matthew M. and {Pinsonneault}, Marc H. and {Porto de Mello}, G.~F. and {Prada}, Francisco and {Price-Whelan}, Adrian M. and {Raddick}, M. Jordan and {Rebolo}, Rafael and {Rich}, James and {Richards}, Gordon T. and {Robin}, Annie C. and {Rocha-Pinto}, Helio J. and {Rockosi}, Constance M. and {Roe}, Natalie A. and {Ross}, Ashley J. and {Ross}, Nicholas P. and {Rossi}, Graziano and {Rubi{\~n}o-Martin}, J.~A. and {Samushia}, Lado and {Sanchez Almeida}, J. and {S{\'a}nchez}, Ariel G. and {Santiago}, Bas{\'\i}lio and {Sayres}, Conor and {Schlegel}, David J. and {Schlesinger}, Katharine J. and {Schmidt}, Sarah J. and {Schneider}, Donald P. and {Schultheis}, Mathias and {Schwope}, Axel D. and {Sc{\'o}ccola}, C.~G. and {Seljak}, Uros and {Sheldon}, Erin and {Shen}, Yue and {Shu}, Yiping and {Simmerer}, Jennifer and {Simmons}, Audrey E. and {Skibba}, Ramin A. and {Skrutskie}, M.~F. and {Slosar}, A. and {Sobreira}, Flavia and {Sobeck}, Jennifer S. and {Stassun}, Keivan G. and {Steele}, Oliver and {Steinmetz}, Matthias},
        title = "{The Ninth Data Release of the Sloan Digital Sky Survey: First Spectroscopic Data from the SDSS-III Baryon Oscillation Spectroscopic Survey}",
      journal = {\apjs},
         year = 2012,
        month = dec,
       volume = {203},
       number = {2},
          eid = {21},
        pages = {21},
          doi = {10.1088/0067-0049/203/2/21},
archivePrefix = {arXiv},
       eprint = {1207.7137},
 primaryClass = {astro-ph.IM},
       adsurl = {https://ui.adsabs.harvard.edu/abs/2012ApJS..203...21A}
}

@ARTICLE{2006AJ....131.1163S,
       author = {{Skrutskie}, M.~F. and {Cutri}, R.~M. and {Stiening}, R. and {Weinberg}, M.~D. and {Schneider}, S. and {Carpenter}, J.~M. and {Beichman}, C. and {Capps}, R. and {Chester}, T. and {Elias}, J. and {Huchra}, J. and {Liebert}, J. and {Lonsdale}, C. and {Monet}, D.~G. and {Price}, S. and {Seitzer}, P. and {Jarrett}, T. and {Kirkpatrick}, J.~D. and {Gizis}, J.~E. and {Howard}, E. and {Evans}, T. and {Fowler}, J. and {Fullmer}, L. and {Hurt}, R. and {Light}, R. and {Kopan}, E.~L. and {Marsh}, K.~A. and {McCallon}, H.~L. and {Tam}, R. and {Van Dyk}, S. and {Wheelock}, S.},
        title = "{The Two Micron All Sky Survey (2MASS)}",
      journal = {\aj},
         year = 2006,
        month = feb,
       volume = {131},
       number = {2},
        pages = {1163-1183},
          doi = {10.1086/498708},
       adsurl = {https://ui.adsabs.harvard.edu/abs/2006AJ....131.1163S}
}

@ARTICLE{2013AJ....145...44Z,
       author = {{Zacharias}, N. and {Finch}, C.~T. and {Girard}, T.~M. and {Henden}, A. and {Bartlett}, J.~L. and {Monet}, D.~G. and {Zacharias}, M.~I.},
        title = "{The Fourth US Naval Observatory CCD Astrograph Catalog (UCAC4)}",
      journal = {\aj},
         year = 2013,
        month = feb,
       volume = {145},
       number = {2},
          eid = {44},
        pages = {44},
          doi = {10.1088/0004-6256/145/2/44},
archivePrefix = {arXiv},
       eprint = {1212.6182},
 primaryClass = {astro-ph.IM},
       adsurl = {https://ui.adsabs.harvard.edu/abs/2013AJ....145...44Z}
}

@INPROCEEDINGS{2015AAS...22543301Z,
       author = {{Zacharias}, Norbert and {Finch}, Charlie T. and {Subasavage}, John P. and {Tilleman}, Trudy and {DiVittorio}, Mike and {Harris}, Hugh C. and {Rafferty}, Ted and {Wieder}, Gary and {Ferguson}, Eric and  {Rhodes}, Albert and {Schultheis}, Mike and {Kilian}, Chris},
        title = "{The U.S. Naval Observatory Robotic Astrometric Telescope 1st Catalog (URAT1)}",
    booktitle = {American Astronomical Society Meeting Abstracts \#225},
         year = 2015,
       series = {American Astronomical Society Meeting Abstracts},
       volume = {225},
        month = jan,
          eid = {433.01},
        pages = {433.01},
       adsurl = {https://ui.adsabs.harvard.edu/abs/2015AAS...22543301Z}
}

@ARTICLE{2016arXiv161205560C,
       author = {{Chambers}, K.~C. and {Magnier}, E.~A. and {Metcalfe}, N. and {Flewelling}, H.~A. and {Huber}, M.~E. and {Waters}, C.~Z. and {Denneau}, L. and {Draper}, P.~W. and {Farrow}, D. and {Finkbeiner}, D.~P. and {Holmberg}, C. and {Koppenhoefer}, J. and {Price}, P.~A. and {Rest}, A. and {Saglia}, R.~P. and {Schlafly}, E.~F. and {Smartt}, S.~J. and {Sweeney}, W. and {Wainscoat}, R.~J. and {Burgett}, W.~S. and {Chastel}, S. and {Grav}, T. and {Heasley}, J.~N. and {Hodapp}, K.~W. and {Jedicke}, R. and {Kaiser}, N. and {Kudritzki}, R.-P. and {Luppino}, G.~A. and {Lupton}, R.~H. and {Monet}, D.~G. and {Morgan}, J.~S. and {Onaka}, P.~M. and {Shiao}, B. and {Stubbs}, C.~W. and {Tonry}, J.~L. and {White}, R. and {Ba{\~n}ados}, E. and {Bell}, E.~F. and {Bender}, R. and {Bernard}, E.~J. and {Boegner}, M. and {Boffi}, F. and {Botticella}, M.~T. and {Calamida}, A. and {Casertano}, S. and {Chen}, W.-P. and {Chen}, X. and {Cole}, S. and {Deacon}, N. and {Frenk}, C. and {Fitzsimmons}, A. and {Gezari}, S. and {Gibbs}, V. and {Goessl}, C. and {Goggia}, T. and {Gourgue}, R. and {Goldman}, B. and {Grant}, P. and {Grebel}, E.~K. and {Hambly}, N.~C. and {Hasinger}, G. and {Heavens}, A.~F. and {Heckman}, T.~M. and {Henderson}, R. and {Henning}, T. and {Holman}, M. and {Hopp}, U. and {Ip}, W.-H. and {Isani}, S. and {Jackson}, M. and {Keyes}, C.~D. and {Koekemoer}, A.~M. and {Kotak}, R. and {Le}, D. and {Liska}, D. and {Long}, K.~S. and {Lucey}, J.~R. and {Liu}, M. and {Martin}, N.~F. and {Masci}, G. and {McLean}, B. and {Mindel}, E. and {Misra}, P. and {Morganson}, E. and {Murphy}, D.~N.~A. and {Obaika}, A. and {Narayan}, G. and {Nieto-Santisteban}, M.~A. and {Norberg}, P. and {Peacock}, J.~A. and {Pier}, E.~A. and {Postman}, M. and {Primak}, N. and {Rae}, C. and {Rai}, A. and {Riess}, A. and {Riffeser}, A. and {Rix}, H.~W. and {R{\"o}ser}, S. and {Russel}, R. and {Rutz}, L. and {Schilbach}, E. and {Schultz}, A.~S.~B. and {Scolnic}, D. and {Strolger}, L. and {Szalay}, A. and {Seitz}, S. and {Small}, E. and {Smith}, K.~W. and {Soderblom}, D.~R. and {Taylor}, P. and {Thomson}, R. and {Taylor}, A.~N. and {Thakar}, A.~R. and {Thiel}, J. and {Thilker}, D. and {Unger}, D. and {Urata}, Y. and {Valenti}, J. and {Wagner}, J. and {Walder}, T. and {Walter}, F. and {Watters}, S.~P. and {Werner}, S. and {Wood-Vasey}, W.~M. and {Wyse}, R.},
        title = "{The Pan-STARRS1 Surveys}",
      journal = {arXiv e-prints},
         year = 2016,
        month = dec,
          eid = {arXiv:1612.05560},
        pages = {arXiv:1612.05560},
          doi = {10.48550/arXiv.1612.05560},
archivePrefix = {arXiv},
       eprint = {1612.05560},
 primaryClass = {astro-ph.IM},
       adsurl = {https://ui.adsabs.harvard.edu/abs/2016arXiv161205560C}
}

@ARTICLE{2000A&A...355L..27H,
       author = {{H{\o}g}, E. and {Fabricius}, C. and {Makarov}, V.~V. and {Urban}, S. and {Corbin}, T. and {Wycoff}, G. and {Bastian}, U. and {Schwekendiek}, P. and {Wicenec}, A.},
        title = "{The Tycho-2 catalogue of the 2.5 million brightest stars}",
      journal = {\aap},
         year = 2000,
        month = mar,
       volume = {355},
        pages = {L27-L30},
       adsurl = {https://ui.adsabs.harvard.edu/abs/2000A&A...355L..27H}
}

@ARTICLE{2002A&A...384..180F,
       author = {{Fabricius}, C. and {H{\o}g}, E. and {Makarov}, V.~V. and {Mason}, B.~D. and {Wycoff}, G.~L. and {Urban}, S.~E.},
        title = "{The Tycho double star catalogue}",
      journal = {\aap},
         year = 2002,
        month = mar,
       volume = {384},
        pages = {180-189},
          doi = {10.1051/0004-6361:20011822},
       adsurl = {https://ui.adsabs.harvard.edu/abs/2002A&A...384..180F}
}

@PROCEEDINGS{1997ESASP1200.....E,
        title = "{The HIPPARCOS and TYCHO catalogues. Astrometric and photometric star catalogues derived from the ESA HIPPARCOS Space Astrometry Mission}",
    booktitle = {ESA Special Publication},
         year = 1997,
       editor = {{ESA}},
       series = {ESA Special Publication},
       volume = {1200},
        month = jan,
       adsurl = {https://ui.adsabs.harvard.edu/abs/1997ESASP1200.....E}
}

@BOOK{2007ASSL..350.....V,
       author = {{van Leeuwen}, Floor},
        title = "{Hipparcos, the New Reduction of the Raw Data}",
         year = 2007,
       volume = {350},
          doi = {10.1007/978-1-4020-6342-8},
       adsurl = {https://ui.adsabs.harvard.edu/abs/2007ASSL..350.....V}
}

@ARTICLE{2016AJ....151..134W,
       author = {{Whitmore}, Bradley C. and {Allam}, Sahar S. and {Budav{\'a}ri}, Tam{\'a}s and {Casertano}, Stefano and {Downes}, Ronald A. and {Donaldson}, Thomas and {Fall}, S. Michael and {Lubow}, Stephen H. and {Quick}, Lee and {Strolger}, Louis-Gregory and {Wallace}, Geoff and {White}, Richard L.},
        title = "{Version 1 of the Hubble Source Catalog}",
      journal = {\aj},
         year = 2016,
        month = jun,
       volume = {151},
       number = {6},
          eid = {134},
        pages = {134},
          doi = {10.3847/0004-6256/151/6/134},
archivePrefix = {arXiv},
       eprint = {1602.04861},
 primaryClass = {astro-ph.IM},
       adsurl = {https://ui.adsabs.harvard.edu/abs/2016AJ....151..134W}
}

@ARTICLE{2014A&A...570A..87S,
       author = {{Smart}, R.~L. and {Nicastro}, L.},
        title = "{The initial Gaia source list}",
      journal = {\aap},
         year = 2014,
        month = oct,
       volume = {570},
          eid = {A87},
        pages = {A87},
          doi = {10.1051/0004-6361/201424241},
       adsurl = {https://ui.adsabs.harvard.edu/abs/2014A&A...570A..87S}
}

@ARTICLE{2022A&A...662A.125F,
       author = {{Fouesneau}, M. and {Andrae}, R. and {Dharmawardena}, T. and {Rybizki}, J. and {Bailer-Jones}, C.~A.~L. and {Demleitner}, M.},
        title = "{Astrophysical parameters from Gaia DR2, 2MASS, and AllWISE}",
      journal = {\aap},
         year = 2022,
        month = jun,
       volume = {662},
          eid = {A125},
        pages = {A125},
          doi = {10.1051/0004-6361/202141828},
archivePrefix = {arXiv},
       eprint = {2201.03252},
 primaryClass = {astro-ph.GA},
       adsurl = {https://ui.adsabs.harvard.edu/abs/2022A&A...662A.125F}
}

@dataset{2016yCat.2336....0H,
       author = {{Henden}, A.~A. and {Templeton}, M. and {Terrell}, D. and {Smith}, T.~C. and {Levine}, S. and {Welch}, D.},
        title = "{VizieR Online Data Catalog: AAVSO Photometric All Sky Survey (APASS) DR9 (Henden+, 2016)}",
 howpublished = {VizieR On-line Data Catalog: II/336.  Originally published in: 2015AAS...22533616H},
         year = 2016,
        month = jan,
          eid = {II/336},
       adsurl = {https://ui.adsabs.harvard.edu/abs/2016yCat.2336....0H}
}

@ARTICLE{2021ApJS..253....8M,
       author = {{Marocco}, Federico and {Eisenhardt}, Peter R.~M. and {Fowler}, John W. and {Kirkpatrick}, J. Davy and {Meisner}, Aaron M. and {Schlafly}, Edward F. and {Stanford}, S.~A. and {Garcia}, Nelson and {Caselden}, Dan and {Cushing}, Michael C. and {Cutri}, Roc M. and {Faherty}, Jacqueline K. and {Gelino}, Christopher R. and {Gonzalez}, Anthony H. and {Jarrett}, Thomas H. and {Koontz}, Renata and {Mainzer}, Amanda and {Marchese}, Elijah J. and {Mobasher}, Bahram and {Schlegel}, David J. and {Stern}, Daniel and {Teplitz}, Harry I. and {Wright}, Edward L.},
        title = "{The CatWISE2020 Catalog}",
      journal = {\apjs},
         year = 2021,
        month = mar,
       volume = {253},
       number = {1},
          eid = {8},
        pages = {8},
          doi = {10.3847/1538-4365/abd805},
archivePrefix = {arXiv},
       eprint = {2012.13084},
 primaryClass = {astro-ph.IM},
       adsurl = {https://ui.adsabs.harvard.edu/abs/2021ApJS..253....8M}
}

@ARTICLE{2018AJ....156...58B,
       author = {{Bailer-Jones}, C.~A.~L. and {Rybizki}, J. and {Fouesneau}, M. and {Mantelet}, G. and {Andrae}, R.},
        title = "{Estimating Distance from Parallaxes. IV. Distances to 1.33 Billion Stars in Gaia Data Release 2}",
      journal = {\aj},
         year = 2018,
        month = aug,
       volume = {156},
       number = {2},
          eid = {58},
        pages = {58},
          doi = {10.3847/1538-3881/aacb21},
archivePrefix = {arXiv},
       eprint = {1804.10121},
 primaryClass = {astro-ph.SR},
       adsurl = {https://ui.adsabs.harvard.edu/abs/2018AJ....156...58B}
}

@ARTICLE{2021AJ....161..147B,
       author = {{Bailer-Jones}, C.~A.~L. and {Rybizki}, J. and {Fouesneau}, M. and {Demleitner}, M. and {Andrae}, R.},
        title = "{Estimating Distances from Parallaxes. V. Geometric and Photogeometric Distances to 1.47 Billion Stars in Gaia Early Data Release 3}",
      journal = {\aj},
         year = 2021,
        month = mar,
       volume = {161},
       number = {3},
          eid = {147},
        pages = {147},
          doi = {10.3847/1538-3881/abd806},
archivePrefix = {arXiv},
       eprint = {2012.05220},
 primaryClass = {astro-ph.SR},
       adsurl = {https://ui.adsabs.harvard.edu/abs/2021AJ....161..147B}
}

@ARTICLE{2021A&A...649A...6G,
       author = {{Gaia Collaboration} and {Smart}, R.~L. and {Sarro}, L.~M. and {Rybizki}, J. and {Reyl{\'e}}, C. and {Robin}, A.~C. and {Hambly}, N.~C. and {Abbas}, U. and {Barstow}, M.~A. and {de Bruijne}, J.~H.~J. and {Bucciarelli}, B. and {Carrasco}, J.~M. and {Cooper}, W.~J. and {Hodgkin}, S.~T. and {Masana}, E. and {Michalik}, D. and {Sahlmann}, J. and {Sozzetti}, A. and {Brown}, A.~G.~A. and {Vallenari}, A. and {Prusti}, T. and {Babusiaux}, C. and {Biermann}, M. and {Creevey}, O.~L. and {Evans}, D.~W. and {Eyer}, L. and {Hutton}, A. and {Jansen}, F. and {Jordi}, C. and {Klioner}, S.~A. and {Lammers}, U. and {Lindegren}, L. and {Luri}, X. and {Mignard}, F. and {Panem}, C. and {Pourbaix}, D. and {Randich}, S. and {Sartoretti}, P. and {Soubiran}, C. and {Walton}, N.~A. and {Arenou}, F. and {Bailer-Jones}, C.~A.~L. and {Bastian}, U. and {Cropper}, M. and {Drimmel}, R. and {Katz}, D. and {Lattanzi}, M.~G. and {van Leeuwen}, F. and {Bakker}, J. and {Casta{\~n}eda}, J. and {De Angeli}, F. and {Ducourant}, C. and {Fabricius}, C. and {Fouesneau}, M. and {Fr{\'e}mat}, Y. and {Guerra}, R. and {Guerrier}, A. and {Guiraud}, J. and {Jean-Antoine Piccolo}, A. and {Messineo}, R. and {Mowlavi}, N. and {Nicolas}, C. and {Nienartowicz}, K. and {Pailler}, F. and {Panuzzo}, P. and {Riclet}, F. and {Roux}, W. and {Seabroke}, G.~M. and {Sordo}, R. and {Tanga}, P. and {Th{\'e}venin}, F. and {Gracia-Abril}, G. and {Portell}, J. and {Teyssier}, D. and {Altmann}, M. and {Andrae}, R. and {Bellas-Velidis}, I. and {Benson}, K. and {Berthier}, J. and {Blomme}, R. and {Brugaletta}, E. and {Burgess}, P.~W. and {Busso}, G. and {Carry}, B. and {Cellino}, A. and {Cheek}, N. and {Clementini}, G. and {Damerdji}, Y. and {Davidson}, M. and {Delchambre}, L. and {Dell'Oro}, A. and {Fern{\'a}ndez-Hern{\'a}ndez}, J. and {Galluccio}, L. and {Garc{\'\i}a-Lario}, P. and {Garcia-Reinaldos}, M. and {Gonz{\'a}lez-N{\'u}{\~n}ez}, J. and {Gosset}, E. and {Haigron}, R. and {Halbwachs}, J.-L. and {Harrison}, D.~L. and {Hatzidimitriou}, D. and {Heiter}, U. and {Hern{\'a}ndez}, J. and {Hestroffer}, D. and {Holl}, B. and {Jan{\ss}en}, K. and {Jevardat de Fombelle}, G. and {Jordan}, S. and {Krone-Martins}, A. and {Lanzafame}, A.~C. and {L{\"o}ffler}, W. and {Lorca}, A. and {Manteiga}, M. and {Marchal}, O. and {Marrese}, P.~M. and {Moitinho}, A. and {Mora}, A. and {Muinonen}, K. and {Osborne}, P. and {Pancino}, E. and {Pauwels}, T. and {Recio-Blanco}, A. and {Richards}, P.~J. and {Riello}, M. and {Rimoldini}, L. and {Roegiers}, T. and {Siopis}, C. and {Smith}, M. and {Ulla}, A. and {Utrilla}, E. and {van Leeuwen}, M. and {van Reeven}, W. and {Abreu Aramburu}, A. and {Accart}, S. and {Aerts}, C. and {Aguado}, J.~J. and {Ajaj}, M. and {Altavilla}, G. and {{\'A}lvarez}, M.~A. and {{\'A}lvarez Cid-Fuentes}, J. and {Alves}, J. and {Anderson}, R.~I. and {Anglada Varela}, E. and {Antoja}, T. and {Audard}, M. and {Baines}, D. and {Baker}, S.~G. and {Balaguer-N{\'u}{\~n}ez}, L. and {Balbinot}, E. and {Balog}, Z. and {Barache}, C. and {Barbato}, D. and {Barros}, M. and {Bartolom{\'e}}, S. and {Bassilana}, J.-L. and {Bauchet}, N. and {Baudesson-Stella}, A. and {Becciani}, U. and {Bellazzini}, M. and {Bernet}, M. and {Bertone}, S. and {Bianchi}, L. and {Blanco-Cuaresma}, S. and {Boch}, T. and {Bombrun}, A. and {Bossini}, D. and {Bouquillon}, S. and {Bragaglia}, A. and {Bramante}, L. and {Breedt}, E. and {Bressan}, A. and {Brouillet}, N. and {Burlacu}, A. and {Busonero}, D. and {Butkevich}, A.~G. and {Buzzi}, R. and {Caffau}, E. and {Cancelliere}, R. and {C{\'a}novas}, H. and {Cantat-Gaudin}, T. and {Carballo}, R. and {Carlucci}, T. and {Carnerero}, M.~I. and {Casamiquela}, L. and {Castellani}, M. and {Castro-Ginard}, A. and {Castro Sampol}, P. and {Chaoul}, L. and {Charlot}, P. and {Chemin}, L. and {Chiavassa}, A. and {Cioni}, M.-R.~L. and {Comoretto}, G. and {Cornez}, T. and {Cowell}, S. and {Crifo}, F. and {Crosta}, M. and {Crowley}, C. and {Dafonte}, C. and {Dapergolas}, A.},
        title = "{Gaia Early Data Release 3. The Gaia Catalogue of Nearby Stars}",
      journal = {\aap},
         year = 2021,
        month = may,
       volume = {649},
          eid = {A6},
        pages = {A6},
          doi = {10.1051/0004-6361/202039498},
archivePrefix = {arXiv},
       eprint = {2012.02061},
 primaryClass = {astro-ph.SR},
       adsurl = {https://ui.adsabs.harvard.edu/abs/2021A&A...649A...6G}
}

@ARTICLE{2022A&A...666A.120G,
       author = {{Gilmore}, G. and {Randich}, S. and {Worley}, C.~C. and {Hourihane}, A. and {Gonneau}, A. and {Sacco}, G.~G. and {Lewis}, J.~R. and {Magrini}, L. and {Fran{\c{c}}ois}, P. and {Jeffries}, R.~D. and {Koposov}, S.~E. and {Bragaglia}, A. and {Alfaro}, E.~J. and {Allende Prieto}, C. and {Blomme}, R. and {Korn}, A.~J. and {Lanzafame}, A.~C. and {Pancino}, E. and {Recio-Blanco}, A. and {Smiljanic}, R. and {Van Eck}, S. and {Zwitter}, T. and {Bensby}, T. and {Flaccomio}, E. and {Irwin}, M.~J. and {Franciosini}, E. and {Morbidelli}, L. and {Damiani}, F. and {Bonito}, R. and {Friel}, E.~D. and {Vink}, J.~S. and {Prisinzano}, L. and {Abbas}, U. and {Hatzidimitriou}, D. and {Held}, E.~V. and {Jordi}, C. and {Paunzen}, E. and {Spagna}, A. and {Jackson}, R.~J. and {Ma{\'\i}z Apell{\'a}niz}, J. and {Asplund}, M. and {Bonifacio}, P. and {Feltzing}, S. and {Binney}, J. and {Drew}, J. and {Ferguson}, A.~M.~N. and {Micela}, G. and {Negueruela}, I. and {Prusti}, T. and {Rix}, H.-W. and {Vallenari}, A. and {Bergemann}, M. and {Casey}, A.~R. and {de Laverny}, P. and {Frasca}, A. and {Hill}, V. and {Lind}, K. and {Sbordone}, L. and {Sousa}, S.~G. and {Adibekyan}, V. and {Caffau}, E. and {Daflon}, S. and {Feuillet}, D.~K. and {Gebran}, M. and {Gonzalez Hernandez}, J.~I. and {Guiglion}, G. and {Herrero}, A. and {Lobel}, A. and {Merle}, T. and {Mikolaitis}, {\v{S}}. and {Montes}, D. and {Morel}, T. and {Ruchti}, G. and {Soubiran}, C. and {Tabernero}, H.~M. and {Tautvai{\v{s}}ien{\.{e}}}, G. and {Traven}, G. and {Valentini}, M. and {Van der Swaelmen}, M. and {Villanova}, S. and {Viscasillas V{\'a}zquez}, C. and {Bayo}, A. and {Biazzo}, K. and {Carraro}, G. and {Edvardsson}, B. and {Heiter}, U. and {Jofr{\'e}}, P. and {Marconi}, G. and {Martayan}, C. and {Masseron}, T. and {Monaco}, L. and {Walton}, N.~A. and {Zaggia}, S. and {Aguirre B{\o}rsen-Koch}, V. and {Alves}, J. and {Balaguer-Nunez}, L. and {Barklem}, P.~S. and {Barrado}, D. and {Bellazzini}, M. and {Berlanas}, S.~R. and {Binks}, A.~S. and {Bressan}, A. and {Capuzzo-Dolcetta}, R. and {Casagrande}, L. and {Casamiquela}, L. and {Collins}, R.~S. and {D'Orazi}, V. and {Dantas}, M.~L.~L. and {Debattista}, V.~P. and {Delgado-Mena}, E. and {Di Marcantonio}, P. and {Drazdauskas}, A. and {Evans}, N.~W. and {Famaey}, B. and {Franchini}, M. and {Fr{\'e}mat}, Y. and {Fu}, X. and {Geisler}, D. and {Gerhard}, O. and {Gonz{\'a}lez Solares}, E.~A. and {Grebel}, E.~K. and {Guti{\'e}rrez Albarr{\'a}n}, M.~L. and {Jim{\'e}nez-Esteban}, F. and {J{\"o}nsson}, H. and {Khachaturyants}, T. and {Kordopatis}, G. and {Kos}, J. and {Lagarde}, N. and {Ludwig}, H.-G. and {Mahy}, L. and {Mapelli}, M. and {Marfil}, E. and {Martell}, S.~L. and {Messina}, S. and {Miglio}, A. and {Minchev}, I. and {Moitinho}, A. and {Montalban}, J. and {Monteiro}, M.~J.~P.~F.~G. and {Morossi}, C. and {Mowlavi}, N. and {Mucciarelli}, A. and {Murphy}, D.~N.~A. and {Nardetto}, N. and {Ortolani}, S. and {Paletou}, F. and {Palou{\v{s}}}, J. and {Pickering}, J.~C. and {Quirrenbach}, A. and {Re Fiorentin}, P. and {Read}, J.~I. and {Romano}, D. and {Ryde}, N. and {Sanna}, N. and {Santos}, W. and {Seabroke}, G.~M. and {Spina}, L. and {Steinmetz}, M. and {Stonkut{\'e}}, E. and {Sutorius}, E. and {Th{\'e}venin}, F. and {Tosi}, M. and {Tsantaki}, M. and {Wright}, N. and {Wyse}, R.~F.~G. and {Zoccali}, M. and {Zorec}, J. and {Zucker}, D.~B.},
        title = "{The Gaia-ESO Public Spectroscopic Survey: Motivation, implementation, GIRAFFE data processing, analysis, and final data products}",
      journal = {\aap},
         year = 2022,
        month = oct,
       volume = {666},
          eid = {A120},
        pages = {A120},
          doi = {10.1051/0004-6361/202243134},
archivePrefix = {arXiv},
       eprint = {2208.05432},
 primaryClass = {astro-ph.SR},
       adsurl = {https://ui.adsabs.harvard.edu/abs/2022A&A...666A.120G}
}

@ARTICLE{2017ApJS..230...24B,
       author = {{Bianchi}, Luciana and {Shiao}, Bernie and {Thilker}, David},
        title = "{Revised Catalog of GALEX Ultraviolet Sources. I. The All-Sky Survey: GUVcat\_AIS}",
      journal = {\apjs},
         year = 2017,
        month = jun,
       volume = {230},
       number = {2},
          eid = {24},
        pages = {24},
          doi = {10.3847/1538-4365/aa7053},
archivePrefix = {arXiv},
       eprint = {1704.05903},
 primaryClass = {astro-ph.GA},
       adsurl = {https://ui.adsabs.harvard.edu/abs/2017ApJS..230...24B}
}

@ARTICLE{2017AJ....153...75K,
       author = {{Kunder}, Andrea and {Kordopatis}, Georges and {Steinmetz}, Matthias and {Zwitter}, Toma{\v{z}} and {McMillan}, Paul J. and {Casagrande}, Luca and {Enke}, Harry and {Wojno}, Jennifer and {Valentini}, Marica and {Chiappini}, Cristina and {Matijevi{\v{c}}}, Gal and {Siviero}, Alessandro and {de Laverny}, Patrick and {Recio-Blanco}, Alejandra and {Bijaoui}, Albert and {Wyse}, Rosemary F.~G. and {Binney}, James and {Grebel}, E.~K. and {Helmi}, Amina and {Jofre}, Paula and {Antoja}, Teresa and {Gilmore}, Gerard and {Siebert}, Arnaud and {Famaey}, Benoit and {Bienaym{\'e}}, Olivier and {Gibson}, Brad K. and {Freeman}, Kenneth C. and {Navarro}, Julio F. and {Munari}, Ulisse and {Seabroke}, George and {Anguiano}, Borja and {{\v{Z}}erjal}, Maru{\v{s}}a and {Minchev}, Ivan and {Reid}, Warren and {Bland-Hawthorn}, Joss and {Kos}, Janez and {Sharma}, Sanjib and {Watson}, Fred and {Parker}, Quentin A. and {Scholz}, Ralf-Dieter and {Burton}, Donna and {Cass}, Paul and {Hartley}, Malcolm and {Fiegert}, Kristin and {Stupar}, Milorad and {Ritter}, Andreas and {Hawkins}, Keith and {Gerhard}, Ortwin and {Chaplin}, W.~J. and {Davies}, G.~R. and {Elsworth}, Y.~P. and {Lund}, M.~N. and {Miglio}, A. and {Mosser}, B.},
        title = "{The Radial Velocity Experiment (RAVE): Fifth Data Release}",
      journal = {\aj},
         year = 2017,
        month = feb,
       volume = {153},
       number = {2},
          eid = {75},
        pages = {75},
          doi = {10.3847/1538-3881/153/2/75},
archivePrefix = {arXiv},
       eprint = {1609.03210},
 primaryClass = {astro-ph.SR},
       adsurl = {https://ui.adsabs.harvard.edu/abs/2017AJ....153...75K}
}

@ARTICLE{2020AJ....160...82S,
       author = {{Steinmetz}, Matthias and {Matijevi{\v{c}}}, Gal and {Enke}, Harry and {Zwitter}, Toma{\v{z}} and {Guiglion}, Guillaume and {McMillan}, Paul J. and {Kordopatis}, Georges and {Valentini}, Marica and {Chiappini}, Cristina and {Casagrande}, Luca and {Wojno}, Jennifer and {Anguiano}, Borja and {Bienaym{\'e}}, Olivier and {Bijaoui}, Albert and {Binney}, James and {Burton}, Donna and {Cass}, Paul and {de Laverny}, Patrick and {Fiegert}, Kristin and {Freeman}, Kenneth and {Fulbright}, Jon P. and {Gibson}, Brad K. and {Gilmore}, Gerard and {Grebel}, Eva K. and {Helmi}, Amina and {Kunder}, Andrea and {Munari}, Ulisse and {Navarro}, Julio F. and {Parker}, Quentin and {Ruchti}, Gregory R. and {Recio-Blanco}, Alejandra and {Reid}, Warren and {Seabroke}, George M. and {Siviero}, Alessandro and {Siebert}, Arnaud and {Stupar}, Milorad and {Watson}, Fred and {Williams}, Mary E.~K. and {Wyse}, Rosemary F.~G. and {Anders}, Friedrich and {Antoja}, Teresa and {Birko}, Danijela and {Bland-Hawthorn}, Joss and {Bossini}, Diego and {Garc{\'\i}a}, Rafael A. and {Carrillo}, Ismael and {Chaplin}, William J. and {Elsworth}, Yvonne and {Famaey}, Benoit and {Gerhard}, Ortwin and {Jofre}, Paula and {Just}, Andreas and {Mathur}, Savita and {Miglio}, Andrea and {Minchev}, Ivan and {Monari}, Giacomo and {Mosser}, Benoit and {Ritter}, Andreas and {Rodrigues}, Thaise S. and {Scholz}, Ralf-Dieter and {Sharma}, Sanjib and {Sysoliatina}, Kseniia and {RAVE Collaboration}},
        title = "{The Sixth Data Release of the Radial Velocity Experiment (RAVE). I. Survey Description, Spectra, and Radial Velocities}",
      journal = {\aj},
         year = 2020,
        month = aug,
       volume = {160},
       number = {2},
          eid = {82},
        pages = {82},
          doi = {10.3847/1538-3881/ab9ab9},
archivePrefix = {arXiv},
       eprint = {2002.04377},
 primaryClass = {astro-ph.SR},
       adsurl = {https://ui.adsabs.harvard.edu/abs/2020AJ....160...82S}
}

@ARTICLE{2017ApJS..233...25A,
       author = {{Albareti}, Franco D. and {Allende Prieto}, Carlos and {Almeida}, Andres and {Anders}, Friedrich and {Anderson}, Scott and {Andrews}, Brett H. and {Arag{\'o}n-Salamanca}, Alfonso and {Argudo-Fern{\'a}ndez}, Maria and {Armengaud}, Eric and {Aubourg}, Eric and {Avila-Reese}, Vladimir and {Badenes}, Carles and {Bailey}, Stephen and {Barbuy}, Beatriz and {Barger}, Kat and {Barrera-Ballesteros}, Jorge and {Bartosz}, Curtis and {Basu}, Sarbani and {Bates}, Dominic and {Battaglia}, Giuseppina and {Baumgarten}, Falk and {Baur}, Julien and {Bautista}, Julian and {Beers}, Timothy C. and {Belfiore}, Francesco and {Bershady}, Matthew and {Bertran de Lis}, Sara and {Bird}, Jonathan C. and {Bizyaev}, Dmitry and {Blanc}, Guillermo A. and {Blanton}, Michael and {Blomqvist}, Michael and {Bolton}, Adam S. and {Borissova}, J. and {Bovy}, Jo and {Brandt}, William Nielsen and {Brinkmann}, Jonathan and {Brownstein}, Joel R. and {Bundy}, Kevin and {Burtin}, Etienne and {Busca}, Nicol{\'a}s G. and {Camacho Chavez}, Hugo Orlando and {Cano D{\'\i}az}, M. and {Cappellari}, Michele and {Carrera}, Ricardo and {Chen}, Yanping and {Cherinka}, Brian and {Cheung}, Edmond and {Chiappini}, Cristina and {Chojnowski}, Drew and {Chuang}, Chia-Hsun and {Chung}, Haeun and {Cirolini}, Rafael Fernando and {Clerc}, Nicolas and {Cohen}, Roger E. and {Comerford}, Julia M. and {Comparat}, Johan and {Correa do Nascimento}, Janaina and {Cousinou}, Marie-Claude and {Covey}, Kevin and {Crane}, Jeffrey D. and {Croft}, Rupert and {Cunha}, Katia and {Darling}, Jeremy and {Davidson}, Jr., James W. and {Dawson}, Kyle and {Da Costa}, Luiz and {Da Silva Ilha}, Gabriele and {Deconto Machado}, Alice and {Delubac}, Timoth{\'e}e and {De Lee}, Nathan and {De la Macorra}, Axel and {De la Torre}, Sylvain and {Diamond-Stanic}, Aleksandar M. and {Donor}, John and {Downes}, Juan Jose and {Drory}, Niv and {Du}, Cheng and {Du Mas des Bourboux}, H{\'e}lion and {Dwelly}, Tom and {Ebelke}, Garrett and {Eigenbrot}, Arthur and {Eisenstein}, Daniel J. and {Elsworth}, Yvonne P. and {Emsellem}, Eric and {Eracleous}, Michael and {Escoffier}, Stephanie and {Evans}, Michael L. and {Falc{\'o}n-Barroso}, Jes{\'u}s and {Fan}, Xiaohui and {Favole}, Ginevra and {Fernandez-Alvar}, Emma and {Fernandez-Trincado}, J.~G. and {Feuillet}, Diane and {Fleming}, Scott W. and {Font-Ribera}, Andreu and {Freischlad}, Gordon and {Frinchaboy}, Peter and {Fu}, Hai and {Gao}, Yang and {Garcia}, Rafael A. and {Garcia-Dias}, R. and {Garcia-Hern{\'a}ndez}, D.~A. and {Garcia P{\'e}rez}, Ana E. and {Gaulme}, Patrick and {Ge}, Junqiang and {Geisler}, Douglas and {Gillespie}, Bruce and {Gil Marin}, Hector and {Girardi}, L{\'e}o and {Goddard}, Daniel and {Gomez Maqueo Chew}, Yilen and {Gonzalez-Perez}, Violeta and {Grabowski}, Kathleen and {Green}, Paul and {Grier}, Catherine J. and {Grier}, Thomas and {Guo}, Hong and {Guy}, Julien and {Hagen}, Alex and {Hall}, Matt and {Harding}, Paul and {Harley}, R.~E. and {Hasselquist}, Sten and {Hawley}, Suzanne and {Hayes}, Christian R. and {Hearty}, Fred and {Hekker}, Saskia and {Hernandez Toledo}, Hector and {Ho}, Shirley and {Hogg}, David W. and {Holley-Bockelmann}, Kelly and {Holtzman}, Jon A. and {Holzer}, Parker H. and {Hu}, Jian and {Huber}, Daniel and {Hutchinson}, Timothy Alan and {Hwang}, Ho Seong and {Ibarra-Medel}, H{\'e}ctor J. and {Ivans}, Inese I. and {Ivory}, KeShawn and {Jaehnig}, Kurt and {Jensen}, Trey W. and {Johnson}, Jennifer A. and {Jones}, Amy and {Jullo}, Eric and {Kallinger}, T. and {Kinemuchi}, Karen and {Kirkby}, David and {Klaene}, Mark and {Kneib}, Jean-Paul and {Kollmeier}, Juna A. and {Lacerna}, Ivan and {Lane}, Richard R. and {Lang}, Dustin and {Laurent}, Pierre and {Law}, David R. and {Leauthaud}, Alexie and {Le Goff}, Jean-Marc and {Li}, Chen and {Li}, Cheng and {Li}, Niu and {Li}, Ran and {Liang}, Fu-Heng and {Liang}, Yu and {Lima}, Marcos and {Lin}, Lihwai and {Lin}, Lin and {Lin}, Yen-Ting and {Liu}, Chao and {Long}, Dan and {Lucatello}, Sara and {MacDonald}, Nicholas and {MacLeod}, Chelsea L. and {Mackereth}, J. Ted and {Mahadevan}, Suvrath and {Maia}, Marcio Antonio Geimba and {Maiolino}, Roberto and {Majewski}, Steven R. and {Malanushenko}, Olena and {Malanushenko}, Viktor and {Mallmann}, N{\'\i}colas Dullius and {Manchado}, Arturo and {Maraston}, Claudia and {Marques-Chaves}, Rui and {Martinez Valpuesta}, Inma and {Masters}, Karen L. and {Mathur}, Savita and {McGreer}, Ian D. and {Merloni}, Andrea and {Merrifield}, Michael R. and {M{\'e}sz{\'a}ros}, Szabolcs and {Meza}, Andres and {Miglio}, Andrea and {Minchev}, Ivan and {Molaverdikhani}, Karan and {Montero-Dorta}, Antonio D. and {Mosser}, Benoit and {Muna}, Demitri and {Myers}, Adam},
        title = "{The 13th Data Release of the Sloan Digital Sky Survey: First Spectroscopic Data from the SDSS-IV Survey Mapping Nearby Galaxies at Apache Point Observatory}",
      journal = {\apjs},
         year = 2017,
        month = dec,
       volume = {233},
       number = {2},
          eid = {25},
        pages = {25},
          doi = {10.3847/1538-4365/aa8992},
archivePrefix = {arXiv},
       eprint = {1608.02013},
 primaryClass = {astro-ph.GA},
       adsurl = {https://ui.adsabs.harvard.edu/abs/2017ApJS..233...25A}
}

@ARTICLE{2018PASA...35...10W,
       author = {{Wolf}, Christian and {Onken}, Christopher A. and {Luvaul}, Lance C. and {Schmidt}, Brian P. and {Bessell}, Michael S. and {Chang}, Seo-Won and {Da Costa}, Gary S. and {Mackey}, Dougal and {Martin-Jones}, Tony and {Murphy}, Simon J. and {Preston}, Tim and {Scalzo}, Richard A. and {Shao}, Li and {Smillie}, Jon and {Tisserand}, Patrick and {White}, Marc C. and {Yuan}, Fang},
        title = "{SkyMapper Southern Survey: First Data Release (DR1)}",
      journal = {\pasa},
         year = 2018,
        month = feb,
       volume = {35},
          eid = {e010},
        pages = {e010},
          doi = {10.1017/pasa.2018.5},
archivePrefix = {arXiv},
       eprint = {1801.07834},
 primaryClass = {astro-ph.IM},
       adsurl = {https://ui.adsabs.harvard.edu/abs/2018PASA...35...10W}
}

@ARTICLE{2019PASA...36...33O,
       author = {{Onken}, Christopher A. and {Wolf}, Christian and {Bessell}, Michael S. and {Chang}, Seo-Won and {Da Costa}, Gary S. and {Luvaul}, Lance C. and {Mackey}, Dougal and {Schmidt}, Brian P. and {Shao}, Li},
        title = "{SkyMapper Southern Survey: Second data release (DR2)}",
      journal = {\pasa},
         year = 2019,
        month = aug,
       volume = {36},
          eid = {e033},
        pages = {e033},
          doi = {10.1017/pasa.2019.27},
archivePrefix = {arXiv},
       eprint = {2008.10359},
 primaryClass = {astro-ph.IM},
       adsurl = {https://ui.adsabs.harvard.edu/abs/2019PASA...36...33O}
}

@ARTICLE{2000AJ....119.2498J,
       author = {{Jarrett}, T.~H. and {Chester}, T. and {Cutri}, R. and {Schneider}, S. and {Skrutskie}, M. and {Huchra}, J.~P.},
        title = "{2MASS Extended Source Catalog: Overview and Algorithms}",
      journal = {\aj},
         year = 2000,
        month = may,
       volume = {119},
       number = {5},
        pages = {2498-2531},
          doi = {10.1086/301330},
archivePrefix = {arXiv},
       eprint = {astro-ph/0004318},
 primaryClass = {astro-ph},
       adsurl = {https://ui.adsabs.harvard.edu/abs/2000AJ....119.2498J}
}

@ARTICLE{2023ApJS..267....8A,
       author = {{Andrae}, Ren{\'e} and {Rix}, Hans-Walter and {Chandra}, Vedant},
        title = "{Robust Data-driven Metallicities for 175 Million Stars from Gaia XP Spectra}",
      journal = {\apjs},
         year = 2023,
        month = jul,
       volume = {267},
       number = {1},
          eid = {8},
        pages = {8},
          doi = {10.3847/1538-4365/acd53e},
archivePrefix = {arXiv},
       eprint = {2302.02611},
 primaryClass = {astro-ph.SR},
       adsurl = {https://ui.adsabs.harvard.edu/abs/2023ApJS..267....8A}
}

@ARTICLE{2017A&A...607A.105M,
       author = {{Marrese}, P.~M. and {Marinoni}, S. and {Fabrizio}, M. and {Giuffrida}, G.},
        title = "{Gaia Data Release 1. Cross-match with external catalogues. Algorithm and results}",
      journal = {\aap},
         year = 2017,
        month = nov,
       volume = {607},
          eid = {A105},
        pages = {A105},
          doi = {10.1051/0004-6361/201730965},
archivePrefix = {arXiv},
       eprint = {1710.06739},
 primaryClass = {astro-ph.SR},
       adsurl = {https://ui.adsabs.harvard.edu/abs/2017A&A...607A.105M}
}

@MISC{2022gdr3.reptE..15M,
       author = {{Marrese}, P.~M. and {Marinoni}, S. and {Fabrizio}, M. and {Altavilla}, G.},
        title = "{Gaia DR3 documentation Chapter 15: Cross-match with external catalogues}",
 howpublished = {\url{https://gea.esac.esa.int/archive/documentation/GDR3/index.html}},
         year = 2022,
        month = jun,
          eid = {15},
        pages = {15},
       adsurl = {https://ui.adsabs.harvard.edu/abs/2022gdr3.reptE..15M}
}

@INPROCEEDINGS{2025ASPC..541...68A,
       author = {{Arviset}, Christophe and {O'Toole}, Simon and {IVOA Executive Committee} and {Technical Coordination Group}},
        title = "{The International Virtual Observatory Alliance in 2023}",
    booktitle = {Astronomical Society of the Pacific Conference Series},
         year = 2025,
       editor = {{Jacques}, Alice and {Seaman}, Robert and {Gandilo}, Natalie and {Linder}, Tyler},
       series = {Astronomical Society of the Pacific Conference Series},
       volume = {541},
        month = oct,
        pages = {68},
          doi = {10.26624/ZFMG1634},
       adsurl = {https://ui.adsabs.harvard.edu/abs/2025ASPC..541...68A}
}

@INPROCEEDINGS{2025ASPC..541..281S,
       author = {{Sarmiento}, M.~H. and {Osinde}, J. and {Ballester}, J. and {Espinosa}, J. and {P{\'e}rez}, H. and {Bhatawdekar}, R. and {Mer{\'\i}n}, B.},
        title = "{DOIs at the ESDC and the New ESDC DOI TAP Service}",
    booktitle = {Astronomical Society of the Pacific Conference Series},
         year = 2025,
       editor = {{Jacques}, Alice and {Seaman}, Robert and {Gandilo}, Natalie and {Linder}, Tyler},
       series = {Astronomical Society of the Pacific Conference Series},
       volume = {541},
        month = oct,
        pages = {281},
          doi = {10.26624/EGBX7100},
       adsurl = {https://ui.adsabs.harvard.edu/abs/2025ASPC..541..281S}
}

@ARTICLE{2018MNRAS.477.3197R,
       author = {{Reino}, Stella and {de Bruijne}, Jos and {Zari}, Eleonora and {d'Antona}, Francesca and {Ventura}, Paolo},
        title = "{A Gaia study of the Hyades open cluster}",
      journal = {\mnras},
         year = 2018,
        month = jul,
       volume = {477},
       number = {3},
        pages = {3197-3216},
          doi = {10.1093/mnras/sty793},
archivePrefix = {arXiv},
       eprint = {1804.00759},
 primaryClass = {astro-ph.GA},
       adsurl = {https://ui.adsabs.harvard.edu/abs/2018MNRAS.477.3197R}
}

@ARTICLE{2000A&AS..143...23O,
       author = {{Ochsenbein}, F. and {Bauer}, P. and {Marcout}, J.},
        title = "{The VizieR database of astronomical catalogues}",
      journal = {\aaps},
         year = 2000,
        month = apr,
       volume = {143},
        pages = {23-32},
          doi = {10.1051/aas:2000169},
archivePrefix = {arXiv},
       eprint = {astro-ph/0002122},
 primaryClass = {astro-ph},
       adsurl = {https://ui.adsabs.harvard.edu/abs/2000A&AS..143...23O}
}

@INCOLLECTION{2024sdm..book....1N,
       author = {{Navarro}, Vicente and {del Rio}, Sara and {Angel Diego}, Miguel and {Lopez-Caniego}, Marcos and {Marinic}, Filip and {Kruk}, Sandor and {Reerink}, Jan and {Arviset}, Christophe},
        title = "{ESA Datalabs: Digital Innovation in Space Science}",
    booktitle = {Space Data Management. Studies in Big Data},
         year = 2024,
       volume = {141},
        pages = {1-13},
          doi = {10.1007/978-981-97-0041-7_1},
       adsurl = {https://ui.adsabs.harvard.edu/abs/2024sdm..book....1N}
}

@INPROCEEDINGS{2025ASPC..538...97B,
       author = {{Baumann}, Matthieu and {Boch}, Thomas and {Pineau}, Fran{\c{c}}ois-Xavier and {Fernique}, Pierre and {Allen}, Mark},
        title = "{Aladin Lite v3 Release: Instructions for Embedding it into Your Own Applications!}",
    booktitle = {Astronomical Data Analysis Software and Systems XXXII},
         year = 2025,
       editor = {{Gaudet}, S{\'e}verin and {Bohlender}, David and {Gwyn}, Stephen and {Hincks}, Adam and {Teuben}, Peter},
       series = {Astronomical Society of the Pacific Conference Series},
       volume = {538},
        month = sep,
        pages = {97},
          doi = {10.26624/NJUP1146},
       adsurl = {https://ui.adsabs.harvard.edu/abs/2025ASPC..538...97B}
}

@software{2011ascl.soft07018G,
       author = {{G{\'o}rski}, K.~M. and {Hivon}, Eric},
        title = "{HEALPix: Hierarchical Equal Area isoLatitude Pixelization of a sphere}",
 howpublished = {Astrophysics Source Code Library, record ascl:1107.018},
         year = 2011,
        month = jul,
          eid = {ascl:1107.018},
archivePrefix = {ascl},
       eprint = {1107.018},
       adsurl = {https://ui.adsabs.harvard.edu/abs/2011ascl.soft07018G}
}

@ARTICLE{2025arXiv250102103C,
       author = {{Caplar}, Neven and {Beebe}, Wilson and {Branton}, Doug and {Campos}, Sandro and {Connolly}, Andrew and {DeLucchi}, Melissa and {Jones}, Derek and {Juric}, Mario and {Kubica}, Jeremy and {Malanchev}, Konstantin and {Mandelbaum}, Rachel and {McGuire}, Sean},
        title = "{Using LSDB to enable large-scale catalog distribution, cross-matching, and analytics}",
      journal = {arXiv e-prints},
         year = 2025,
        month = jan,
          eid = {arXiv:2501.02103},
        pages = {arXiv:2501.02103},
          doi = {10.48550/arXiv.2501.02103},
archivePrefix = {arXiv},
       eprint = {2501.02103},
 primaryClass = {astro-ph.IM},
       adsurl = {https://ui.adsabs.harvard.edu/abs/2025arXiv250102103C}
}

@ARTICLE{2022ApJ...935..167A,
       author = {{Astropy Collaboration} and {Price-Whelan}, Adrian M. and {Lim}, Pey Lian and {Earl}, Nicholas and {Starkman}, Nathaniel and {Bradley}, Larry and {Shupe}, David L. and {Patil}, Aarya A. and {Corrales}, Lia and {Brasseur}, C.~E. and {N{\"o}the}, Maximilian and {Donath}, Axel and {Tollerud}, Erik and {Morris}, Brett M. and {Ginsburg}, Adam and {Vaher}, Eero and {Weaver}, Benjamin A. and {Tocknell}, James and {Jamieson}, William and {van Kerkwijk}, Marten H. and {Robitaille}, Thomas P. and {Merry}, Bruce and {Bachetti}, Matteo and {G{\"u}nther}, H. Moritz and {Aldcroft}, Thomas L. and {Alvarado-Montes}, Jaime A. and {Archibald}, Anne M. and {B{\'o}di}, Attila and {Bapat}, Shreyas and {Barentsen}, Geert and {Baz{\'a}n}, Juanjo and {Biswas}, Manish and {Boquien}, M{\'e}d{\'e}ric and {Burke}, D.~J. and {Cara}, Daria and {Cara}, Mihai and {Conroy}, Kyle E. and {Conseil}, Simon and {Craig}, Matthew W. and {Cross}, Robert M. and {Cruz}, Kelle L. and {D'Eugenio}, Francesco and {Dencheva}, Nadia and {Devillepoix}, Hadrien A.~R. and {Dietrich}, J{\"o}rg P. and {Eigenbrot}, Arthur Davis and {Erben}, Thomas and {Ferreira}, Leonardo and {Foreman-Mackey}, Daniel and {Fox}, Ryan and {Freij}, Nabil and {Garg}, Suyog and {Geda}, Robel and {Glattly}, Lauren and {Gondhalekar}, Yash and {Gordon}, Karl D. and {Grant}, David and {Greenfield}, Perry and {Groener}, Austen M. and {Guest}, Steve and {Gurovich}, Sebastian and {Handberg}, Rasmus and {Hart}, Akeem and {Hatfield-Dodds}, Zac and {Homeier}, Derek and {Hosseinzadeh}, Griffin and {Jenness}, Tim and {Jones}, Craig K. and {Joseph}, Prajwel and {Kalmbach}, J. Bryce and {Karamehmetoglu}, Emir and {Ka{\l}uszy{\'n}ski}, Miko{\l}aj and {Kelley}, Michael S.~P. and {Kern}, Nicholas and {Kerzendorf}, Wolfgang E. and {Koch}, Eric W. and {Kulumani}, Shankar and {Lee}, Antony and {Ly}, Chun and {Ma}, Zhiyuan and {MacBride}, Conor and {Maljaars}, Jakob M. and {Muna}, Demitri and {Murphy}, N.~A. and {Norman}, Henrik and {O'Steen}, Richard and {Oman}, Kyle A. and {Pacifici}, Camilla and {Pascual}, Sergio and {Pascual-Granado}, J. and {Patil}, Rohit R. and {Perren}, Gabriel I. and {Pickering}, Timothy E. and {Rastogi}, Tanuj and {Roulston}, Benjamin R. and {Ryan}, Daniel F. and {Rykoff}, Eli S. and {Sabater}, Jose and {Sakurikar}, Parikshit and {Salgado}, Jes{\'u}s and {Sanghi}, Aniket and {Saunders}, Nicholas and {Savchenko}, Volodymyr and {Schwardt}, Ludwig and {Seifert-Eckert}, Michael and {Shih}, Albert Y. and {Jain}, Anany Shrey and {Shukla}, Gyanendra and {Sick}, Jonathan and {Simpson}, Chris and {Singanamalla}, Sudheesh and {Singer}, Leo P. and {Singhal}, Jaladh and {Sinha}, Manodeep and {Sip{\H{o}}cz}, Brigitta M. and {Spitler}, Lee R. and {Stansby}, David and {Streicher}, Ole and {{\v{S}}umak}, Jani and {Swinbank}, John D. and {Taranu}, Dan S. and {Tewary}, Nikita and {Tremblay}, Grant R. and {de Val-Borro}, Miguel and {Van Kooten}, Samuel J. and {Vasovi{\'c}}, Zlatan and {Verma}, Shresth and {de Miranda Cardoso}, Jos{\'e} Vin{\'\i}cius and {Williams}, Peter K.~G. and {Wilson}, Tom J. and {Winkel}, Benjamin and {Wood-Vasey}, W.~M. and {Xue}, Rui and {Yoachim}, Peter and {Zhang}, Chen and {Zonca}, Andrea and {Astropy Project Contributors}},
        title = "{The Astropy Project: Sustaining and Growing a Community-oriented Open-source Project and the Latest Major Release (v5.0) of the Core Package}",
      journal = {\apj},
         year = 2022,
        month = aug,
       volume = {935},
       number = {2},
          eid = {167},
        pages = {167},
          doi = {10.3847/1538-4357/ac7c74},
archivePrefix = {arXiv},
       eprint = {2206.14220},
 primaryClass = {astro-ph.IM},
       adsurl = {https://ui.adsabs.harvard.edu/abs/2022ApJ...935..167A}
}

@MISC{2017ivoa.spec.0519F,
       author = {{Fernique}, Pierre and {Allen}, Mark and {Boch}, Thomas and {Donaldson}, Tom and {Durand}, Daniel and {Ebisawa}, Ken and {Michel}, Laurent and {Salgado}, Jesus and {Stoehr}, Felix},
        title = "{HiPS - Hierarchical Progressive Survey Version 1.0}",
 howpublished = {IVOA Recommendation 19 May 2017},
         year = 2017,
        month = may,
        pages = {519},
          doi = {10.5479/ADS/bib/2017ivoa.spec.0519F},
archivePrefix = {arXiv},
       eprint = {1708.09704},
 primaryClass = {astro-ph.IM},
       adsurl = {https://ui.adsabs.harvard.edu/abs/2017ivoa.spec.0519F}
}

@ARTICLE{2000A&AS..143....9W,
       author = {{Wenger}, M. and {Ochsenbein}, F. and {Egret}, D. and {Dubois}, P. and {Bonnarel}, F. and {Borde}, S. and {Genova}, F. and {Jasniewicz}, G. and {Lalo{\"e}}, S. and {Lesteven}, S. and {Monier}, R.},
        title = "{The SIMBAD astronomical database. The CDS reference database for astronomical objects}",
      journal = {\aaps},
         year = 2000,
        month = apr,
       volume = {143},
        pages = {9-22},
          doi = {10.1051/aas:2000332},
archivePrefix = {arXiv},
       eprint = {astro-ph/0002110},
 primaryClass = {astro-ph},
       adsurl = {https://ui.adsabs.harvard.edu/abs/2000A&AS..143....9W}
}

@INPROCEEDINGS{2022AAS...24021503H,
       author = {{Hayward}, Christopher and {Simon}, Dylan and {Lovero}, Elizabeth and {Genel}, Shy and {Somerville}, Rachel},
        title = "{Flathub: the Flatiron Institute Data Exploration and Comparison Hub}",
    booktitle = {American Astronomical Society Meeting \#240},
         year = 2022,
       series = {American Astronomical Society Meeting Abstracts},
       volume = {240},
        month = jun,
          eid = {215.03},
        pages = {215.03},
       adsurl = {https://ui.adsabs.harvard.edu/abs/2022AAS...24021503H}
}

@ARTICLE{2018A&A...616A...9L,
       author = {{Luri}, X. and {Brown}, A.~G.~A. and {Sarro}, L.~M. and {Arenou}, F. and {Bailer-Jones}, C.~A.~L. and {Castro-Ginard}, A. and {de Bruijne}, J. and {Prusti}, T. and {Babusiaux}, C. and {Delgado}, H.~E.},
        title = "{Gaia Data Release 2. Using Gaia parallaxes}",
      journal = {\aap},
         year = 2018,
        month = aug,
       volume = {616},
          eid = {A9},
        pages = {A9},
          doi = {10.1051/0004-6361/201832964},
archivePrefix = {arXiv},
       eprint = {1804.09376},
 primaryClass = {astro-ph.IM},
       adsurl = {https://ui.adsabs.harvard.edu/abs/2018A&A...616A...9L}
}

@ARTICLE{2022A&A...661A.147L,
       author = {{Lallement}, R. and {Vergely}, J.~L. and {Babusiaux}, C. and {Cox}, N.~L.~J.},
        title = "{Updated Gaia-2MASS 3D maps of Galactic interstellar dust}",
      journal = {\aap},
         year = 2022,
        month = may,
       volume = {661},
          eid = {A147},
        pages = {A147},
          doi = {10.1051/0004-6361/202142846},
archivePrefix = {arXiv},
       eprint = {2203.01627},
 primaryClass = {astro-ph.GA},
       adsurl = {https://ui.adsabs.harvard.edu/abs/2022A&A...661A.147L}
}

@ARTICLE{2021A&A...649A...3R,
       author = {{Riello}, M. and {De Angeli}, F. and {Evans}, D.~W. and {Montegriffo}, P. and {Carrasco}, J.~M. and {Busso}, G. and {Palaversa}, L. and {Burgess}, P.~W. and {Diener}, C. and {Davidson}, M. and {Rowell}, N. and {Fabricius}, C. and {Jordi}, C. and {Bellazzini}, M. and {Pancino}, E. and {Harrison}, D.~L. and {Cacciari}, C. and {van Leeuwen}, F. and {Hambly}, N.~C. and {Hodgkin}, S.~T. and {Osborne}, P.~J. and {Altavilla}, G. and {Barstow}, M.~A. and {Brown}, A.~G.~A. and {Castellani}, M. and {Cowell}, S. and {De Luise}, F. and {Gilmore}, G. and {Giuffrida}, G. and {Hidalgo}, S. and {Holland}, G. and {Marinoni}, S. and {Pagani}, C. and {Piersimoni}, A.~M. and {Pulone}, L. and {Ragaini}, S. and {Rainer}, M. and {Richards}, P.~J. and {Sanna}, N. and {Walton}, N.~A. and {Weiler}, M. and {Yoldas}, A.},
        title = "{Gaia Early Data Release 3. Photometric content and validation}",
      journal = {\aap},
         year = 2021,
        month = may,
       volume = {649},
          eid = {A3},
        pages = {A3},
          doi = {10.1051/0004-6361/202039587},
archivePrefix = {arXiv},
       eprint = {2012.01916},
 primaryClass = {astro-ph.IM},
       adsurl = {https://ui.adsabs.harvard.edu/abs/2021A&A...649A...3R}
}

@ARTICLE{2022A&A...662A..40C,
       author = {{Culpan}, R. and {Geier}, S. and {Reindl}, N. and {Pelisoli}, I. and {Gentile Fusillo}, N. and {Vorontseva}, A.},
        title = "{The population of hot subdwarf stars studied with Gaia. IV. Catalogues of hot subluminous stars based on Gaia EDR3}",
      journal = {\aap},
         year = 2022,
        month = jun,
       volume = {662},
          eid = {A40},
        pages = {A40},
          doi = {10.1051/0004-6361/202243337},
archivePrefix = {arXiv},
       eprint = {2203.07938},
 primaryClass = {astro-ph.SR},
       adsurl = {https://ui.adsabs.harvard.edu/abs/2022A&A...662A..40C}
}

@ARTICLE{2024A&A...683A.247D,
       author = {{Dubus}, Guillaume and {Babusiaux}, Carine},
        title = "{Cataclysmic variables and the disc instability model in the Gaia DR3 colour-magnitude diagram}",
      journal = {\aap},
         year = 2024,
        month = mar,
       volume = {683},
          eid = {A247},
        pages = {A247},
          doi = {10.1051/0004-6361/202348510},
archivePrefix = {arXiv},
       eprint = {2401.12206},
 primaryClass = {astro-ph.SR},
       adsurl = {https://ui.adsabs.harvard.edu/abs/2024A&A...683A.247D}
}

@ARTICLE{2025AJ....169..326L,
       author = {{Liu}, Penghui and {Fang}, Min and {Tsai}, Yue-Lin Sming and {Pang}, Xiaoying and {Wang}, Fan and {Fu}, Xiaoting},
        title = "{Revisiting Open Clusters within 200 pc in the Solar Neighborhood with Gaia DR3}",
      journal = {\aj},
         year = 2025,
        month = jun,
       volume = {169},
       number = {6},
          eid = {326},
        pages = {326},
          doi = {10.3847/1538-3881/adceda},
archivePrefix = {arXiv},
       eprint = {2504.08179},
 primaryClass = {astro-ph.SR},
       adsurl = {https://ui.adsabs.harvard.edu/abs/2025AJ....169..326L}
}

@ARTICLE{2019A&A...627A...4R,
       author = {{R{\"o}ser}, Siegfried and {Schilbach}, Elena},
        title = "{Praesepe (NGC 2632) and its tidal tails}",
      journal = {\aap},
         year = 2019,
        month = jul,
       volume = {627},
          eid = {A4},
        pages = {A4},
          doi = {10.1051/0004-6361/201935502},
archivePrefix = {arXiv},
       eprint = {1903.08610},
 primaryClass = {astro-ph.SR},
       adsurl = {https://ui.adsabs.harvard.edu/abs/2019A&A...627A...4R}
}

@ARTICLE{2024ApJ...964...69S,
       author = {{Storey-Fisher}, Kate and {Hogg}, David W. and {Rix}, Hans-Walter and {Eilers}, Anna-Christina and {Fabbian}, Giulio and {Blanton}, Michael R. and {Alonso}, David},
        title = "{Quaia, the Gaia-unWISE Quasar Catalog: An All-sky Spectroscopic Quasar Sample}",
      journal = {\apj},
         year = 2024,
        month = mar,
       volume = {964},
       number = {1},
          eid = {69},
        pages = {69},
          doi = {10.3847/1538-4357/ad1328},
archivePrefix = {arXiv},
       eprint = {2306.17749},
 primaryClass = {astro-ph.GA},
       adsurl = {https://ui.adsabs.harvard.edu/abs/2024ApJ...964...69S}
}

@ARTICLE{2026arXiv260120008S,
       author = {{Sussholz}, Amitay and {Mazeh}, Tsevi and {Faigler}, Simchon},
        title = "{Revisiting Stellar equatorial rotational velocities with Gaia DR3 line broadening -- the dependence on temperature, mass and age}",
      journal = {arXiv e-prints},
         year = 2026,
        month = jan,
          eid = {arXiv:2601.20008},
        pages = {arXiv:2601.20008},
          doi = {10.48550/arXiv.2601.20008},
archivePrefix = {arXiv},
       eprint = {2601.20008},
 primaryClass = {astro-ph.SR},
       adsurl = {https://ui.adsabs.harvard.edu/abs/2026arXiv260120008S}
}

\begin{appendix}
\nolinenumbers

\section{Main \fieldName{gaia\_source} table in \gaia\ DR4}\label{sec:gaia_source}

In previous data releases, up to and including \gaia\ DR3, the main \fieldName{gaia\_source} table has always been homogeneous, for instance with all astrometry originating from the astrometric global iterative solution. In \gaia\ DR4, this is no longer the case. For a given source, the astrometry, photometry, and spectroscopy that is reported in \fieldName{gaia\_source} has a variety of origins (e.g., astrometric global iterative solution, non-single-star solution, crowded-field solution, source-environment analysis, etc.; the origin is recorded in the \fieldName{*\_origin} fields, e.g., \fieldName{astrometry\_origin}) and the decision tree that has been used is neither unique nor guaranteed to be optimal for all science cases and is only meant to generate a high-quality convenience table for general use. The query to emulate a \gaia\ DR3-like (homogenous) \fieldName{gaia\_source} table for \gaia\ DR4 is:
\begin{verbatim}
SELECT * FROM gaiadr4.all_source_astrometry AS asa
LEFT JOIN gaiadr4.all_source_photometry AS asp
    USING (source_id)
LEFT JOIN gaiadr4.all_source_rvs AS asr
    USING (source_id)
WHERE asa.quality_flag = 0
AND asp.phot_g_mean_mag IS NOT NULL
AND asp.unreliable_g = 'FALSE'
\end{verbatim}
This query returns 1\,970\,508\,475 sources, compared to 2\,000\,033\,276 sources in \fieldName{gaiadr4.gaia\_source} (note: the job result of this query weighs $\sim$1.5~TB, far exceeding the default user quotas \yellowcircled{39} outlined in Table~\ref{tab:quotas}, so it cannot be run in one go). The \fieldName{all\_source\_*} tables contain \emph{homogenous} data for all sources that have been processed by the main pipelines (e.g., \fieldName{all\_source\_astrometry} is the output of the astrometric global iterative solution, etc.). For details, please see \citet{DR4_release_paper}.

\section{Infrastructure}\label{sec:infrastructure}

The \gaia\ DPAC consortium delivers validated data products in Parquet format to ESDC for ingestion into the \gaia\ archive. Tabular products are ingested in the PostgreSQL-based database of the archive using the Apache Camel framework. DataLink products are left in Parquet files, partitioned as described in Sect.~\ref{subsec:bulk_download}, but their metadata (in particular \fieldName{source\_id}, \fieldName{transit\_id}, and \fieldName{image\_id}) are also ingested in the database so that queries can efficiently find the requested product(s). The transparent use of the Q3C (quad tree cube; \citealt{2019ascl.soft05008K}) and pgSphere \citep{2004ASPC..314..225C} geometrical database extension and associated indexes provides powerful support for fast circular (cone), ellipsoidal, and polygonal searches as well as cross-matches between large tables (Sect.~\ref{subsec:xmatch}).

The database is of a massively parallel processing (MPP) type, featuring one master, one slave (a virtual machine), and six worker nodes. All physical nodes have 96 cores. The master has 256~GB and each worker node has 512~GB of read-access memory. The master has 70~TB and each worker node has 35~TB of effective disk space. Less-frequently accessed data reside on additional (expandable) network storage. The database cluster is connected to the outside world through an Apache Tomcat server that makes use of the central authentication system shared by all science archives.

\section{External catalogues}\label{sec:external_catalogues}

For user convenience, the \gaia\ archive hosts (curated) copies of selected external catalogues (Sect.~\ref{subsec:external_catalogues}). For historical reasons, these live in several namespaces: 
\begin{itemize}
\item gaiadr1: AllWISE \citep{2014yCat.2328....0C}, PPMXL \citep{2010AJ....139.2440R}, GSC v2.3 \citep{2008AJ....136..735L}, SDSS DR9 \citep{2012ApJS..203...21A}, 2MASS point source catalogue \citep[PSC;][]{2006AJ....131.1163S}, UCAC4 \citep{2013AJ....145...44Z}, and URAT1 \citep{2015AAS...22543301Z};
\item gaiadr2: Pan-STARRS1 DR1 \citep{2016arXiv161205560C};
\item gaiadr3: Tycho-2 \citep{2000A&A...355L..27H} merged with TDSC \citep{2002A&A...384..180F};
\item public: Hipparcos \citep{1997ESASP1200.....E}, Hipparcos-2 \citep{2007ASSL..350.....V}, Hubble Source Catalogue v1 \citep[HSC;][]{2016AJ....151..134W}, Initial Gaia Source List \citep[IGSL;][]{2014A&A...570A..87S}, and Tycho-2;
\item external: APASS DR9 \citep{2016yCat.2336....0H}, CatWISE 2020 \citep{2021ApJS..253....8M}, \gaia\ DR2 astrophysical parameters \cite{2022A&A...662A.125F}, \gaia\ DR2 geometric distance estimates \citep{2018AJ....156...58B}, \gaia\ DR3 geometric and photo-geometric distance estimates \citep{2021AJ....161..147B}, \gaia\ DR3 catalogue of nearby stars \citep[GCNS;][]{2021A&A...649A...6G}, \gaia\ ESO survey v5.1 \citep[GES;][]{2022A&A...666A.120G}, GALEX \citep{2017ApJS..230...24B}, \href{https://www.lamost.org/dr9/}{LAMOST DR9}, RAVE DR5 \citep{2017AJ....153...75K}, RAVE DR6 \citep{2020AJ....160...82S}, SDSS DR13 \citep{2017ApJS..233...25A}, SkyMapper DR1 \citep{2018PASA...35...10W}, SkyMapper DR2 \citep{2019PASA...36...33O}, 2MASS extended source catalogue \citep[XSC;][]{2000AJ....119.2498J}, and \gaia\ DR3 XGBoost metallicities \citep{2023ApJS..267....8A}.
\end{itemize}

\section{Workaround for missing pre-computed cross-matches in \gaia\ DR4}\label{sec:cross-match-workaround}

\gaia\ DR3 contains pre-computed cross-matches between \gaia\ DR3 source identifiers (\fieldName{gaiadr3.source\_id}) and a selection of external catalogues, namely AllWISE, APASS DR9, GSC v2.3, Hipparcos-2, Pan-STARRS1 DR1, RAVE DR5, RAVE DR6, SDSS DR13, SkyMapper DR2, the merge of the 2MASS point and extended source catalogues, the merge of Tycho-2 and the Tycho Double Star Catalogue, and URAT1 (cf.\ Appendix~\ref{sec:external_catalogues}). These cross-matches come in the form of best neighbour and also full neighbourhood tables \citep[see][]{2017A&A...607A.105M,2022gdr3.reptE..15M}. Details and usage examples for \gaia\ DR3 are provided \href{https://www.cosmos.esa.int/web/gaia-users/archive/combine-with-other-data\#Sect_combine_precomputed_XM}{here}.

Pre-computed convenience cross-match tables do not exist for \gaia\ DR4. As a workaround, users can identify candidate best neighbour matches between \gaia\ DR4 sources and external catalogues by using the cross-match tables published in \gaia\ DR3 in conjunction with the \gaia\ DR4--\gaia\ DR3 cross-match \fieldName{gaiadr4.dr3_neighbourhood} as a bridging table. For example, the following query returns the 2MASS best neighbours corresponding to the first 1000 random \fieldName{gaiadr4.gaia_source} sources:
\begin{verbatim}
SELECT
  gs4.source_id AS dr4_source_id,
  xm.source_id,
  xm.original_ext_source_id
FROM gaiadr4.gaia_source AS gs4
JOIN gaiadr4.dr3_neighbourhood AS dr4_dr3
  ON gs4.source_id = dr4_dr3.source_id
JOIN gaiadr3.tmass_psc_xsc_best_neighbour AS xm
  ON dr4_dr3.dr3_source_id = xm.source_id
WHERE random_index < 1000
AND probable_match = '1'
\end{verbatim}
The \fieldName{probable_match} condition combines spatial and magnitude proximity criteria \citep[see][]{2026gdr4.reptE..21M}. The obvious limitation of this workaround is that candidate cross-matches do not benefit from the improved astrometry published in \gaia\ DR4. Nonetheless, most entries in the \gaia\ DR3 best neighbour tables are best neighbours of at least one \gaia\ DR4 source. For example, the fraction of unmatched \gaia\ DR3 best neighbour entries for Pan-STARRS1 DR1, 2MASS, and AllWISE is below 1\% \citep[see][]{2026gdr4.reptE..20M}.

\section{\gaia\ DataLink products}\label{sec:DataLink_tables}

Tables~\ref{tab:DataLink_left} and \ref{tab:DataLink_right} provide an overview of the DataLink products that are contained in \gaia\ DR4. See Sect.~\ref{subsec:DataLink} for background on the DataLink protocol.

\begin{table*}[th]
\caption{\gaia\ DR4 DataLink products (ctd.\ in Table~\ref{tab:DataLink_right}). For a scientific description of the \gaia\ DR4 data products themselves, see \citet{DR4_release_paper}. SIF stands for service interface function -- used for \gaia\ observations of bright stars and crowded regions -- and VOSync for synchronised virtual objects -- used for \gaia\ observations of very bright stars. XP is a generic acronym for the low-resolution BP/RP spectro-photometers and GSP-Phot stands for generalised stellar parametriser from photometry.}
\label{tab:DataLink_left}
\centering
\begin{tabular}{llll}
\hline\hline
\# & Product name & Short description & Linking\\
   &              &                   & parameter(s)\\
\hline
 1&\fieldName{crowded\_field\_image}	         &Crowded-field images from SIF data                       &i\\
 2&\fieldName{residual\_image}	                 &Reconstructed two-dimensional images of the source environment    &s\\
 3&\fieldName{epoch\_astrometry}	             &Epoch astrometry                                         &s,t\\
 4&\fieldName{bright\_source\_epoch\_astrometry} &Epoch astrometry for bright stars from VOSync data	   &s,t\\
 5&\fieldName{crowded\_field\_epoch\_astrometry} &Epoch astrometry for crowded fields from SIF data	   &s,t,i\\
 6&\fieldName{nss\_epoch\_flags}	             &Additional epoch information for non-single stars        &s,t\\
 7&\fieldName{vari\_epoch\_flags}	             &Additional epoch information from variability	           &s,t\\
 8&\fieldName{epoch\_image}	                     &Extended, pre-calibrated astro-observations              &s,t\\
 9&\fieldName{epoch\_photometry}	                 &Epoch photometry at field-of-view-transit level	       &s,t\\
10&\fieldName{epoch\_photometry\_ccd}	         &Epoch photometry at CCD-transit level	                   &s,t\\
11&\fieldName{crowded\_field\_epoch\_photometry} &Epoch photometry for crowded fields from SIF data	       &s,t\\
12&\fieldName{rvs\_epoch\_parameters\_double }	 &Epoch rad.~velocities, $V \sin i$, and $G_{\rm RVS}$ of double-lined sources	   &s,t\\
13&\fieldName{rvs\_epoch\_parameters\_single}	 &Epoch rad.~velocities, $V \sin i$, and $G_{\rm RVS}$ of single-lined sources	   &s,t\\
14&\fieldName{rvs\_epoch\_spectrum}	             &Epoch RVS spectra	                                       &s,t\\
15&\fieldName{xp\_epoch\_crowding}	             &XP spectra crowding information at epoch level	       &s,t\\
16&\fieldName{xp\_epoch\_spectrum}	             &Epoch XP spectra	                                       &s,t\\
17&\fieldName{sso\_xp\_epoch\_spectrum}	         &Epoch XP spectra for solar-system objects	               &s,t\\
18&\fieldName{mcmc\_samples\_gsp\_phot}	         &MCMC samples for GSP-Phot	                               &s\\
19&\fieldName{rvs\_mean\_spectrum}	             &Mean RVS spectra	                                       &s\\
20&\fieldName{xp\_continuous\_mean\_spectrum}	 &Mean XP spectra in continuous representation	           &s\\
21&\fieldName{grav\_lens\_xp\_mean\_spectrum}	 &Same but for gravitational lens components	           &s\\
\hline
\end{tabular}
\tablefoot{Linking parameter(s): ${\rm i} = \fieldName{image\_id}$, ${\rm s} = \fieldName{source\_id}$, and ${\rm t} = \fieldName{transit\_id}$. The latter are only present in a few TAP tables, namely \fieldName{ap\_rvs\_epoch}, \fieldName{ap\_xp\_epoch}, \fieldName{onboard\_detection\_af\_xp}, \fieldName{onboard\_detection\_rvs}, \fieldName{grav\_lens\_observation}, \fieldName{grav\_lens\_outlier}, \fieldName{science\_alerts}, \fieldName{sso\_alerts}, \fieldName{sso\_observation}, and \fieldName{rvs\_transit\_description}.}
\end{table*}

\begin{table*}[th]
\caption{\gaia\ DR4 DataLink products (ctd.\ from Table~\ref{tab:DataLink_left}). The example TAP mother table is a suggested TAP table from which to select sources, transits, or images for the workflow outlined in Sect.~\ref{subsec:DataLink}: first, query the table using user-defined astrophysical criteria via the TAP(+) protocol to retrieve the source\_id, transit\_id, or image\_id identifiers; then, access the corresponding DataLink products via the DataLink protocol.}
\label{tab:DataLink_right}
\centering
\begin{tabular}{llll}
\hline\hline
\# & Retrieval type & IVOA data model & Example TAP mother table\\
\hline
 1&\fieldName{CROWDED\_FIELD\_IMAGE}             & -- & \fieldName{crowded\_field\_image\_summary}\\
 2&\fieldName{RESIDUAL\_IMAGE}                   & -- & \fieldName{all\_source\_flags}\\
 3&\fieldName{EPOCH\_ASTROMETRY}                 & -- & \fieldName{all\_source\_flags}\\
 4&\fieldName{EPOCH\_ASTROMETRY\_BRIGHT}         & -- & \fieldName{bright\_source\_astrometry}\\
 5&\fieldName{EPOCH\_ASTROMETRY\_CROWDED\_FIELD} & -- & \fieldName{crowded\_field\_source}\\
 6&\fieldName{EPOCH\_FLAGS\_NSS}       	         & -- & \fieldName{nss\_resolved\_pair}\\
 7&\fieldName{EPOCH\_FLAGS\_VARI}	             & -- & \fieldName{vari\_summary}\\
 8&\fieldName{EPOCH\_IMAGE}	                     & -- & \fieldName{all\_source\_flags}\\
 9&\fieldName{EPOCH\_PHOTOMETRY}	             & Time Series & \fieldName{all\_source\_flags}\\
10&\fieldName{EPOCH\_PHOTOMETRY\_CCD}      	     & Time Series & \fieldName{all\_source\_flags}\\
11&\fieldName{EPOCH\_PHOTOMETRY\_CROWDED\_FIELD} & Time Series & \fieldName{crowded\_field\_source}\\
12&\fieldName{EPOCH\_PARAMETERS\_RVS\_DOUBLE}	 & -- & \fieldName{all\_source\_rvs}\\
13&\fieldName{EPOCH\_PARAMETERS\_RVS\_SINGLE}	 & -- & \fieldName{all\_source\_rvs}\\
14&\fieldName{EPOCH\_SPECTRUM\_RVS}	             & Spectrum & \fieldName{all\_source\_flags}\\
15&\fieldName{EPOCH\_SPECTRUM\_XP\_CROWDING}	 & -- & \fieldName{all\_source\_flags}\\
16&\fieldName{EPOCH\_SPECTRUM\_XP}	             & -- & \fieldName{all\_source\_flags}\\
17&\fieldName{EPOCH\_SPECTRUM\_XP\_SSO}	         & -- & \fieldName{sso\_source}\\
18&\fieldName{MCMC\_GSP\_PHOT}	                 & -- & \fieldName{all\_source\_flags}\\
19&\fieldName{MEAN\_SPECTRUM\_RVS}    	         & Spectrum & \fieldName{all\_source\_flags}\\
20&\fieldName{MEAN\_SPECTRUM\_XP}	             & -- & \fieldName{xp\_summary}\\
21&\fieldName{MEAN\_SPECTRUM\_XP\_GRAVLENS}	     & -- & \fieldName{grav\_lens\_component}\\
\hline
\end{tabular}
\tablefoot{While the XP epoch spectra are published on a pseudo-wavelength scale, the XP mean spectra included in \gaia\ DR4 are published as an array of coefficients (and their uncertainties and correlation matrix) that are to be applied as weights in a linear combination of continuous basis functions. The same set of coefficients can be applied to different sets of bases to obtain spectra in the internal reference system or in the absolute flux and wavelength system. All this is transparently taken care of in the \href{https://www.cosmos.esa.int/web/gaia/gaiaxpy}{GaiaXPy} Python package, developed and maintained by members of the \gaia\ Data Processing and Analysis Consortium (DPAC), in particular Coordination Unit 5 (CU5) and the Data Processing Centre located at the Institute of Astronomy, Cambridge, UK (DPCI).}
\end{table*}

\section{Tips \& tricks}

\subsection{Special characters}\label{subsec:special_characters}

Passwords of user accounts with special characters such as '\%', '\&', '+', or '=', shall be URL-encoded with programmatic archive use (e.g., 'ab+12!' becomes 'ab\%2B12\%21'). User tables that contain capital letters and/or special characters (e.g., '\&' or '.'; see section~2.1.1 in \citealt{2023ivoa.spec.1215M}) in their names must be enclosed by double quotation marks (e.g., \fieldName{user\_mwestend."My\_Table"}). In addition, user tables named solely with SQL-reserved keywords (e.g., \texttt{SIZE} or \texttt{JOIN}; see section~2.1.3 in \citealt{2023ivoa.spec.1215M}) or ADQL-reserved keywords (e.g., \texttt{ROUND} or \texttt{DISTANCE}; see section~2.1.4 in \citealt{2023ivoa.spec.1215M}) must also use double quotation marks (e.g., \fieldName{user\_mwestend."size"}). This also applies to job uploads and TAP uploads.

\subsection{ADQL queries}\label{subsec:query_tips}

Although ADQL has a shallow learning curve, writing efficient ADQL queries is not trivial. It is easy to introduce small mistakes or inefficiencies that can significantly hamper query execution times. Fortunately, 'tricks' exist that boost the query performance and that can be implemented with little effort and potentially large gain. In most cases, these tricks can be combined to further reduce query execution times. In a nutshell, with more details provided \href{https://www.cosmos.esa.int/web/gaia-users/archive/writing-queries\#tutorial_timeout}{here}:

Do not \texttt{SELECT *} to return all fields (columns) from a table if only selected fields are needed. This does not only save in job size but can also reduce the query execution time since the database stores data in columnar format which is only fully exploited by the query execution planner when columns of interest are explicitly declared.

Use indexed fields, pre-computed fields, and constraints: queries that use conditions based on fields (columns) that have been indexed in the database show optimal performance (see Sect.~\ref{subsubsec:advanced_search}). Query performance can also be improved by using extra conditions on indexed fields and by minimising on-the-fly computations, including expensive mathematical operators such as \texttt{POWER}, \texttt{SIN}, or \texttt{COS}. The \fieldName{gaia\_source} table contains a number of pre-computed (and indexed) convenience fields that should be preferred over on-the-fly computations: \fieldName{parallax\_over\_error} (\fieldName{parallax} / \fieldName{parallax\_error}), \fieldName{pm} (\texttt{SQRT}(\fieldName{pmra} * \fieldName{pmra} $+$ \fieldName{pmdec} * \fieldName{pmdec})), \fieldName{phot\_g\_mean\_flux\_over\_error} (\fieldName{phot\_g\_mean\_flux} / \fieldName{phot\_g\_mean\_flux\_error}), \fieldName{g\_rp} (\fieldName{phot\_g\_mean\_mag} $-$ \fieldName{phot\_rp\_mean\_mag}), and \fieldName{bp\_rp} (\fieldName{phot\_bp\_mean\_mag} $-$ \fieldName{phot\_rp\_mean\_mag}).

Optimise your positional cross-matches: the coordinates of the smaller catalogue being cross-matched (i.e., the one with fewer rows) shall be placed before the coordinates of the larger catalogue. In addition, the cross-match shall use an explicit join (\texttt{JOIN} + \texttt{ON}) instead of an implicit one (\texttt{FROM} multiple tables + \texttt{WHERE}). For example, with table1 being small and table2 being large, this 1-arcsecond radius cross-match query is optimal:
\begin{verbatim}
SELECT t1.fields, t2.fields FROM table1 AS t1
JOIN table2 AS t2 ON DISTANCE(POINT(t1.ra,
t1.dec), POINT(t2.ra, t2.dec)) < 1.0/3600.0
\end{verbatim}
Note the ADQL need for float computations (1/3600 equals 0 in ADQL). Note also that omission of any \texttt{t2} fields in the \texttt{SELECT} clause yields very inefficient queries. In these cases, it is recommended to add a non-positional dummy field from \texttt{t2}, for instance a magnitude field.

Be careful combining \texttt{TOP} and \texttt{ORDER BY}: queries that combine \texttt{TOP} and \texttt{ORDER BY} first sort the full job results and only then extract the desired number of first elements expressed in the \texttt{TOP} argument (e.g., \texttt{TOP 5}). (Note that records in a database are not ordered in a fixed or logical way so that TOP in itself is a meaningless and dangerous operator except for limiting the output of a query; see also 'Randomise' below.) A more efficient way to proceed in such cases is to divide the query in two steps: first execute the query, and then apply the \texttt{ORDER BY} on the result using the \texttt{job\_upload} mechanism (see \href{https://www.cosmos.esa.int/web/gaia-users/archive/extract-data\#ad_feats_job_Sect_1}{here}).

Randomise: when using a representative random sample of objects is sufficient to answer a scientific question, the \fieldName{random\_index} field in \fieldName{gaia\_source} is helpful. This indexed field contains a pre-assigned (and hence reproducible), unique random index between zero and the total number of rows minus one. For instance selecting a random sample of 1 million sources can be achieved with \texttt{WHERE random\_index BETWEEN 0 AND 999999}. This field is also useful for predicting the job size, row count, and/or query execution time of massive queries since the output for (say) 10 million random entries can reliably be extrapolated to the full \fieldName{gaia\_source} table (that is $\sim$200 times larger; see also the next point). The \fieldName{all\_source} tables \citep[\fieldName{all\_source\_astrometry}, \fieldName{all\_source\_photometry}, \fieldName{all\_source\_flags}, and \fieldName{all\_source\_rvs}][]{DR4_release_paper} also contain a random index, named \fieldName{random\_index\_as}, that is shared between them but independent from the \fieldName{gaia\_source.random\_index} field.

Divide and conquer: when a query is too massive to be executed in one go, it may be split into multiple requests that can be executed sequentially and the output of which can be combined afterwards offline (recall that parallel execution of queries is limited as per Table~\ref{tab:quotas}). The random index (see previous point) provides the preferred way to do so, benefiting from a uniform output size and run time, for instance using \texttt{WHERE random\_index BETWEEN 0 AND 10000000}, followed by \texttt{BETWEEN 10000001 AND 20000000}, and so on. Whereas it is reasonable to launch up to a few dozen or hundred queries to collect results in chunks, users facing the need to launch thousands of queries are kindly advised to consider whether the bulk-download repository (Sect.~\ref{subsec:bulk_download}) is a suitable alternative for them.

\section{Bulk-download repository}

\subsection{Golden sample}\label{subsec:golden_sample}

The collection of Parquet files of the full \gaia\ DR4 dataset weighs 426~TB (Sect.~\ref{subsec:bulk_download}). The bulk-download repository contains all data files for all $\sim$140 data products except for transit-level (epoch) astrometric and spectroscopic and CCD-level (epoch) photometric data products which together occupy 367~TB. These products are accessible in full from the archive through the DataLink protocol (Sect.~\ref{subsec:DataLink}). While bulk download of the Parquet files for these products is available upon justified request to the \gaia\ Helpdesk (Sect.~\ref{subsec:helpdesk}; \yellowcircled{43}), bright-end, high-signal-to-noise 'golden sample' subsets weighing 34~TB have been added to the repository with details provided in Table~\ref{tab:golden_sample}.

\begin{table*}[ht]
\centering
\caption{The bulk-download repository contains only 'golden sample' subsets of the six large astrometric, photometric, and spectroscopic epoch data products. These have been defined as $G \leq 16$ mag for astrometry and photometry and $G_{\text {RVS}} \leq 14$ mag where the magnitudes refer to fields \fieldName{phot\_g\_mean\_mag} and \fieldName{rvs\_mag} in \fieldName{gaia\_source}.}
\label{tab:golden_sample}
    \begin{tabular}{c c c c}
    \hline\hline
    Product & Size [TB] & Rows & Sources\\
    \hline
    \fieldName{epoch\_astrometry\_golden\_sample}      &  3.6  & 7\,213\,483\,663 & 77\,326\,234\\
    \fieldName{epoch\_image\_golden\_sample}           & 13    & 7\,217\,733\,210 & 77\,326\,234\\
    \fieldName{epoch\_photometry\_ccd\_golden\_sample} &  1.4  & 6\,885\,437\,515 & 77\,326\,234\\
    \fieldName{xp\_epoch\_crowding\_golden\_sample}    &  0.04 & 2\,513\,879\,458 & 77\,274\,037\\
    \fieldName{xp\_epoch\_spectrum\_golden\_sample}    &  7.3  & 6\,885\,351\,065 & 77\,265\,451\\
    \fieldName{rvs\_epoch\_spectrum\_golden\_sample}   &  9.0  & 1\,329\,620\,942 & 35\,482\,820\\
    \hline
    \end{tabular}
\end{table*}

\subsection{Radial-velocity subset of \fieldName{gaia\_source}}\label{subsec:gaia_source_rv}

The full collection of Parquet files of the \fieldName{gaia\_source} table in the bulk-download repository occupies 586~GB. For user convenience, a copy of the table has been added to the bulk-download repository containing only those sources that have full, six-dimensional phase-space information:
\begin{verbatim}
SELECT * FROM gaiadr4.gaia_source WHERE
radial_velocity IS NOT NULL
\end{verbatim}
This dataset, named \fieldName{gaia\_source\_with\_rv}, has 84\,325\,724 rows and weighs 29~GB.

\subsection{Partitioning}\label{subsec:partitioning}

\subsubsection{Source-based products}

The \gaia\ DR4 partitioning for source-based products described in Sect.~\ref{subsec:bulk_download} uses 1788 tiles (‘regions'). Each partition contains a single HEALPix tile of resolution level between 2 and 6, depending on local density as measured in the \fieldName{all\_source\_astrometry} table. The name of the region is a representation of the pixel number in base 4, except for the first digit that is base 12, using hexadecimal notation, and with one character per resolution level, for instance:
\begin{eqnarray}
0\phantom{2130} & \mathrm{tile~ \phantom{00}0~ at~ res.~ lev.~ 0} & 0\cdot1\nonumber\\
02\phantom{130} & \mathrm{tile~ \phantom{00}2~ at~ res.~ lev.~ 1} & 0\cdot4^1 + 2 \cdot 1\nonumber\\
021\phantom{30} & \mathrm{tile~ \phantom{00}9~ at~ res.~ lev.~ 2} & 0\cdot4^2 + 2\cdot4^1 + 1\cdot1\nonumber\\
0213\phantom{0} & \mathrm{tile~ \phantom{0}39~ at~ res.~ lev.~ 3} & 0\cdot4^3 + 2\cdot4^2 + 1\cdot4^1 + 3\cdot1\nonumber\\
02130 & \mathrm{tile~ 156~ at~ res.~ lev.~ 4} & 0\cdot4^4 + 2\cdot4^3 + 1\cdot4^2 + 3\cdot4^1 + 0\cdot1\nonumber
\end{eqnarray}
In other words: tile '02130' is 1/4 of tile '0213', which is 1/4 of tile '021', etc. Within the regions, data are partitioned by maximum size rather than HEALPix. Each 'sector' subfolder is targeted to have 10~GB as a maximum, and each VOParquet file is targeted to have up to 300~MB file size. Thus, for smaller tables that only have one file per region, there is an exact match between files and HEALPixels, but for larger tables there is not.

The \gaia\ DR4 partitioning is similar to but necessarily subtly different from the IVOA \href{https://www.ivoa.net/documents/Notes/HATS/}{hierarchical adaptive tiling scheme (HATS)}. HATS has been designed and developed by the LSST Interdisciplinary Network for Collaboration And Computing (LINCC) Frameworks Project team specifically to enable operations such as cross-matches over large astronomical datasets. An associated Large Survey DataBase \citep[LSDB;][]{2025arXiv250102103C} Python project supports spatial queries and cross-matching and provides time-series tools for HATS-partitioned catalogues. LSDB includes a Python function to generate the file paths used in the \gaia\ DR4 partitioning from the HEALPix index and resolution level so that the \gaia\ partitioning is in practice interoperable with HATS. Whereas HATS recommends the assignment of sources to tiles to be based on the HEALPix order-29 value of their coordinates, the HEALPix index of resolution level 12 that is encoded in the value of \fieldName{source\_id} is used for \gaia\ since this allows to consistently partition the (many) \gaia\ DR4 data products that do not have the source position included in their own data. The few products that contain \gaia\ DR4 celestial coordinates do contain the convenience field \texttt{healpix29} for HATS/LSDB interoperability (HEALPix order 29 corresponds to a mean separation between HEALPix pixels of 0.4~mas).

\subsubsection{Other products}

The partitioning of non-source-based products does not follow a single standard \citep[for details, please see Section 18.5.3 in][]{2026gdr4.reptE..18U}: very small tables (for example \fieldName{gaia\_crf4}) only have one Parquet file, products at transit level (for instance \fieldName{onboard\_detection\_af\_xp}) are partitioned per revolution instead of sky region (the \gaia\ DR4 time range -- 25 July 2014 to 20 January 2020 -- covers spacecraft revolutions, counted in units of six-hour revolutions since launch, between 1078 and 9100), solar-system object tables use a partitioning that distributes the sources over 20 equal-size files based on a purely mathematical operation on their \fieldName{source\_id}, some crowded-field tables are partitioned per crowded-field region identifier, and the simulation tables are partitioned on a level-4 hierarchical triangular mesh \citep[HTM;][]{2001misk.conf..631K}.

\section{Icepeek: dataset indexing with Apache Iceberg metadata}\label{sec:Iceberg}

The Parquet files of all the \gaia\ DR4 tables have been indexed using the \href{https://iceberg.apache.org/}{Apache Iceberg} open table format. This process generates a set of metadata files containing the schema, locations, and column statistics, such as the minimum and maximum values for each file in each dataset. While these files can be accessed directly using appropriate tools such as \href{https://py.iceberg.apache.org/}{PyIceberg}, it is also possible to make use of the information in them through a REST service using an \href{https://iceberg.apache.org/rest-catalog-spec/}{API specification} defined in the standard. Adopting this standard format allows this solution to be used by a wide range of popular analytics tools such as Apache Spark and DuckDB. 

Using this metadata, some filtering conditions can be pushed down, pruning files that cannot possibly match the query parameters. The extent of this improvement depends critically on the partitioning of the data, but it can significantly reduce the time and computational cost required to locate specific rows.

The API specification not only allows clients to read and query the contents of the catalogue, but also to register modifications to it, such as adding new files, removing specific rows, or changing the table schema. This functionality is not needed to support \gaia\ DR4, as the tables are static. Therefore, although several open- and closed-source implementations supporting this specification exist, they are overly complex for this particular use case. Therefore, a simple tool called \href{https://www.cosmos.esa.int/web/gaia/dr4-icepeek}{Icepeek} was developed. Icepeek implements only the API endpoints required to discover the  data and to identify the files that match specific criteria. On startup, it scans a configurable list of folders for pre-generated Iceberg metadata bundles and uses them to populate an internal database. During the ingestion process, it can be configured to perform some optimisations, such as indexing fields whose values do not overlap between files, for example \fieldName{source\_id}. This allows very efficient queries on these particular fields, with an essentially constant lookup time. 

In tests using PyIceberg as a client over \fieldName{xp_epoch_spectrum} (119~TB in 397\,735 files), Icepeek was able to identify the file containing the requested source within tens of milliseconds, and the data from the Parquet file were retrieved in around 100~milliseconds, although the retrieval time strongly depends on the amount of data read. Less pronounced but similarly fast results can be obtained by querying fields with partially overlapping ranges, such as \fieldName{ra} and \fieldName{dec}. For other fields, the performance is reduced and becomes closer to linear with the number of files in the dataset.

This demonstrates the potential of Apache Iceberg in general, and Icepeek in particular, to optimise access to large datasets through an open standard that allows the approach to be used by different third-party tools and in different use cases.

\end{appendix}

\end{document}